\documentclass[11pt,a4paper]{article}
\usepackage[margin=1in,headsep=15pt]{geometry}
\usepackage[english]{babel}
\usepackage{amsmath,amssymb,amsthm,mathtools,mathrsfs}
\usepackage{libertinus-otf}
\usepackage{microtype,booktabs,longtable,array,enumitem,xcolor,tikz-cd,xurl,ragged2e}
\usetikzlibrary{arrows.meta,positioning,calc,babel}
\definecolor{jetblue}{RGB}{35,87,137}
\definecolor{jetrust}{RGB}{166,83,43}
\definecolor{jetgray}{RGB}{90,96,103}
\usepackage[unicode,hidelinks,breaklinks=true]{hyperref}
\usepackage{bookmark}
\setlist{nosep,topsep=5pt}
\newtheorem{theorem}{Theorem}[section]
\newtheorem{proposition}[theorem]{Proposition}
\newtheorem{lemma}[theorem]{Lemma}
\newtheorem{corollary}[theorem]{Corollary}
\theoremstyle{definition}
\newtheorem{definition}[theorem]{Definition}
\newtheorem{example}[theorem]{Example}
\theoremstyle{remark}

\newcommand{\kk}{\Bbbk}
\newcommand{\RR}{\mathbb R}

\newcommand{\J}{\mathsf J}
\newcommand{\Rj}{\mathsf R}

\newcommand{\Fam}{\mathsf{Fam}}
\newcommand{\Vect}{\mathsf{Vect}}
\newcommand{\id}{\mathrm{id}}
\newcommand{\im}{\operatorname{im}}
\newcommand{\coker}{\operatorname{coker}}
\newcommand{\Hom}{\operatorname{Hom}}

\newcommand{\GL}{\operatorname{GL}}

\newcommand{\Sp}{\operatorname{Sp}}

\newcommand{\Eq}{\operatorname{Eq}}

\newcommand{\Mod}{\mathsf{Mod}}

\numberwithin{equation}{section}

\newcommand{\Tor}{\operatorname{Tor}}

\newcommand{\cA}{\mathcal A}

\newcommand{\CC}{\mathbb C}

\newcommand{\pr}{\operatorname{pr}}

\newcommand{\cB}{\mathcal B}

\newcommand{\op}{\mathrm{op}}

\newcommand{\colim}{\mathop{\mathrm{colim}}}

\usepackage{fancyhdr}
\usepackage{titlesec}
\titleformat{\section}{\normalfont\Large\bfseries}{\thesection.}{0.6em}{}
\titleformat{\subsection}{\normalfont\large\bfseries}{\thesubsection.}{0.6em}{}
\titlespacing*{\section}{0pt}{2.2ex plus .6ex minus .2ex}{1.2ex}
\titlespacing*{\subsection}{0pt}{1.7ex plus .4ex minus .2ex}{.8ex}
\makeatletter
\renewcommand{\@maketitle}{%
\newpage\null\vskip 1em\begin{center}
{\huge\bfseries\@title\par}\vskip 1em
{\large\@author\par}\vskip .4em
\end{center}\par\vskip .7em}
\makeatother
\hypersetup{pdftitle={Discrete Jet Geometry I: Foundations},pdfauthor={Aleksey Prots}}
\title{Discrete Jet Geometry I: Foundations}
\author{Aleksey Prots\\[3pt]\normalsize Department of Theoretical Physics and Computer Technologies,\\[2pt]\normalsize Kuban State University, Krasnodar, Russian Federation\\[2pt]\small\texttt{BWPSM.lab@gmail.com}}
\date{}
\begin{document}
\maketitle
\begin{abstract}
	We develop a theory of discrete jets on finite simplicial complexes
	based on equivalence classes of edge paths, with a bound on the length
	of every intermediate path in the defining relations. A general
	correspondence framework yields a comonad on the pro-category and,
	under additional hypotheses satisfied by the path model, an
	infinite-order comonad on the coefficient category.
	Since increasing the order may identify previously distinct path
	classes, the jet projections need not be surjective. We characterize
	the maximal subsystem with surjective projections and distinguish
	pointwise realizability, compatible extension to all orders and
	holonomicity of jet fields. For the normalized simplicial calculus,
	the construction realizes the holonomic jet functors of
	Flood--Mantegazza--Winther in every order, preserving prolongations,
	projections and structural morphisms.
	A relative bar construction describes finite-order Spencer
	cohomology, while the infinite-order Spencer complex is identified
	with normalized cochains on universal covers. An explicit word
	decomposition shows that all positive-order symbol complexes are
	acyclic for arbitrary coefficients if and only if distinct maximal
	simplices intersect in at most one vertex. This geometric condition
	is equivalent to both quadraticity and Koszulness of the underlying
	graded algebra of forms. A linear resolution of its quadratic
	approximation identifies symbol cohomology with graded Tor and
	relates the least degree of a higher relation to the first
	nonacyclic symbol order for the regular coefficient module.
	Connections arise as first-jet splittings, with curvature measuring
	the obstruction to holonomicity of their second iteration.
	Flatness is characterized by compatible splittings at all orders,
	infinite-jet coactions and representations of the fundamental
	groupoid. For connections with mutually inverse edge transports,
	we construct universal flat subobjects and quotients.
\end{abstract}
\par\smallskip
{\small\noindent\textbf{2020 Mathematics Subject Classification.} 58A20, 53A70; 16S37, 53C05, 18C15, 55U10.\par
\par}
\medskip

The purpose of a jet is to describe the local behaviour of a
section. On a simplicial complex, we organize local data along
edge paths. Two elementary transformations of such paths are
allowed: removing or inserting a step along an edge followed
by its reverse, and replacing two successive edges of a
triangular face by the third edge or vice versa. At order $r$, we consider paths consisting of at most $r$ edges. Two such paths are regarded as equivalent if one can be transformed into the other without ever exceeding this length bound. Consequently, paths that are distinct at one order may become equivalent at a higher order.

This leads to two questions: how the equivalence classes of
paths change as the jet order increases, and how to determine
whether a given jet field comes from a single section.
The construction developed in this paper provides a common
framework for both questions.

At a fixed order, a jet at a vertex assigns to each path class
starting at that vertex a value in the fiber over its final vertex.
As the order increases, new path classes may appear, while previously
distinct classes may become identified. A lower-order jet can be
extended to a higher order if and only if it assigns equal values
to the classes that become identified at that order. Consequently,
the natural projections from higher-order jets to lower-order jets
need not be surjective, even on a finite contractible simplicial
complex. The kernel of an order projection describes the freedom
in choosing an extension when one exists, whereas its cokernel
measures the obstruction to the existence of an extension.
This distinction is retained throughout the categorical,
differential and cohomological constructions.

\subsection*{The construction and main results}

We first develop a categorical framework for the bounded-path
construction. A correspondence $X\xleftarrow{s}N\xrightarrow{t}Y$
determines a functor $s_*t^*$ by pulling coefficients back along
$t$ and then applying the right adjoint to pullback along $s$.
Under the Beck--Chevalley condition, composition of correspondences
is compatible with composition of the associated functors.

A filtered system of correspondences gives rise to the jet
functors $\J^r$, the order projections $\pi^{r,m}$ and the
structural morphisms
$\delta_{r,s}:\J^{r+s}\to\J^r\J^s$, which relate jets of order
$r+s$ to iterated jets of orders $r$ and $s$
(Theorem~\ref{cat:tower}). Since these morphisms relate different
orders, the entire inverse system defines a comonad on the
pro-category, without requiring inverse limits in the original
coefficient category (Theorem~\ref{cat:procomonad}).
A second construction uses the colimit of the correspondences
to obtain an infinite-order comonad in the original coefficient
category. Under the required adjunction, colimit, base-change
and descent hypotheses, its underlying functor is the inverse
limit of the jet functors (Theorem~\ref{cat:infinite}).
These hypotheses hold for the coefficient categories of the
bounded-path model.

The bounded-path construction distinguishes three nested
families of jets:
\[
\Rj^rE\ \subseteq\ \J_\infty^rE\ \subseteq\ \J^rE.
\]
At a given vertex, a jet can be realized by a section if and
only if its values depend only on the final vertices of the
paths. Such jets form $\Rj^rE$. They admit compatible extensions
to all higher orders, but the existence of these extensions
does not require pointwise realizability. All jets admitting
compatible extensions form $\J_\infty^rE$, while $\J^rE$
contains all bounded-path jet data of order $r$.

A linear operator from sections of $E$ to sections of $F$
whose value at each vertex depends only on the restriction
of a section to the ball of radius $r$ is uniquely represented
by a morphism $\Rj^rE\to F$
(Proposition~\ref{jet:realizable}).
The obstructions to extending jets between orders are described
by the relation spaces associated with the order projections
(Proposition~\ref{jet:projections}).
The family $\J_\infty^rE$ is the maximal subsystem with
surjective order projections
(Theorem~\ref{jet:extendible-tower}).
These are conditions on jets at individual vertices; holonomicity
of a jet field requires that all its values arise by prolongation
of one and the same section.

To express this compatibility between vertices, we use the
normalized simplicial differential calculus. For this calculus,
the bounded-path jet functors are naturally isomorphic to the
holonomic jet functors of Flood--Mantegazza--Winther in every
order. These isomorphisms preserve prolongations, projections
and structural morphisms, and hence identify the entire systems
of jet functors (Theorem~\ref{dif:fmw}).
The Spencer operator then provides a differential criterion
for holonomicity: a jet field is the prolongation of a section
if and only if it is annihilated by this operator
(Theorem~\ref{dif:spencer}).

To investigate exactness beyond the beginning of the Spencer
complex, we construct an augmented bar complex with a natural
contracting homotopy (Theorem~\ref{sp:bar-resolution}).
Restriction to a simplicial subset gives the Spencer complex,
whose positive-degree cohomology is described by the corresponding
relative complex (Theorem~\ref{sp:relative}).
At infinite order, this description becomes topological:
the Spencer complex is canonically isomorphic to a product of
normalized cochain complexes on universal covers, with constant
coefficients in the corresponding fibers
(Theorem~\ref{sp:infinite-cover}).

At finite order, we study how the Spencer complex changes
as the jet order increases. For $r\geq 1$, the symbol complex
of order $r$ is the kernel of the natural morphism from the
Spencer complex of order $r$ to that of order $r-1$.
It isolates the data that disappear when the order is reduced
by one. In the bounded-path model, this complex decomposes
into elementary subcomplexes indexed by edge paths before
passing to equivalence classes. The decomposition gives the
explicit cohomology formula \eqref{sp:symbol-cohomology} and
a geometric criterion for acyclicity: all positive-order
symbol complexes are acyclic for every coefficient family
if and only if any two distinct maximal simplices have at
most one vertex in common
(Theorem~\ref{sp:symbol-criterion}).
Under this condition, all order projections are surjective
and all augmented Spencer complexes are exact.

The same incidence condition is equivalent to the graded
algebra of forms being quadratic, meaning that its defining
relations are generated in degree two, and also to this
algebra being Koszul (Theorem~\ref{sp:quadratic-koszul}).
Let $A=\kk^V$, where $V$ is the vertex set of the complex.
We construct an explicit linear resolution of $A$ over the
quadratic approximation of the algebra of forms.
Extension of scalars to the algebra of forms, followed by
tensoring over $A$ with the coefficient module and taking
homogeneous components, yields the symbol complexes, up to
reindexing and the corresponding sign convention.
This identifies their cohomology with graded Tor groups
(Theorem~\ref{sp:symbol-tor}). If the quadratic relations do
not generate all the defining relations, the lowest degree
of an additional relation is exactly the first order at
which the symbol complex with the regular coefficient
module $E=A$ fails to be acyclic
(Corollary~\ref{sp:first-obstruction}).

The boundary of a tetrahedron, $K=\partial\Delta^3$, illustrates
the distinction between extension and exactness. All order
projections are surjective, yet the Spencer complex has
nontrivial cohomology in degree two for nonzero coefficients
at every order $r\geq3$. This distinction reflects the geometry
of the two constructions: the path relations depend only
on the two-dimensional skeleton, whereas the Spencer and
symbol complexes involve simplices of all dimensions.

The jet construction also provides a geometric description
of connections. A splitting of the first jet sequence determines
a linear transport map $P_{xy}:E_x\to E_y$ for each oriented
edge, and composition of these maps defines transport along
edge paths. Curvature measures the failure of transport to
respect the elementary path relations: transport along an
edge and back must give the identity, and transport along
two sides of a triangular face must agree with transport
along the third side. Curvature vanishes precisely when
the iterated first-order splitting factors through the
second-order jets (Theorem~\ref{con:curvature}).

Flatness is equivalent to the existence of splittings at
all orders that extend the given first-order splitting and
are compatible with the order projections and structural
morphisms. Equivalently, the transport maps define a
representation of the fundamental groupoid, or the connection
extends to a coaction of the infinite-order jet comonad
(Proposition~\ref{con:flat-representations}).

For connections whose transports along oppositely oriented
edges are mutually inverse, we construct a universal flat
subobject and a universal flat quotient. Every morphism
from a flat connection factors uniquely through the flat
subobject, and every morphism to a flat connection factors
uniquely through the flat quotient
(Theorem~\ref{con:flat-adjunctions}).
Flat connections are also equivalent to diagrams of vector
spaces on the face category in which every face inclusion
is represented by an isomorphism
(Proposition~\ref{con:face-localization}).
These constructions do not require the positive-degree
Spencer cohomology of the underlying complex to vanish.

\subsection*{Relation to established constructions}

The categorical description of jets developed here builds on the
correspondence and comonadic approaches of Kock, Marvan and
Khavkine--Schreiber \cite{Kock1980,KockSGM,Marvan1987,KS}.
Our categorical framework specifies the hypotheses under which
these approaches apply to the bounded-path system and its
infinite-order realizations.

In the triangular discretization of field theory
of~\cite[\S5.1]{MarsdenPatrickShkoller1998}, a first jet
records the field values at the three vertices of a triangle.
Here jets are based at vertices: the first-order coordinates
record values at a vertex and its neighbours, while the
higher-order coordinates are indexed by bounded path classes.

The use of a length bound on intermediate paths is related to
filling-length problems \cite{GerstenRiley2002,BridsonRiley2007}.
In the present construction, this bound determines the equivalence
relation at each jet order and thereby the structure of the entire
system of jet functors. The general description of holonomic
noncommutative jets in terms of adjacent kernel conditions is due
to Flood--Mantegazza--Winther \cite{FMW,Symbols,Higher}.
For the normalized simplicial differential calculus used here
\cite{DMH}, we obtain a geometric realization of their holonomic
jet functors in terms of bounded-path classes.

The study of Spencer cohomology uses standard methods of
homological algebra and algebraic topology, including bar
contractions, relative long exact sequences and universal
coefficient arguments \cite{Dugger,Hatcher}. The description of
jets admitting compatible extensions relies on the passage to
stable images \cite{StacksML}. The contribution of the present
work is the construction of a bar model from blocks of paths
subject to a length bound, its simplicial restriction yielding
the Spencer complex, and the compatibility of these constructions
with changes of order.

The algebraic analysis is carried out over the semisimple
vertex algebra $A=\kk^{V(K)}$ and uses standard methods of
Koszul theory and homological algebra \cite{BGS1996}.
The geometric structure of the simplicial complex determines
both quadraticity and Koszulness of the algebra of forms.
The decomposition indexed by edge paths gives an explicit
computation of symbol cohomology and its interpretation in
terms of graded Tor groups associated with the passage from
the quadratic approximation to the algebra of forms.

The connection formulas are related to the constructions
and conventions of \cite{BEHS,Higher,Schubel2018}.
The universal flat subobject and quotient are concrete
realizations of the standard adjunctions for representations
along a groupoid quotient \cite{Riehl2016}. In the present
setting, these constructions admit explicit descriptions
in terms of edge transports and holonomy around triangular
faces.

\subsection*{Conventions, scope and organization}

The categorical constructions are formulated under explicit
hypotheses on the coefficient categories and the associated
adjunctions. The bounded-path model is developed over an
arbitrary field $\kk$, with no finite-dimensionality assumption
on the coefficient fibers. The equivalence between families
of vector spaces indexed by $V$ and modules over $\kk^V$ is
used only when $V$ is finite. The Spencer differentials are
in general only $\kk$-linear, whereas the symbol differentials
are $A$-linear. The normalized cochain algebra used in the
differential calculus is associative but need not be graded
commutative. It should be distinguished from the oriented
simplicial cochains used for integration.

Sections~\ref{cat:section}--\ref{jet:section} develop the general
categorical construction and its bounded-path realization,
including pointwise realizability and extension to higher
orders. Section~\ref{dif:section} establishes the comparison
with holonomic jets for the normalized simplicial differential
calculus. Section~\ref{sp:section} studies the Spencer and symbol
complexes, their cohomology and exactness.
Section~\ref{con:section} develops the theory of connections
from the first- and second-order jet structures.

Appendix~\ref{app:technical} establishes a chain homotopy
equivalence between normalized and oriented simplicial chains,
used in Theorem~\ref{sp:infinite-cover} and
Example~\ref{dif:nonexactness}. It also proves that the images
of the order projections stabilize beyond a finite order
depending only on the simplicial complex and the target order,
independently of the coefficient family.

A companion paper uses the description of realizable jets,
initial Spencer exactness and the connection formulas to study
local variational problems and comparisons with smooth geometry.
The present work is independent of the results of that paper.
\section{Bundles and geometric correspondences}
\label{cat:section}

\subsection{Bases, coefficients and sections}

Fix a field $\kk$. The basic geometric object of our discrete
theory is a finite abstract simplicial complex $K$, that is,
a finite family of nonempty finite sets closed under passage
to nonempty subsets. We denote its vertex set by $V(K)$.
A simplicial map $f:K\to L$ is a map
$f:V(K)\to V(L)$ that sends every simplex of $K$ to a simplex
of $L$. Such a map need not be injective on the vertices of
a simplex. No ordering of the vertices is assumed.

For a set $X$, regarded as a discrete category, let
$\Fam_\kk(X)=\Vect_\kk^X$, where $\Vect_\kk$ denotes the
category of all vector spaces over $\kk$.
An object of $\Fam_\kk(X)$ is a family of vector spaces
$E=(E_x)_{x\in X}$, and a morphism $h:E\to F$ is a family
of linear maps $h_x:E_x\to F_x$.
The space of sections of $E$ is
$\Gamma_X E=\prod_{x\in X}E_x$.
We write $\Hom_X$ for the morphism sets in $\Fam_\kk(X)$.

Every map of sets $f:X\to Y$ defines a pullback functor
$f^*:\Fam_\kk(Y)\to\Fam_\kk(X)$ by
$(f^*F)_x=F_{f(x)}$.
By a bundle over a simplicial complex $K$ we mean an object
of $\Fam_\kk(V(K))$. No connection is included in the
definition of a bundle.
For bundles $E$ over $K$ and $F$ over $L$, a bundle morphism
over a simplicial map $f:K\to L$ is a morphism $E\to f^*F$.

The pullback functor $f^*$ has a right adjoint $f_*$, given
by taking products over the fibers of $f$. Thus
\begin{equation}\label{cat:family-adjunction}
	(f_*E)_y=\prod_{x\in f^{-1}(y)}E_x,\qquad
	\Hom_X(f^*F,E)\simeq\Hom_Y(F,f_*E),
\end{equation}
where the bijection is natural in $E$ and $F$.
The empty product is the zero vector space.
We allow vector spaces of arbitrary dimension throughout,
since the infinite-order jet construction may involve
infinite products even when the underlying simplicial
complex is finite.

When the vertex set $V$ is finite, we can also describe bundles
in algebraic terms. Let $A=\kk^V$ be the algebra of functions
on $V$ with pointwise multiplication. For a family
$E=(E_x)_{x\in V}$, its space of sections $\Gamma_V E$
becomes a left $A$-module under the action
$(as)_x=a_xs_x$.

Conversely, every left $A$-module $M$ determines a family
of vector spaces $E_x=e_xM$, where $e_x$ is the characteristic
function of the vertex $x$. The identities
$1=\sum_{x\in V}e_x$ and $e_xe_y=0$ for $x\ne y$
give a canonical decomposition
\[
M=\bigoplus_{x\in V}e_xM.
\]
These constructions are mutually inverse up to natural
isomorphism and establish an equivalence between
$\Fam_\kk(V)$ and the category of left $A$-modules.
Since $A$ is a finite product of fields, it is semisimple
and every $A$-module is flat. Throughout the paper, we use
this equivalence only for finite vertex sets.

\begin{lemma}\label{cat:reduced-diagonal}
	Let $V$ be finite and $A=\kk^V$. The ideal of the diagonal
	\[
	I=\ker(m:A\otimes_\kk A\to A),
	\qquad m(a\otimes b)=ab,
	\]
	is idempotent, that is, $I^2=I$. Consequently,
	\[
	(A\otimes_\kk A)/I^{r+1}\simeq A
	\qquad \text{for every } r\geq 0,
	\]
	and the module of K\"ahler differentials
	$\Omega^1_{A/\kk}=I/I^2$ vanishes.
\end{lemma}
\begin{proof}
	Under the canonical identification
	$A\otimes_\kk A\simeq\kk^{V\times V}$, the multiplication map
	$m$ is restriction to the diagonal $\Delta_V\subseteq V\times V$.
	Thus $I$ consists of functions vanishing on $\Delta_V$ and is
	generated by the characteristic function of its complement.
	Since this function is idempotent, we have $I^2=I$.
	The remaining assertions follow immediately.
\end{proof}

Thus the quotients by powers of the diagonal ideal are
independent of $r$. In contrast to smooth geometry, where
successive infinitesimal neighborhoods of the diagonal
provide the geometric basis for constructing jets of
different orders, the algebra of functions on a finite
set does not provide such a hierarchy. We shall construct
a discrete counterpart using correspondences between
vertices. To include both settings in a common framework,
we first introduce the necessary categorical notions.

Let $\cB$ be a category with fiber products. To each object
$X$ of $\cB$ we associate a category $\cA(X)$ of coefficients,
and to each morphism $f:X\to Y$ a pullback functor
$f^*:\cA(Y)\to\cA(X)$. More precisely, an \emph{indexed category}
of coefficients is a contravariant pseudofunctor
\[
\cA:\cB^{\op}\longrightarrow\mathsf{Cat},
\qquad X\longmapsto\cA(X),
\]
where $\mathsf{Cat}$ is the $2$-category of categories,
functors and natural transformations.

Successive pullbacks are related to pullback along a
composition by natural isomorphisms
\[
(gf)^*\simeq f^*g^*,
\qquad
\id_X^*\simeq\id_{\cA(X)}.
\]
These isomorphisms satisfy the usual coherence conditions.
For three composable morphisms $f,g,h$, the two induced
natural isomorphisms
\[
(hgf)^*\longrightarrow f^*g^*h^*
\]
coincide, and the isomorphisms associated with identity
morphisms satisfy the corresponding unit identities.
For the relation between indexed categories and Grothendieck
fibrations, see \cite{Shulman}.

We work with fixed compatible universes and assume that
all categories are locally small. From now on, $\Hom_X$
denotes the morphism sets in $\cA(X)$. To simplify notation,
we suppress the coherence isomorphisms in formulas involving
pullback functors.
To work with right adjoints to pullback functors, we choose
a class of morphisms in $\cB$, called \emph{admissible},
which contains all identity morphisms and is closed under
composition and pullback. For every admissible morphism
$f:X\to Y$, we assume that $f^*$ has a right adjoint
$f_*:\cA(X)\to\cA(Y)$. Thus there is a bijection
\[
\Hom_X(f^*F,E)\simeq\Hom_Y(F,f_*E),
\]
natural in $F\in\cA(Y)$ and $E\in\cA(X)$.
The unit and counit of the adjunction are natural
transformations
\[
\eta_f:\id_{\cA(Y)}\longrightarrow f_*f^*,
\qquad
\varepsilon_f:f^*f_*\longrightarrow\id_{\cA(X)}.
\]
They satisfy the triangle identities
\[
\varepsilon_{f,f^*F}\,f^*(\eta_{f,F})=\id_{f^*F},
\qquad
f_*(\varepsilon_{f,E})\,\eta_{f,f_*E}=\id_{f_*E}.
\]
We use the usual conventions for adjunctions \cite{KS}.

The notion of a section can also be expressed in categorical
terms. For each object $X$ of $\cB$, choose a distinguished
object $\mathbf1_X\in\cA(X)$ together with coherent
isomorphisms $f^*\mathbf1_Y\simeq\mathbf1_X$.
For $E\in\cA(X)$, define
\[
\Gamma_X E=\Hom_X(\mathbf1_X,E).
\]

In the category of families of vector spaces, $\mathbf1_X$
is the constant family with fiber $\kk$. This recovers the
space of sections $\prod_{x\in X}E_x$ introduced above.
For sheaves of modules on a ringed space, the corresponding
choice is the structure sheaf, regarded as a module over
itself. In both cases, the distinguished object used to
define sections is not required to be terminal.

Another example is the slice category $\cB/X$, whose objects
are morphisms $a:Y\to X$ and whose morphisms from $(Y,a)$
to $(Z,b)$ are arrows $h:Y\to Z$ satisfying $bh=a$
\cite{KS}. Here the distinguished object is the terminal
object $\id_X:X\to X$. A section of $a:Y\to X$ is therefore
a morphism $u:X\to Y$ satisfying $au=\id_X$.

These examples show how the categorical definition of
sections encompasses different geometric settings.
The coefficient categories and the required adjunctions
will be specified in each realization of the general
construction.

\subsection{The functor associated with a correspondence}

A \emph{correspondence} from $X$ to $Y$ consists of an object
$N$ of $\cB$ together with two morphisms
\begin{equation}\label{cat:correspondence-diagram}
	\begin{tikzcd}[column sep=large]
		X & N\arrow[l,"s"']\arrow[r,"t"] & Y.
	\end{tikzcd}
\end{equation}
We also denote this correspondence by $N:X\rightsquigarrow Y$.
A morphism between two correspondences with the same endpoints
is a morphism $\theta:N\to N'$ commuting with both structure
maps, that is, $s'\theta=s$ and $t'\theta=t$.

Suppose that $s$ is admissible. Given an object $E\in\cA(Y)$,
we first pull it back along $t$ to obtain an object of $\cA(N)$
and then apply the right adjoint $s_*$ to obtain an object
of $\cA(X)$. This defines a functor
$\J_N:\cA(Y)\to\cA(X)$ associated with the correspondence.
The counit of the adjunction $s^*\dashv s_*$ provides
a natural evaluation map over $N$:
\begin{equation}\label{cat:observation-functor}
	\J_NE=s_*t^*E,\qquad
	\operatorname{ev}_{N,E}:s^*\J_NE=s^*s_*t^*E
	\xrightarrow{\varepsilon_s}t^*E.
\end{equation}
% BEGIN ADDITION: correspondence-coordinates
For families of vector spaces over sets, this construction has
the form
\[
 (\J_NE)_x=\prod_{\nu\in s^{-1}(x)}E_{t(\nu)}.
\]
Each element of the correspondence contributes one coordinate,
lying in the fiber over its target. In the path model, these
coordinates will be indexed by path classes starting at $x$.
% END ADDITION: correspondence-coordinates

This construction is used in Kock's description of jets
of sections \cite{KockSGM}.

\begin{proposition}[Universal property of the correspondence functor]
	\label{cat:universal}
	Let $N:X\rightsquigarrow Y$ be a correspondence with admissible
	source map $s$. For $F\in\cA(X)$ and $E\in\cA(Y)$, there is a
	bijection, natural in both $F$ and $E$,
	\begin{equation}\label{cat:universal-hom}
		\Hom_X(F,\J_NE)\simeq\Hom_N(s^*F,t^*E).
	\end{equation}
	In other words, every morphism $u:s^*F\to t^*E$ determines
	a unique morphism $\widetilde u:F\to\J_NE$ such that the
	following diagram in $\cA(N)$ commutes:
	\begin{equation}\label{cat:evaluation-diagram}
		\begin{tikzcd}[column sep=large,row sep=large]
			s^*F\arrow[r,"s^*\widetilde u"]\arrow[dr,"u"'] &
			s^*\J_NE\arrow[d,"\operatorname{ev}_{N,E}"]\\
			&t^*E.
		\end{tikzcd}
	\end{equation}
	
	Taking $F=\mathbf1_X$, pullback of sections along $t$
	induces a map of section sets, natural in $E$, called
	\emph{prolongation}:
	\begin{equation}\label{cat:prolongation}
		j_N:\Gamma_YE\longrightarrow\Gamma_X\J_NE.
	\end{equation}
	
	For a morphism of correspondences $\theta:N\to N'$
	with admissible source maps, pullback along $\theta$
	induces a natural transformation, called restriction,
	\begin{equation}\label{cat:restriction}
		\operatorname{res}_\theta:\J_{N'}\longrightarrow\J_N,
		\qquad (\Gamma_X\operatorname{res}_\theta)j_{N'}=j_N.
	\end{equation}
	The restriction transformations are contravariantly
	functorial in the correspondence.
\end{proposition}
\begin{proof}
	The bijection~\eqref{cat:universal-hom} follows directly
	from the adjunction $s^*\dashv s_*$. It sends a morphism
	$\widetilde u:F\to\J_NE$ to
	$\operatorname{ev}_{N,E}s^*\widetilde u$, while its inverse
	sends $u:s^*F\to t^*E$ to $s_*u\,\eta_{s,F}$.
	The triangle identities ensure that these two operations
	are mutually inverse. This proves the universal property
	expressed by~\eqref{cat:evaluation-diagram}.
	
	Given a section $\sigma:\mathbf1_Y\to E$, its pullback along
	$t$ is a morphism $t^*\sigma:\mathbf1_N\to t^*E$, where we
	use the coherent identification
	$t^*\mathbf1_Y\simeq\mathbf1_N\simeq s^*\mathbf1_X$.
	Applying~\eqref{cat:universal-hom} with $F=\mathbf1_X$
	gives a unique morphism $j_N\sigma:\mathbf1_X\to\J_NE$.
	Naturality of the adjunction implies that, for every
	morphism $h:E\to E'$,
	\[
	\Gamma_X(\J_Nh)(j_N\sigma)=j_N(h\sigma).
	\]
	Thus prolongation is natural in $E$.
	
	Now let $\theta:N\to N'$ be a morphism of correspondences.
	Since $s'\theta=s$ and $t'\theta=t$, pullback along $\theta$
	induces a map
	\[
	\Hom_{N'}(s'^*F,t'^*E)
	\longrightarrow
	\Hom_N(s^*F,t^*E).
	\]
	By~\eqref{cat:universal-hom}, this gives a map
	\[
	\Hom_X(F,\J_{N'}E)\longrightarrow\Hom_X(F,\J_NE),
	\]
	natural in $F$ and $E$. The Yoneda lemma therefore yields
	the natural transformation
	$\operatorname{res}_\theta:\J_{N'}\to\J_N$.
	
	Functoriality of pullback gives
	$\operatorname{res}_{\id_N}=\id_{\J_N}$ and, for composable
	morphisms $\zeta:N''\to N$ and $\theta:N\to N'$,
	\[
	\operatorname{res}_{\theta\zeta}
	=\operatorname{res}_\zeta\operatorname{res}_\theta.
	\]
	Moreover, pulling back $t'^*\sigma$ along $\theta$ gives
	$t^*\sigma$. Under the universal bijection, this is precisely
	the compatibility of restriction with prolongation.
	Only the pullback functor $\theta^*$ is used in this
	construction; no right adjoint to it is required.
\end{proof}

The universal property~\eqref{cat:universal-hom} describes
morphisms over the correspondence $N$. It does not imply that
an operator $D:\Gamma_Y E\to\Gamma_X F$ on sections admits
a unique representation of the form
\[
D=\Gamma_X(P)\circ j_N,\qquad P:\J_NE\to F.
\]

Even when $X=Y$, prolongation need not be induced by a
morphism $E\to\J_NE$ in the coefficient category.
Indeed, for bundles over a finite vertex set $V$, a bundle
morphism over the identity acts separately on each fiber,
whereas the prolongation at one vertex may depend on the
values of a section at other vertices. Thus $j_N$ is
$\kk$-linear but need not be $A$-linear, where $A=\kk^V$.

\subsection{Composition of correspondences and base change}

Let $N:X\rightsquigarrow Y$ and $M:Y\rightsquigarrow Z$
be two correspondences with admissible source maps $s$ and $u$.
To compose them, we form the fiber product of the target map
$t:N\to Y$ of the first correspondence and the source map
$u:M\to Y$ of the second:
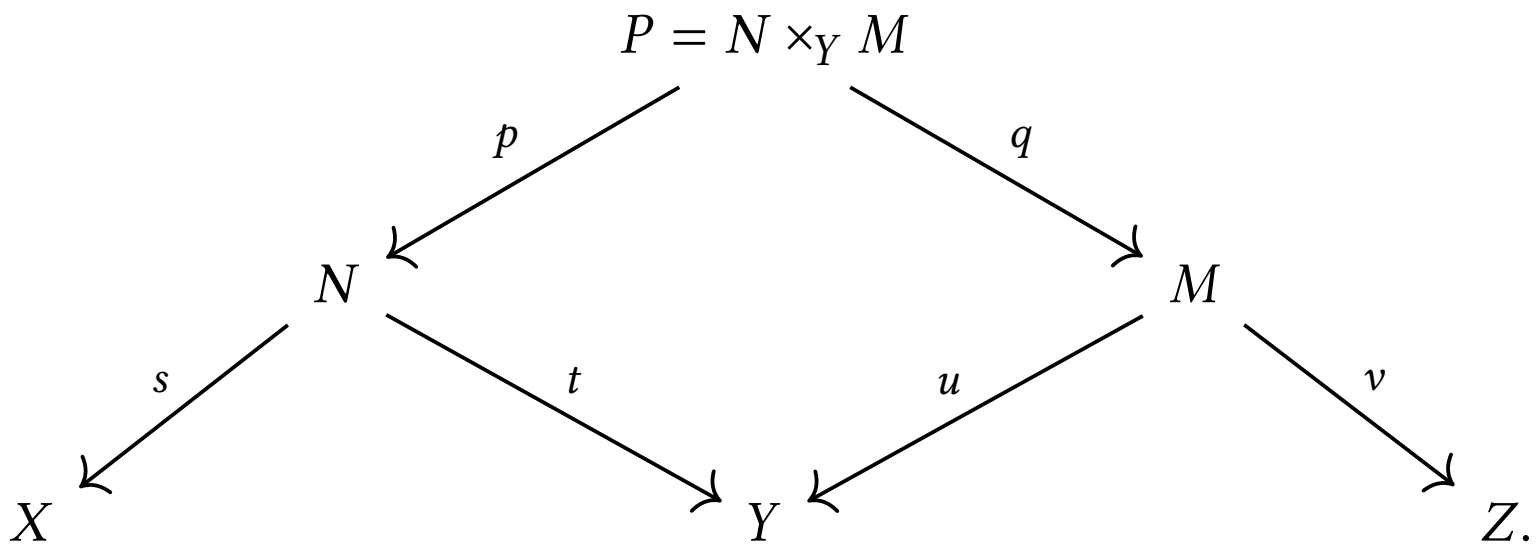
\begin{equation}\label{cat:pullback-diagram}
	\begin{tikzcd}[column sep=large,row sep=large]
		&& P=N\times_YM\arrow[dl,"p"']\arrow[dr,"q"] &&\\
		&N\arrow[dl,"s"']\arrow[dr,"t"]&&M\arrow[dl,"u"']\arrow[dr,"v"]&\\
		X&&Y&&Z.
	\end{tikzcd}
\end{equation}
The composite correspondence from $X$ to $Z$ is then
\[
X\xleftarrow{sp}P\xrightarrow{vq}Z.
\]
The square with vertices $P,N,M,Y$ is cartesian. Since $p$
is obtained from the admissible morphism $u$ by base change
along $t$, it is also admissible and the right adjoint $p_*$
is defined.

The commutativity of the square gives a natural isomorphism
$p^*t^*\simeq q^*u^*$. Composing this isomorphism with the
counit of the adjunction $u^*\dashv u_*$ gives a natural
transformation
\[
p^*t^*u_*\simeq q^*u^*u_*
\xrightarrow{q^*\varepsilon_u}q^*.
\]
Under the adjunction $p^*\dashv p_*$, this determines the
canonical base-change transformation
\begin{equation}\label{cat:bc}
	\beta_{t,u}:t^*u_*\longrightarrow p_*q^*.
\end{equation}
The \emph{Beck--Chevalley condition} requires this transformation
to be an isomorphism \cite{Shulman}. When this condition holds,
pullback along $t$ after applying $u_*$ is naturally equivalent
to pullback along $q$ followed by $p_*$. This compatibility
is a property of the indexed category on the given square
and does not follow from the square being cartesian alone.

\begin{proposition}\label{cat:composition}
	Suppose that the pullback square in
	\eqref{cat:pullback-diagram} satisfies the Beck--Chevalley
	condition. Then composition of the associated functors
	agrees with composition of the correspondences through
	a canonical natural isomorphism
	\begin{equation}\label{cat:composition-isomorphism}
		\Lambda_{N,M}:\J_N\J_M=s_*t^*u_*v^*
		\xrightarrow{\ \simeq\ }(sp)_*(vq)^*=\J_P.
	\end{equation}
	Whenever the relevant Beck--Chevalley conditions hold,
	these isomorphisms are compatible with the canonical
	associativity and unit isomorphisms for composition
	of correspondences, as well as with the restriction
	transformations induced by morphisms of correspondences.
\end{proposition}
\begin{proof}
	Applying $s_*$ to the base-change isomorphism~\eqref{cat:bc}
	at $v^*E$ and using the canonical isomorphisms
	$s_*p_*\simeq(sp)_*$ and $q^*v^*\simeq(vq)^*$, we obtain
	$\Lambda_{N,M}$.
	
	By the universal property~\eqref{cat:universal-hom}, this
	isomorphism is uniquely determined by its adjoint morphism
	in $\cA(P)$, which is given by successive evaluation:
	\[
	\begin{aligned}
		(sp)^*\J_N\J_ME
		&\xrightarrow{\ p^*\operatorname{ev}_{N,\J_ME}\ }
		p^*t^*\J_ME\simeq q^*u^*\J_ME\\
		&\xrightarrow{\ q^*\operatorname{ev}_{M,E}\ }(vq)^*E.
	\end{aligned}
	\]
	
	Now consider a third correspondence $L:Z\rightsquigarrow W$.
	Using the canonical identifications of the iterated fiber
	products with $Q=N\times_YM\times_ZL$, both parenthesizations
	give a morphism $\J_N\J_M\J_LE\to\J_QE$.
	For $(N,M),L$, the adjoint morphism is obtained by successively
	applying the pullbacks of the evaluation maps for $N$, $M$
	and $L$. For $N,(M,L)$, naturality of the evaluation map for
	$N$ with respect to $\Lambda_{M,L,E}$ gives the same composite.
	Since the two morphisms have the same adjoint, they coincide.
	This proves compatibility with associativity.
	
	For an identity correspondence, the evaluation map is the
	identity under the canonical identifications. The same
	description by successive evaluation therefore gives the
	unit identities.
	
	Finally, let $\theta:N\to N'$ and $\phi:M\to M'$ be
	morphisms of correspondences with fixed endpoints, and let
	$\psi:P\to P'$ be the induced morphism of fiber products.
	By the construction of the restriction transformations,
	evaluating after restriction is equivalent to pulling back
	the evaluation map. Hence composing the functors first
	and then restricting along $\psi$ gives the same adjoint
	morphism as restricting both factors before composition.
	The universal property implies that these two constructions
	agree, proving compatibility of $\Lambda$ with restriction.

For families of vector spaces, the Beck--Chevalley condition
holds for every pullback square of sets. Indeed, for
$H\in\Fam_\kk(M)$ and $n\in N$, we have
\[
(t^*u_*H)_n
=\prod_{m:\,u(m)=t(n)}H_m,
\qquad
(p_*q^*H)_n
=\prod_{(n,m)\in P}H_m,
\]
where the second product is taken over pairs with first
coordinate $n$. The canonical transformation
$\beta_{t,u}$ identifies the corresponding factors and
is therefore an isomorphism. Consequently, in this setting
$\Lambda_{N,M}$ is the canonical identification of an
iterated product with the product indexed by pairs
$(n,m)$ satisfying $t(n)=u(m)$.
\end{proof}

Let $N_X:X\rightsquigarrow X$ and $N_Y:Y\rightsquigarrow Y$
be correspondences with admissible source maps $s_X$ and $s_Y$.
A morphism from $N_X$ to $N_Y$ over a morphism $f:X\to Y$
is a morphism $\phi:N_X\to N_Y$ in $\cB$ making the following
diagram commute:
\begin{equation}\label{cat:base-map-diagram}
	\begin{tikzcd}[column sep=large,row sep=large]
		X\arrow[d,"f"'] &N_X\arrow[l,"s_X"']\arrow[r,"t_X"]\arrow[d,"\phi"]
		&X\arrow[d,"f"]\\
		Y&N_Y\arrow[l,"s_Y"]\arrow[r,"t_Y"']&Y.
	\end{tikzcd}
\end{equation}

For $E\in\cA(Y)$, pulling back the evaluation map for $N_Y$
along $\phi$ gives the composite
\[
\begin{aligned}
	s_X^*f^*\J_{N_Y}E
	&\simeq\phi^*s_Y^*\J_{N_Y}E\\
	&\xrightarrow{\ \phi^*\operatorname{ev}_{N_Y,E}\ }
	\phi^*t_Y^*E
	\simeq t_X^*f^*E.
\end{aligned}
\]
Under the adjunction $s_X^*\dashv s_{X*}$, this composite
determines a morphism
\begin{equation}\label{cat:base-change}
	\beta_{f,E}:f^*\J_{N_Y}E\longrightarrow\J_{N_X}f^*E,
\end{equation}
natural in $E$. The notation $\beta_f$ suppresses the
dependence on the chosen morphism $\phi$.

The construction of $\beta_f$ requires only the commutativity
of the diagram~\eqref{cat:base-map-diagram}, not that its
squares be cartesian. If the left square is cartesian and
satisfies the Beck--Chevalley condition~\eqref{cat:bc},
then $\beta_f$ is a natural isomorphism.

Now consider successive morphisms of correspondences
$\phi:N_X\to N_Y$ over $f:X\to Y$ and
$\psi:N_Y\to N_Z$ over $g:Y\to Z$. The transformation
associated with their composite satisfies
\[
\beta_{gf,E}=\beta_{f,g^*E}\,f^*(\beta_{g,E}).
\]
Indeed, under the adjunction $s_X^*\dashv s_{X*}$,
both sides correspond to the pullback of the evaluation
map for $N_Z$ along $\psi\phi$. Their equality therefore
follows from the universal property
\eqref{cat:universal-hom}.

\subsection{The inverse system of jet functors}

\begin{definition}\label{cat:filtered-system}
	A \emph{filtered system of correspondences} over $X$ consists
	of correspondences
	\[
	X\xleftarrow{s_r}N_r\xrightarrow{t_r}X,
	\qquad r\ge0,
	\]
	with admissible source maps $s_r$, transition morphisms
	\[
	i_{m,r}:N_m\longrightarrow N_r,\qquad m\le r,
	\]
	and composition morphisms
	\[
	\mu_{r,s}:P_{r,s}=N_r\times_{t_r,X,s_s}N_s
	\longrightarrow N_{r+s},
	\]
	where all indices are nonnegative integers.
	
	These data satisfy the following conditions.
	
	\begin{enumerate}
		\item The correspondence of order zero is the identity
		correspondence:
		\[
		N_0=X,\qquad s_0=t_0=\id_X.
		\]
		
		\item The transition morphisms preserve both endpoints:
		\[
		s_ri_{m,r}=s_m,\qquad t_ri_{m,r}=t_m,
		\]
		and satisfy
		\[
		i_{r,r}=\id_{N_r},\qquad
		i_{r,q}i_{m,r}=i_{m,q}\quad(m\le r\le q).
		\]
		
		\item The composition morphisms preserve the outer endpoints:
		\[
		s_{r+s}\mu_{r,s}=s_rp,\qquad
		t_{r+s}\mu_{r,s}=t_sq,
		\]
		where $p$ and $q$ are the projections from $P_{r,s}$.
		Composition is associative, in the sense that
		\[
		\mu_{r+s,\ell}(\mu_{r,s}\times\id_{N_\ell})
		=
		\mu_{r,s+\ell}(\id_{N_r}\times\mu_{s,\ell})
		\]
		on the common triple fiber product.
		Moreover,
		\[
		\mu_{0,r}=\mu_{r,0}=\id_{N_r}
		\]
		under the canonical identifications
		$N_0\times_XN_r\simeq N_r\simeq N_r\times_XN_0$.
		
		\item Composition is compatible with the transition morphisms:
		for $r\le r'$ and $s\le s'$,
		\[
		\mu_{r',s'}(i_{r,r'}\times i_{s,s'})
		=i_{r+s,r'+s'}\mu_{r,s}.
		\]
	\end{enumerate}
	
	The transition morphisms $i_{m,r}$ are not required to be
	monomorphisms. In particular, for correspondences of sets,
	they need not be injective.
\end{definition}

\begin{theorem}[Finite-order structures]\label{cat:tower}
Let $(N_r,i_{m,r},\mu_{r,s})$ be a filtered system of
correspondences as in Definition~\ref{cat:filtered-system}.
Assume that the Beck--Chevalley condition holds for the
pullback squares involved in forming double and triple
products of these correspondences.

The endofunctors
\[
\J^r=\J_{N_r}=s_{r*}t_r^*,
\qquad r\ge0,
\]
of $\cA(X)$, called the \emph{jet functors of order $r$},
form an inverse system with natural transition transformations
\[
\pi^{r,m}=\operatorname{res}_{i_{m,r}}:
\J^r\longrightarrow\J^m,\qquad m\le r.
\]
We identify $\J^0$ with $\id_{\cA(X)}$ via the canonical
isomorphism.

The composition morphisms $\mu_{r,s}$ induce natural
transformations
\begin{equation}\label{cat:delta}
	\delta_{r,s}:\J^{r+s}\longrightarrow\J^r\J^s,
	\qquad
	\delta_{r,s}=\Lambda_{N_r,N_s}^{-1}
	\operatorname{res}_{\mu_{r,s}}.
\end{equation}
These transformations are compatible with the transition
transformations and with prolongation, are coassociative,
and satisfy the counit identities.
\end{theorem}

We call $\pi^{r,m}$ the \emph{order projections}.
This terminology does not imply that their components
are epimorphisms; in particular, in the discrete model
the order projections need not be surjective.
We write $j^r=j_{N_r}$ for the corresponding prolongation.

For each $E\in\cA(X)$, the compatibility of $\delta_{r,s}$
with the order projections is expressed by the commutativity
of the following diagram in $\cA(X)$, for $m\le r$ and $n\le s$:
\begin{equation}\label{cat:order-diagram}
	\begin{tikzcd}[column sep=large,row sep=large]
		\J^{r+s}E
		\arrow[r,"\delta_{r,s,E}"]
		\arrow[d,"\pi^{r+s,m+n}_E"']
		&\J^r\J^sE
		\arrow[d,"\J^m(\pi^{s,n}_E)\,\pi^{r,m}_{\J^sE}"]\\
		\J^{m+n}E
		\arrow[r,"\delta_{m,n,E}"']
		&\J^m\J^nE.
	\end{tikzcd}
\end{equation}

Coassociativity is expressed by the commutativity of the diagram
\begin{equation}\label{cat:coassociativity}
	\begin{tikzcd}[column sep=large,row sep=large]
		\J^{r+s+t}E
		\arrow[r,"\delta_{r,s+t,E}"]
		\arrow[d,"\delta_{r+s,t,E}"']
		&\J^r\J^{s+t}E
		\arrow[d,"\J^r(\delta_{s,t,E})"]\\
		\J^{r+s}\J^tE
		\arrow[r,"\delta_{r,s,\J^tE}"']
		&\J^r\J^s\J^tE.
	\end{tikzcd}
\end{equation}

Writing $\epsilon_r=\pi^{r,0}:\J^r\to\id_{\cA(X)}$,
we have the counit identities
\begin{equation}\label{cat:counits}
	\begin{gathered}
		\J^r(\epsilon_{s,E})\delta_{r,s,E}
		=\pi^{r+s,r}_E,\qquad
		\epsilon_{r,\J^sE}\delta_{r,s,E}
		=\pi^{r+s,s}_E,\\
		\delta_{0,r}=\delta_{r,0}=\id_{\J^r}.
	\end{gathered}
\end{equation}

At the level of sections, we write $\Gamma=\Gamma_X$.
Compatibility of prolongation with iteration is expressed
by the following commutative diagram of section sets
(vector spaces in the discrete model):
\begin{equation}\label{cat:delta-prolongation}
	\begin{tikzcd}[column sep=large,row sep=large]
		\Gamma E
		\arrow[r,"j^{r+s}_E"]
		\arrow[d,"j^s_E"']
		&\Gamma\J^{r+s}E
		\arrow[d,"\Gamma(\delta_{r,s,E})"]\\
		\Gamma\J^sE
		\arrow[r,"j^r_{\J^sE}"']
		&\Gamma\J^r\J^sE.
	\end{tikzcd}
\end{equation}
Prolongation is also compatible with the order projections:
\[
\Gamma(\pi^{r,m}_E)j^r_E=j^m_E.
\]
In subsequent formulas on sections, we occasionally write
a morphism in the coefficient category in place of the
induced map on sections, omitting the application of
$\Gamma$. We specify separately whether a diagram is
taken in the coefficient category or at the level of
sections.

\begin{proof}[Proof of Theorem~\ref{cat:tower}]
	The inverse system identities for
	$\pi^{r,m}=\operatorname{res}_{i_{m,r}}$ and their compatibility
	with prolongation follow from Proposition~\ref{cat:universal}.
	The natural transformations $\delta_{r,s}$ are well-defined
	by Proposition~\ref{cat:composition} and the fact that
	$\mu_{r,s}$ preserves both endpoints.
	
	To verify the structural identities, fix $E\in\cA(X)$ and
	apply $\Hom_X(F,-)$ for arbitrary $F\in\cA(X)$.
	For $k=2,3$, successive adjunctions and Beck--Chevalley
	isomorphisms identify morphisms
	\[
	F\longrightarrow\J^{r_1}\cdots\J^{r_k}E
	\]
	with morphisms $S^*F\to T^*E$ over the fiber product
	$N_{r_1}\times_X\cdots\times_XN_{r_k}$, where $S$ and $T$
	are its outer source and target maps.
	By Proposition~\ref{cat:composition}, this identification
	is independent of parenthesization.
	
	Under these identifications, the two composites in
	\eqref{cat:order-diagram} induce restriction along
	\[
	i_{m+n,r+s}\mu_{m,n}
	\quad\text{and}\quad
	\mu_{r,s}(i_{m,r}\times i_{n,s}),
	\]
	respectively. These morphisms from $P_{m,n}$ to $N_{r+s}$
	coincide by compatibility of composition with the transition
	morphisms in Definition~\ref{cat:filtered-system}.
	
	Similarly, the two composites in
	\eqref{cat:coassociativity} induce restriction along
	\[
	\mu_{r,s+t}(\id_{N_r}\times\mu_{s,t})
	\quad\text{and}\quad
	\mu_{r+s,t}(\mu_{r,s}\times\id_{N_t}).
	\]
	These morphisms coincide by associativity of $\mu$.
	
	To prove the counit identities, apply compatibility with
	the transition morphisms to $(r,0)\le(r,s)$ and
	$(0,s)\le(r,s)$. This gives
	\[
	\begin{aligned}
		\mu_{r,s}(\id_{N_r}\times i_{0,s})
		&=i_{r,r+s}\mu_{r,0},\\
		\mu_{r,s}(i_{0,r}\times\id_{N_s})
		&=i_{s,r+s}\mu_{0,s}.
	\end{aligned}
	\]
	Under the canonical identifications $P_{r,0}\simeq N_r$
	and $P_{0,s}\simeq N_s$, the morphisms $\mu_{r,0}$ and
	$\mu_{0,s}$ are identities. Contravariant restriction
	along these composites therefore gives
	\[
	\begin{aligned}
		\J^r(\epsilon_{s,E})\delta_{r,s,E}
		&=\pi^{r+s,r}_E,\\
		\epsilon_{r,\J^sE}\delta_{r,s,E}
		&=\pi^{r+s,s}_E.
	\end{aligned}
	\]
	The same unit identifications give
	$\delta_{0,r}=\delta_{r,0}=\id_{\J^r}$.
	Since the corresponding morphisms under adjunction agree
	for every $F$, the structural identities hold in $\cA(X)$.
	
	Finally, under the canonical identification
	$\J^r\J^s\simeq\J_{P_{r,s}}$, the upper composite in
	\eqref{cat:delta-prolongation} becomes the prolongation
	$j_{P_{r,s}}$ by compatibility of restriction with
	prolongation. For a section $\sigma:\mathbf1_X\to E$,
	the successive evaluation description of
	$\Lambda_{N_r,N_s}$ shows that the lower composite
	also corresponds under adjunction to the pullback of
	$\sigma$ along the target map $P_{r,s}\to X$.
	The universal property of $\J_{P_{r,s}}$ therefore
	implies commutativity of~\eqref{cat:delta-prolongation}.
\end{proof}

Let $(N_r^X)$ and $(N_r^Y)$ be filtered systems of
correspondences over $X$ and $Y$, respectively, satisfying
the hypotheses of Theorem~\ref{cat:tower}.
A \emph{morphism of systems of correspondences} over
$f:X\to Y$ is a family of morphisms
$\phi_r:N_r^X\to N_r^Y$ as in~\eqref{cat:base-map-diagram},
compatible with the transition and composition morphisms:
\[
\phi_r i^X_{m,r}=i^Y_{m,r}\phi_m,\qquad
\phi_{r+s}\mu^X_{r,s}
=\mu^Y_{r,s}(\phi_r\times\phi_s).
\]
Here $\phi_r\times\phi_s$ denotes the induced morphism
$P^X_{r,s}\to P^Y_{r,s}$.

Each $\phi_r$ induces a comparison transformation
\[
\beta_r:f^*\J_Y^r\longrightarrow\J_X^r f^*
\]
by~\eqref{cat:base-change}. These transformations commute
with the order projections and are compatible with
prolongation of sections. For $E\in\cA(Y)$, put
\[
\beta^{r,s}_E
=\J_X^r(\beta_{s,E})\,\beta_{r,\J_Y^sE}.
\]
Compatibility with the structural transformations
$\delta_{r,s}$ is expressed by the commutativity of
the following diagram in $\cA(X)$:
\begin{equation}\label{cat:base-delta-diagram}
	\begin{tikzcd}[column sep=large,row sep=large]
		f^*\J_Y^{r+s}E
		\arrow[r,"f^*(\delta^Y_{r,s,E})"]
		\arrow[d,"\beta_{r+s,E}"']
		&f^*\J_Y^r\J_Y^sE
		\arrow[d,"\beta^{r,s}_E"]\\
		\J_X^{r+s}f^*E
		\arrow[r,"\delta^X_{r,s,f^*E}"']
		&\J_X^r\J_X^sf^*E.
	\end{tikzcd}
\end{equation}
Under adjunction, the two composites correspond to
pullback of the evaluation map for $N^Y_{r+s}$ along
$\phi_{r+s}\mu^X_{r,s}$ and
$\mu^Y_{r,s}(\phi_r\times\phi_s)$, respectively.
They therefore agree by compatibility with composition.
The corresponding argument for the order projections
uses compatibility with the transition morphisms.
Compatibility with prolongation follows because
pullback along $\phi_r$ takes the pullback of a section
along $t_r^Y$ to the pullback of its inverse image
along $t_r^X$.
Thus the inverse system and its structural transformations
are natural with respect to morphisms of systems of
correspondences.

The Beck--Chevalley condition is needed in the construction
of $\delta_{r,s}$. Without it, we still have the diagram
\[
\J^{r+s}\xrightarrow{\operatorname{res}_{\mu_{r,s}}}
\J_{P_{r,s}}\xleftarrow{\Lambda_{N_r,N_s}}\J^r\J^s,
\]
where $\Lambda_{N_r,N_s}$ is the canonical comparison
transformation, but it need not be invertible.
The existence of these two arrows alone does not ensure
a factorization of $\operatorname{res}_{\mu_{r,s}}$ through
$\Lambda_{N_r,N_s}$.

The transformations $\delta_{r,s}$ relate jet functors
of different orders. We shall see below how they give
rise to a single comultiplication on the entire inverse
system.

\begin{proposition}[Monomorphisms and correspondence bimodules]
	\label{cat:kernel-realization}
	Under the hypotheses of Theorem~\ref{cat:tower}, fix
	$r,s\ge0$ and $E\in\cA(X)$. The morphism $\delta_{r,s,E}$
	is a monomorphism if and only if, for every $F\in\cA(X)$,
	pullback along $\mu_{r,s}$ is injective on the set
	\[
	\Hom_{N_{r+s}}(s_{r+s}^*F,t_{r+s}^*E).
	\]
	In particular, it suffices that the pullback functor
	$\mu_{r,s}^*$ be faithful.
	
	Now consider families of vector spaces and a correspondence
	$X\xleftarrow{s}N\xrightarrow{t}Y$ of finite sets.
	Write $A_X=\kk^X$, $A_Y=\kk^Y$ and $B(N)=\kk^N$.
	The maps $s$ and $t$ make $B(N)$ an
	$(A_X,A_Y)$-bimodule through the actions
	\[
	(a b c)(\nu)=a(s(\nu))\,b(\nu)\,c(t(\nu)),
	\qquad
	a\in A_X,\ b\in B(N),\ c\in A_Y.
	\]
	Under the equivalence between families and modules,
	there is a natural isomorphism of left $A_X$-modules
	\begin{equation}\label{cat:finite-kernel}
		\Gamma_X\J_NE\simeq B(N)\otimes_{A_Y}\Gamma_YE.
	\end{equation}
	This identification is compatible with evaluation,
	restriction and composition of correspondences.
	In particular, for a second correspondence
	$M:Y\rightsquigarrow Z$ of finite sets, there is a canonical
	bimodule isomorphism
	\[
	B(N\times_YM)\simeq B(N)\otimes_{A_Y}B(M).
	\]
	Moreover, the functor $\J_N$ associated with any
	correspondence of finite sets is exact.
\end{proposition}
\begin{proof}
	Under the adjunction bijections, the map
	$\Hom_X(F,\delta_{r,s,E})$ is precisely the pullback map
	induced by $\mu_{r,s}$. The first assertion therefore
	follows from the characterization of monomorphisms by
	the injectivity of $\Hom_X(F,-)$ for every $F\in\cA(X)$.
	
	For the bimodule description, let $e_\nu\in B(N)$ denote
	the characteristic function of $\nu\in N$. The decomposition
	\[
	B(N)=\bigoplus_{\nu\in N}\kk e_\nu
	\]
	is compatible with both module actions. Since the right
	$A_Y$-action on $\kk e_\nu$ is given by evaluation at
	$t(\nu)$, we have
	\[
	\kk e_\nu\otimes_{A_Y}\Gamma_YE
	\simeq E_{t(\nu)}.
	\]
	Multiplication by the characteristic function
	$e_x\in A_X$ retains precisely the summands for which
	$s(\nu)=x$. Thus
	\[
	e_x\bigl(B(N)\otimes_{A_Y}\Gamma_YE\bigr)
	\simeq
	\bigoplus_{\nu:\,s(\nu)=x}E_{t(\nu)}
	\simeq
	\prod_{\nu:\,s(\nu)=x}E_{t(\nu)}.
	\]
	The last identification uses the finiteness of $N$.
	By~\eqref{cat:family-adjunction}, this product is exactly
	the fiber $(\J_NE)_x$, giving the natural
	isomorphism~\eqref{cat:finite-kernel}.
	
	For a second correspondence
	$Y\xleftarrow{u}M\xrightarrow{v}Z$, the tensor
	$e_\nu\otimes e_\lambda$ in
	$B(N)\otimes_{A_Y}B(M)$ vanishes unless
	$t(\nu)=u(\lambda)$. The tensors satisfying this condition
	form a basis indexed by $N\times_YM$.
	The correspondence
	\[
	e_{(\nu,\lambda)}\longmapsto e_\nu\otimes e_\lambda
	\]
	therefore gives the required bimodule isomorphism.
	
	Under these identifications, evaluation selects the
	coordinate indexed by an element of the correspondence,
	restriction pulls back the coordinates along a morphism
	of correspondences, and composition identifies iterated
	products with products indexed by the fiber product.
	Hence the bimodule description preserves all three
	constructions.
	
	Finally, exactness of $\J_N$ follows from the exactness
	of finite products of vector spaces. Equivalently,
	it follows from the semisimplicity of $A_Y$, over which
	every module is flat.
\end{proof}

If $\cA(X)$ and $\cA(N_r)$ are abelian categories and
$t_r^*$ is exact, then the jet functor $\J^r=s_{r*}t_r^*$
is left exact. Indeed, the right adjoint $s_{r*}$ preserves
finite limits and is therefore left exact.
The exactness of the functors associated with correspondences
of finite sets is a special feature of the coefficient
categories considered above and is not guaranteed in the
general setting.

The structural transformations $\delta_{r,s}$ also describe
composition of operators on sections. Given morphisms
$P:\J^sE\to F$ and $Q:\J^rF\to H$ in $\cA(X)$, define
\[
D_P=(\Gamma P)j^s_E:\Gamma E\longrightarrow\Gamma F,
\qquad
D_Q=(\Gamma Q)j^r_F:\Gamma F\longrightarrow\Gamma H.
\]
Their composite is given by
\begin{equation}\label{cat:operator-composition}
	D_QD_P
	=\Gamma\bigl(Q\,\J^r(P)\,\delta_{r,s,E}\bigr)j^{r+s}_E.
\end{equation}
Indeed, by naturality of prolongation,
\[
j^r_F\Gamma P=\Gamma(\J^r(P))j^r_{\J^sE}.
\]
Using~\eqref{cat:delta-prolongation}, we obtain
\[
\begin{aligned}
	D_QD_P
	&=\Gamma\bigl(Q\,\J^r(P)\bigr)j^r_{\J^sE}j^s_E\\
	&=\Gamma\bigl(Q\,\J^r(P)\,\delta_{r,s,E}\bigr)j^{r+s}_E.
\end{aligned}
\]
Thus the composite of operators represented at orders $s$
and $r$ admits a representation at order $r+s$.
The question of uniqueness of such representations will
be addressed separately for the path model.

\subsection{Infinite-order jets and coalgebras}

A \emph{comonad} on a category $\mathcal C$ consists of
an endofunctor $G:\mathcal C\to\mathcal C$ together with
natural transformations
\[
\epsilon:G\longrightarrow\id_{\mathcal C},
\qquad
\Delta:G\longrightarrow GG,
\]
called the counit and comultiplication, respectively.
They satisfy the coassociativity and counit identities
\[
G(\Delta_E)\Delta_E=\Delta_{GE}\Delta_E,\qquad
G(\epsilon_E)\Delta_E=\epsilon_{GE}\Delta_E=\id_{GE}.
\]

A \emph{coalgebra} for $G$ is an object $E\in\mathcal C$
together with a morphism $c:E\to GE$, called a coaction,
satisfying
\[
\epsilon_Ec=\id_E,\qquad
\Delta_Ec=G(c)c.
\]
A morphism of coalgebras $h:(E,c)\to(F,d)$ is a morphism
$h:E\to F$ in $\mathcal C$ such that $G(h)c=dh$.
The resulting category of coalgebras is denoted by
$\mathsf{Coalg}(G)$ \cite{KS}.

The structural transformations $\delta_{r,s}$ constructed
in the preceding subsection satisfy coassociativity and
counit identities, but they relate jet functors of different
orders. In particular, for $r>0$, the transformation
$\delta_{r,r}$ has source $\J^{2r}$ rather than $\J^r$.
Thus these transformations do not by themselves define
a comonad on any individual positive-order jet functor.

We shall first construct a comonad using the entire inverse
system by passing to the pro-category of $\cA(X)$, introduced
below. This construction does not require the existence of
the inverse limits $\varprojlim_r\J^r E$ in $\cA(X)$.

The comonadic structure of infinite-order jets in smooth
geometry, including the counit and diagonal, is described
by Marvan \cite[\S1.4]{Marvan1987}. A synthetic approach
to this structure using adjoint functors is developed
in \cite{KS}.

In our construction, the jet order becomes an additional
index of a pro-object. To obtain a comonad on the
pro-category, we must show that this construction is
functorial on pro-morphisms and that the finite-order
structure maps induce well-defined pro-morphisms satisfying
the comonad identities. This is established in
Theorem~\ref{cat:procomonad}.

A category $I$ is called \emph{cofiltered} if it is
nonempty and every finite diagram in $I$ admits a cone.
An object of the pro-category $\mathsf{Pro}(\mathcal C)$
is a functor $E:I\to\mathcal C$, where $I$ is a small
cofiltered category. We write such an object as
$(E_i)_{i\in I}$.

Morphisms in the pro-category are defined by
\cite[Tag~05PX]{StacksPro}
\[
\Hom_{\mathsf{Pro}(\mathcal C)}
((E_i)_{i\in I},(F_j)_{j\in J})
=
\lim_{j\in J}\colim_{i\in I^{\op}}
\Hom_{\mathcal C}(E_i,F_j).
\]

For a fixed target index $j$, an element of the inner
colimit is represented by a morphism $u:E_i\to F_j$.
Two representatives $u:E_i\to F_j$ and
$u':E_{i'}\to F_j$ define the same element if there is
an index $k$ with morphisms $a:k\to i$ and $b:k\to i'$
such that
\[
u\,E(a)=u'\,E(b).
\]
The outer limit requires these equivalence classes
to be compatible with the transition morphisms of the
target system. Thus a pro-morphism is a compatible
family of such classes, one for each target index $j$.

Every object $E\in\mathcal C$ can be regarded as a
constant pro-object, indexed by the category with one
object and its identity morphism and taking the value $E$.

\begin{theorem}[The comonad of the inverse system]
	\label{cat:procomonad}
	The finite-order structures of Theorem~\ref{cat:tower}
	define a comonad on the pro-category
	\[
	\widehat\J:\mathsf{Pro}(\cA(X))
	\longrightarrow\mathsf{Pro}(\cA(X)).
	\]
	For a pro-object $(E_i)_{i\in I}$, its underlying
	endofunctor is given by
	\[
	\widehat\J((E_i)_{i\in I})
	=(\J^rE_i)_{(r,i)\in\mathbb N^{\op}\times I},
	\]
	where $\mathbb N=\{0,1,2,\ldots\}$ is regarded as a category
	with its usual order.
	
	For every $E\in\cA(X)$, coalgebra structures for
	$\widehat\J$ on the constant pro-object $E$ are in bijection
	with families of morphisms
	\[
	c_r:E\longrightarrow\J^rE,\qquad r\ge0,
	\]
	satisfying
	\begin{equation}\label{cat:coherent-coalgebra}
		c_0=\id_E,\qquad
		\pi^{r,m}_E c_r=c_m,\qquad
		\delta_{r,s,E}c_{r+s}=\J^r(c_s)c_r,
	\end{equation}
	for all $m\le r$ and $r,s\ge0$.
\end{theorem}
\begin{proof}
	For a pro-object $(E_i)_{i\in I}$, the product category
	$\mathbb N^{\op}\times I$ is small and cofiltered.
	The transition morphism associated with $r\ge m$ and
	$a:i\to i'$ is the composite
	\[
	\J^rE_i\xrightarrow{\pi^{r,m}_{E_i}}\J^mE_i
	\xrightarrow{\J^m(E(a))}\J^mE_{i'}.
	\]
	The inverse system identities and naturality of the order
	projections ensure that these transitions define a pro-object.
	
	Let $u:(E_i)_{i\in I}\to(F_j)_{j\in J}$ be a pro-morphism.
	For a fixed target index $(r,j)$, choose a representative
	$u_j:E_i\to F_j$ and take
	\[
	\J^r(u_j):\J^rE_i\longrightarrow\J^rF_j
	\]
	at the source index $(r,i)$. Representatives that agree
	after passage to a common index remain equal after applying
	$\J^r$. Compatibility with the transitions in $J$ follows
	from that of $u$, while compatibility with the order
	transitions follows from naturality of $\pi^{r,m}$.
	Since each $\J^r$ preserves identities and compositions,
	this construction defines the endofunctor $\widehat\J$.
	
	The counit $\widehat\epsilon:\widehat\J\to\id$ is represented
	at each target index $i$ by the identity morphism at the
	source index $(0,i)$, using $\J^0E_i=E_i$.
	
	To define the comultiplication
	$\widehat\Delta:\widehat\J\to\widehat\J\widehat\J$,
	consider the target index $(r,s,i)$, corresponding to
	the object $\J^r\J^sE_i$. At this index, take the morphism
	\[
	\delta_{r,s,E_i}:\J^{r+s}E_i\longrightarrow\J^r\J^sE_i
	\]
	with source index $(r+s,i)$.
	Compatibility with the order transitions follows from
	\eqref{cat:order-diagram}, and compatibility with the
	transitions in $I$ follows from naturality of $\delta_{r,s}$.
	These morphisms therefore define a pro-morphism.
	
	To verify naturality of $\widehat\Delta$, fix a pro-morphism
	$u:(E_i)\to(F_j)$ and a target index $(r,s,j)$.
	Choose a representative $u_j:E_i\to F_j$.
	The two naturality composites are represented at the
	same source index $(r+s,i)$ by
	\[
	\delta_{r,s,F_j}\J^{r+s}(u_j)
	\quad\text{and}\quad
	\J^r\J^s(u_j)\delta_{r,s,E_i}.
	\]
	They agree by naturality of $\delta_{r,s}$, independently
	of the chosen representative. Naturality of the counit
	follows from the identification $\J^0=\id$.
	
	At each target index $(r,s,t,i)$, the two composites in
	the coassociativity identity are represented at the
	source index $(r+s+t,i)$ by the two composites in
	\eqref{cat:coassociativity}. They are therefore equal.
	
	For the first counit identity, the composite
	$\widehat\J(\widehat\epsilon)\widehat\Delta$ at target
	index $(r,i)$ passes through $(r,0,i)$ and is represented
	by $\delta_{r,0,E_i}=\id_{\J^rE_i}$.
	Similarly, the composite
	$\widehat\epsilon_{\widehat\J E}\widehat\Delta$
	passes through $(0,r,i)$ and is represented by
	$\delta_{0,r,E_i}=\id_{\J^rE_i}$.
	In both cases the source index is $(r,i)$.
	Thus~\eqref{cat:counits} gives the two counit identities,
	and $\widehat\J$ is a comonad.
	
	Finally, let $E$ be a constant pro-object. By the definition
	of morphisms in the pro-category,
	\[
	\Hom_{\mathsf{Pro}(\cA(X))}(E,\widehat\J E)
	\simeq
	\lim_r\Hom_X(E,\J^rE).
	\]
	Hence a morphism $c:E\to\widehat\J E$ is equivalent to
	a family of morphisms $c_r:E\to\J^rE$ satisfying
	$\pi^{r,m}_E c_r=c_m$.
	
	The coalgebra counit identity is precisely $c_0=\id_E$.
	At each target index $(r,s)$, the two sides of the
	coalgebra coassociativity identity
	$\widehat\Delta_Ec=\widehat\J(c)c$ are represented by
	\[
	\delta_{r,s,E}c_{r+s}
	\quad\text{and}\quad
	\J^r(c_s)c_r,
	\]
	respectively. Their equality for every $r,s\ge0$ is
	equivalent to the remaining condition
	in~\eqref{cat:coherent-coalgebra}.
\end{proof}

To construct a comonad in the coefficient category $\cA(X)$
itself, we shall pass from a filtered system of correspondences
to an internal category in $\cB$.

An \emph{internal category} in $\cB$ with object of objects
$X$ consists of an object of arrows $N$, source and target
morphisms $s,t:N\to X$, a unit morphism $e:X\to N$,
and a composition morphism
\[
\mu:N\times_{t,X,s}N\longrightarrow N.
\]
These data satisfy the endpoint identities
\[
se=te=\id_X,\qquad
s\mu=s\pr_1,\qquad t\mu=t\pr_2,
\]
the associativity identity
\[
\mu(\mu\times\id_N)=\mu(\id_N\times\mu)
\]
on the triple fiber product, and the unit identities
\[
\mu\langle es,\id_N\rangle
=\mu\langle\id_N,et\rangle=\id_N.
\]

An \emph{internal groupoid} is an internal category equipped
with an inversion morphism $\iota:N\to N$ satisfying
\[
s\iota=t,\qquad t\iota=s,
\]
and the inverse identities
\[
\mu\langle\id_N,\iota\rangle=es,\qquad
\mu\langle\iota,\id_N\rangle=et.
\]

\begin{theorem}[Realization of the limit comonad]
	\label{cat:infinite}
	Under the hypotheses of Theorem~\ref{cat:tower}, assume
	the following additional conditions.
	
	\begin{enumerate}
		\item The product $X\times X$ and the colimit
		\[
		N_\infty=\colim_r N_r
		\]
		in the slice category $\cB/(X\times X)$ exist.
		Write $a_r:N_r\to N_\infty$ for the canonical morphisms
		and $s_\infty,t_\infty:N_\infty\to X$ for the induced
		source and target maps.
		
		\item The canonical morphism
		\[
		\colim_{r,s}(N_r\times_XN_s)
		\longrightarrow N_\infty\times_XN_\infty
		\]
		is an isomorphism, and the analogous condition holds
		for triple fiber products.
		
		\item The functor $s_\infty^*$ has a right adjoint
		$s_{\infty*}$, and the Beck--Chevalley condition holds
		for the pullback squares involved in composing two
		and three copies of the limit correspondence.
		
		\item For every $F,E\in\cA(X)$, restriction along the
		canonical morphisms $a_r$ gives a bijection
		\begin{equation}\label{cat:descent}
			\Hom_{N_\infty}(s_\infty^*F,t_\infty^*E)
			\simeq
			\lim_r\Hom_{N_r}(s_r^*F,t_r^*E).
		\end{equation}
	\end{enumerate}
	
	Then the finite-order composition morphisms induce
	a unit $e:X\to N_\infty$ and a composition
	\[
	\mu:N_\infty\times_XN_\infty\longrightarrow N_\infty,
	\]
	making $N_\infty$ the object of arrows of an internal
	category with object of objects $X$. These morphisms
	are characterized by
	\[
	e=a_0,\qquad
	\mu(a_r\times a_s)=a_{r+s}\mu_{r,s}.
	\]
	
	The endofunctor
	\[
	G=s_{\infty*}t_\infty^*
	\simeq\lim_r\J^r,
	\]
	where the limit is taken pointwise in $\cA(X)$,
	carries a comonad structure. Its counit and
	comultiplication are given by
	\[
	\epsilon=\operatorname{res}_e,\qquad
	\Delta=\Lambda_{N_\infty,N_\infty}^{-1}
	\operatorname{res}_\mu.
	\]
	
	The canonical morphisms $a_r$ induce the limit
	projections
	\[
	\pi_r=\operatorname{res}_{a_r}:G\longrightarrow\J^r.
	\]
	The comultiplication is compatible with the finite-order
	structure maps, as expressed by the following commutative
	diagram in $\cA(X)$ for every $E\in\cA(X)$ and $r,s\ge0$:
	\begin{equation}\label{cat:limit-delta-diagram}
		\begin{tikzcd}[column sep=large,row sep=large]
			GE
			\arrow[r,"\Delta_E"]
			\arrow[d,"\pi_{r+s,E}"']
			&GGE
			\arrow[d,"\J^r(\pi_{s,E})\,\pi_{r,GE}"]\\
			\J^{r+s}E
			\arrow[r,"\delta_{r,s,E}"']
			&\J^r\J^sE.
		\end{tikzcd}
	\end{equation}
	
	All the additional conditions are satisfied for the
	indexed category of families of vector spaces over sets.
\end{theorem}
\begin{proof}
	By compatibility of composition with the transition
	morphisms, the maps
	\[
	a_{r+s}\mu_{r,s}:P_{r,s}\longrightarrow N_\infty
	\]
	form a compatible family. The colimit isomorphism for
	double fiber products therefore determines a unique
	composition morphism
	\[
	\mu:N_\infty\times_XN_\infty\longrightarrow N_\infty
	\]
	satisfying
	$\mu(a_r\times a_s)=a_{r+s}\mu_{r,s}$.
	Since the finite-order composition morphisms preserve
	the outer endpoints, so does $\mu$.
	
	To prove associativity, restrict the two composites
	$\mu(\mu\times\id)$ and $\mu(\id\times\mu)$ along
	$a_r\times a_s\times a_t$. The resulting morphisms are
	\[
	\begin{aligned}
		&a_{r+s+t}\mu_{r+s,t}
		(\mu_{r,s}\times\id_{N_t}),\\
		&a_{r+s+t}\mu_{r,s+t}
		(\id_{N_r}\times\mu_{s,t}).
	\end{aligned}
	\]
	They agree by associativity of the finite-order composition.
	The colimit isomorphism for triple fiber products therefore
	implies associativity of $\mu$.
	
	The unit is $e=a_0:X=N_0\to N_\infty$, and the identities
	$s_\infty e=t_\infty e=\id_X$ follow from those at order
	zero. For every $r$, we have
	\[
	\mu\langle es_\infty,\id_{N_\infty}\rangle a_r=a_r,
	\qquad
	\mu\langle\id_{N_\infty},et_\infty\rangle a_r=a_r,
	\]
	by the finite-order unit identities for $\mu_{0,r}$
	and $\mu_{r,0}$. The universal property of the colimit
	gives both unit identities on $N_\infty$.
	Thus $N_\infty$, with these structure morphisms, is the
	object of arrows of an internal category.
	
	By adjunction and~\eqref{cat:descent}, we have natural
	bijections
	\[
	\begin{aligned}
		\Hom_X(F,GE)
		&\simeq
		\Hom_{N_\infty}(s_\infty^*F,t_\infty^*E)\\
		&\simeq
		\lim_r\Hom_{N_r}(s_r^*F,t_r^*E)\\
		&\simeq
		\lim_r\Hom_X(F,\J^rE).
	\end{aligned}
	\]
	These bijections identify restriction along $a_r$ with
	the limit projection $\pi_{r,E}:GE\to\J^rE$.
	Consequently, $GE$ is the inverse limit of the system
	$(\J^rE)_r$, naturally in $E$.
	
	Restriction along $e$ and $\mu$, together with the
	composition isomorphism of
	Proposition~\ref{cat:composition}, gives
	\[
	\epsilon=\operatorname{res}_e,\qquad
	\Delta=\Lambda_{N_\infty,N_\infty}^{-1}
	\operatorname{res}_\mu.
	\]
	As in the proof of Theorem~\ref{cat:tower}, the unit
	and associativity identities of the geometric composition
	give the counit and coassociativity identities of the
	comonad.
	
	Compatibility with the finite-order structure maps follows
	from the same argument. Under adjunction and the composition
	isomorphisms, the two composites in
	\eqref{cat:limit-delta-diagram} correspond to restriction
	along
	\[
	a_{r+s}\mu_{r,s}
	\quad\text{and}\quad
	\mu(a_r\times a_s),
	\]
	respectively. These morphisms agree by the definition
	of $\mu$, proving commutativity of the diagram.
	
	Finally, consider the indexed category of families of
	vector spaces over sets. The required product and colimit
	exist in $\mathsf{Set}$. Every finite collection of elements
	of the colimit admits representatives at a common finite
	stage, and any finite collection of equalities between
	their classes is realized at some later stage.
	This proves the required compatibility of the colimit
	with double and triple fiber products.
	
	A morphism
	$s_\infty^*F\to t_\infty^*E$ is a family of linear maps
	\[
	\rho_\nu:F_{s_\infty(\nu)}\longrightarrow E_{t_\infty(\nu)},
	\qquad \nu\in N_\infty.
	\]
	Such a family restricts to compatible families over the
	$N_r$. Conversely, compatible families over all $N_r$
	determine a unique family over $N_\infty$: representatives
	of the same colimit class eventually agree, and compatibility
	ensures that they determine the same linear map.
	This proves~\eqref{cat:descent} without requiring the
	transition maps $i_{m,r}$ to be injective.
	
	The right adjoint $s_{\infty*}$ exists by
	\eqref{cat:family-adjunction}, and the Beck--Chevalley
	condition holds by the fiberwise product description in
	the proof of Proposition~\ref{cat:composition}.
	Thus all the required conditions are satisfied.
\end{proof}

\begin{theorem}[Coalgebras and representations]
	\label{cat:representations}
	Under the hypotheses of Theorem~\ref{cat:infinite}, let
	$p,q:N_\infty\times_XN_\infty\to N_\infty$ be the
	projections onto the first and second factors.
	
	A \emph{representation} of the internal category
	with coefficients in $\cA$ is a pair $(E,\rho)$,
	where $E\in\cA(X)$ and
	\[
	\rho:s_\infty^*E\longrightarrow t_\infty^*E
	\]
	is a morphism satisfying the unit identity
	$e^*\rho=\id_E$ under the canonical identifications
	and the composition identity expressed by the following
	commutative diagram in $\cA(N_\infty\times_XN_\infty)$:
	\begin{equation}\label{cat:action-diagram}
		\begin{tikzcd}[column sep=large,row sep=large]
			p^*s_\infty^*E
			\arrow[r,"p^*\rho"]
			\arrow[dr,"\mu^*\rho"']
			&p^*t_\infty^*E=q^*s_\infty^*E
			\arrow[d,"q^*\rho"]\\
			&q^*t_\infty^*E.
		\end{tikzcd}
	\end{equation}
	Here the source and target of $\mu^*\rho$ are identified
	with $p^*s_\infty^*E$ and $q^*t_\infty^*E$, respectively,
	using the endpoint identities for composition.
	
	A morphism of representations
	$h:(E,\rho)\to(E',\rho')$ is a morphism
	$h:E\to E'$ in $\cA(X)$ satisfying
	\[
	t_\infty^*h\,\rho=\rho'\,s_\infty^*h.
	\]
	
	The category of $G$-coalgebras is equivalent to the
	category of these representations. If the internal
	category is a groupoid, then the morphism $\rho$ of
	every representation is an isomorphism.
	
	In particular, for a small category $\mathcal C$,
	regarded as an internal category in $\mathsf{Set}$,
	and the indexed category of coefficients $\Fam_\kk$,
	the associated comonad $G$ on
	$\Fam_\kk(\operatorname{Ob}\mathcal C)$ satisfies
	\[
	\mathsf{Coalg}(G)\simeq
	\mathsf{Fun}(\mathcal C,\Vect_\kk).
	\]
\end{theorem}
\begin{proof}
	By the adjunction $s_\infty^*\dashv s_{\infty*}$,
	a morphism $c:E\to GE$ corresponds to a morphism
	\[
	\rho:s_\infty^*E\longrightarrow t_\infty^*E,
	\qquad
	\rho=\operatorname{ev}_{N_\infty,E}\,s_\infty^*c.
	\]
	Since the counit of $G$ is restriction along the unit
	$e$, the identity $\epsilon_Ec=\id_E$ corresponds
	under adjunction to $e^*\rho=\id_E$.
	
	Using the composition isomorphism of
	Proposition~\ref{cat:composition}, morphisms
	$E\to GGE$ correspond to morphisms
	\[
	p^*s_\infty^*E\longrightarrow q^*t_\infty^*E
	\]
	over $N_\infty\times_XN_\infty$.
	Under this correspondence, $\Delta_Ec$ is represented
	by $\mu^*\rho$, while the successive evaluation
	description of composition identifies $G(c)c$ with
	$q^*\rho\,p^*\rho$. Thus the coalgebra identity
	$\Delta_Ec=G(c)c$ is equivalent to
	\eqref{cat:action-diagram}.
	
	Naturality of the adjunction identifies the coalgebra
	morphism condition $G(h)c=c'h$ with the representation
	morphism condition
	\[
	t_\infty^*h\,\rho=\rho'\,s_\infty^*h.
	\]
	This gives the asserted equivalence of categories.
	
	If the internal category is a groupoid with inversion
	$\iota:N_\infty\to N_\infty$, then $\iota^*\rho$ is
	a morphism in the opposite direction. Pulling back
	the composition identity along
	$\langle\id_{N_\infty},\iota\rangle$ and
	$\langle\iota,\id_{N_\infty}\rangle$ gives
	\[
	(\iota^*\rho)\rho=\id_{s_\infty^*E},
	\qquad
	\rho(\iota^*\rho)=\id_{t_\infty^*E}.
	\]
	Hence $\rho$ is an isomorphism.
	
	In the category of families, write $ab$ for the composite
	that first traverses $a:x\to y$ and then $b:y\to z$.
	The underlying functor, counit and comultiplication
	have the following coordinate descriptions:
	\[
	(GE)_x=\prod_{a:x\to y}E_y,\qquad
	\epsilon(\xi)_x=\xi_x(1_x),\qquad
	(\Delta\xi)_x(a)(b)=\xi_x(ab).
	\]
	A coaction $c:E\to GE$ is therefore specified by
	linear maps
	\[
	T_a:E_x\longrightarrow E_y,\qquad
	T_a(v)=c_x(v)(a).
	\]
	The coalgebra identities become
	\[
	T_{1_x}=\id_{E_x},\qquad T_{ab}=T_bT_a.
	\]
	These are precisely the identities defining a covariant
	functor from $\mathcal C$ to $\Vect_\kk$.
	The morphisms of representations are the natural
	transformations between such functors.
\end{proof}

Write $j_\infty=j_{N_\infty}$ for prolongation to
infinite order. For a coalgebra $(E,c)$, a section
$\sigma\in\Gamma_XE$ is invariant under the representation
if and only if
\[
\Gamma_X(c)(\sigma)=j_\infty\sigma
\quad\Longleftrightarrow\quad
\rho\,s_\infty^*\sigma=t_\infty^*\sigma.
\]
In the category of families, this means that
$T_a(\sigma_x)=\sigma_y$ for every arrow $a:x\to y$.
In the path model developed below, this is precisely
the condition for a section to be parallel.

The coalgebra description thus expresses compatibility
with the geometric composition and relations encoded
by the internal category. We shall relate these conditions
to the curvature of a discrete connection through
the study of second-order holonomic jets.

\section{Discrete jets of all orders}
\label{jet:section}

\subsection{Paths of bounded length}

Let $K$ be a finite simplicial complex and $V=V(K)$
its vertex set. An \emph{edge path} in $K$ is a sequence
$p=(x_0,\ldots,x_\ell)$ of vertices, with $\ell\ge0$,
such that any two consecutive vertices are distinct
and joined by an edge of $K$.
Its length is $|p|=\ell$, and its source and target are
\[
s(p)=x_0,\qquad t(p)=x_\ell.
\]
The path $(x)$ of length zero is the identity path at $x$.

If $p=(x_0,\ldots,x_\ell)$ and $q=(y_0,\ldots,y_m)$
satisfy $t(p)=s(q)$, their concatenation is the path
\[
pq=(x_0,\ldots,x_\ell,y_1,\ldots,y_m).
\]
Thus $pq$ first traverses $p$ and then $q$, and
$|pq|=|p|+|q|$.

\begin{definition}\label{jet:path-definition}
	Let $r\ge0$ be an integer. Two edge paths with the same
	endpoints and of length at most $r$ are said to be
	\emph{equivalent at order $r$} if one can be obtained
	from the other by a finite sequence of elementary
	moves applied to consecutive subpaths:
	\begin{equation}\label{jet:path-relations}
		\begin{aligned}
			(a,b,a)&\longleftrightarrow(a),
			&& a\ne b,\quad \{a,b\}\in K,\\
			(a,b,c)&\longleftrightarrow(a,c),
			&& a,b,c\text{ pairwise distinct},\quad \{a,b,c\}\in K.
		\end{aligned}
	\end{equation}
	Every intermediate path in the sequence must also have
	length at most $r$.
	
	For $x,y\in V$, denote by $N_r(K;x,y)$ the set of
	equivalence classes of such paths from $x$ to $y$,
	and by $[p]_r$ the class of a path $p$.
	Set
	\[
	N_r(K)=\coprod_{x,y\in V}N_r(K;x,y),
	\]
	with source and target maps
	\[
	s_r([p]_r)=s(p),\qquad t_r([p]_r)=t(p).
	\]
	When the complex $K$ is fixed, we write $N_r(x,y)$
	and $N_r$.
\end{definition}

We shall also use vertex sequences in which consecutive
vertices are either equal or joined by an edge of $K$.
A step of the form $(a,a)$ is called a \emph{stationary step}.
Removing stationary steps, while retaining one vertex
from each block of consecutive equal vertices, gives
an edge path.

Increasing the bound $r$ in
Definition~\ref{jet:path-definition} allows more intermediate
paths in the sequence of elementary moves. Consequently,
two paths representing distinct classes at one order may
represent the same class at a higher order.

The length restriction in Definition~\ref{jet:path-definition}
is related to the notion of \emph{filling length}.
For a null-homotopic loop, filling length measures the
least possible maximum of the lengths of the loops occurring
during a contraction to its basepoint
\cite[\S2]{GerstenRiley2002}.
Bridson and Riley also consider variants in which the
basepoint is allowed to move or the contracting loop
may split into several loops \cite[\S2]{BridsonRiley2007}.

In our setting, both endpoints of a path are fixed and
the length bound $r$ is prescribed in advance.
Passing from two paths with the same endpoints to a
loop by adjoining the reverse of one to the other
changes the length bound.

Rather than assigning a numerical invariant to a loop,
we retain the sets $N_r$ of path classes at each order.
Their composition provides the geometric basis for
constructing the system of jet functors, together with
its prolongations, projections and structural morphisms.
\begin{proposition}\label{jet:path-model}
	Inclusion of path sets and concatenation induce the maps
	\[
	\begin{aligned}
		i_{m,r}:N_m(K)&\longrightarrow N_r(K),
		& [p]_m&\longmapsto[p]_r,\\
		\mu_{r,s}:N_r(K)\times_VN_s(K)
		&\longrightarrow N_{r+s}(K),
		& ([p]_r,[q]_s)&\longmapsto[pq]_{r+s},
	\end{aligned}
	\]
	for $0\le m\le r$ and $s\ge0$.
	Together with the endpoint maps $s_r,t_r$ and the
	canonical identification $N_0(K)\simeq V$, these maps
	define a filtered system of correspondences over $V$
	in the sense of Definition~\ref{cat:filtered-system}.
	
	Every composition map $\mu_{r,s}$ is surjective.
	Every simplicial map $f:K\to L$ induces a morphism
	of these systems over the corresponding vertex map
	$f:V(K)\to V(L)$.
\end{proposition}

\begin{proof}
	Every elementary move allowed under the bound $m$
	is also allowed under the bound $r\ge m$.
	Hence the transition maps $i_{m,r}$ are well-defined.
	
	When the first factor of a concatenation $pq$ is
	changed by a sequence of moves at order $r$, the
	intermediate concatenated paths have length at most
	$r+|q|\le r+s$. Similarly, changing the second factor
	at order $s$ gives intermediate paths of length at most
	$|p|+s\le r+s$.
	Thus the composition maps $\mu_{r,s}$ are well-defined.
	
	Associativity and the unit identities follow from
	concatenation of paths. The transition identities and
	compatibility of composition with the transition maps
	follow directly from their definitions.
	
	To prove surjectivity of $\mu_{r,s}$, take a path
	$w$ of length $\ell\le r+s$ and split it after
	$\min(r,\ell)$ steps. This gives a decomposition
	$w=pq$ with $|p|\le r$ and $|q|\le s$, so that
	\[
	[w]_{r+s}=\mu_{r,s}([p]_r,[q]_s).
	\]
	
	A simplicial map $f:K\to L$ sends an edge path to a
	vertex sequence from which stationary steps are deleted
	to obtain an edge path, denoted by $f(p)$.
	Under this operation, a triangle move becomes a triangle
	move if the three image vertices are distinct, a
	backtracking move if the first and last image vertices
	coincide but differ from the middle one, and an equality
	in the remaining cases. A backtracking move becomes
	either a backtracking move or an equality.
	
	Since path lengths do not increase, this construction
	induces well-defined maps
	\[
	f_r:N_r(K)\longrightarrow N_r(L),\qquad
	f_r([p]_r)=[f(p)]_r.
	\]
	These maps preserve endpoints, commute with the
	transition maps and respect concatenation.
	They therefore define a morphism of filtered systems
	of correspondences over the vertex map
	$f:V(K)\to V(L)$.
\end{proof}

Applying Theorem~\ref{cat:tower} to the system of path
correspondences in $\Fam_\kk(V)$, we obtain the following
description of jet fibers and prolongations:
\begin{align}
	(\J^rE)_x
	&=\prod_{\nu\in s_r^{-1}(x)}E_{t_r(\nu)},
	&(j^r\sigma)_x([p]_r)
	&=\sigma_{t(p)}.
	\label{jet:fibres}
\end{align}
Here $\sigma\in\Gamma_V E$ and $s(p)=x$.
In the same coordinates, the order projections and
structural morphisms are given by
\begin{align}
	(\pi^{r,m}\xi)_x([p]_m)
	&=\xi_x([p]_r),
	&(\delta_{r,s}\xi)_x([p]_r)([q]_s)
	&=\xi_x([pq]_{r+s}),
	\label{jet:structure}
\end{align}
where $0\le m\le r$, and in the second formula
$s(p)=x$ and $t(p)=s(q)$. The jet field $\xi$ is taken
at the corresponding source order in each formula.

Since $\mu_{r,s}$ is surjective, the structural
morphism $\delta_{r,s}$ is a monomorphism.
An iterated jet $\zeta\in(\J^r\J^sE)_x$ is called
\emph{holonomic} if it belongs to the image of
the fiber map
\[
(\delta_{r,s,E})_x:
(\J^{r+s}E)_x\longrightarrow(\J^r\J^sE)_x.
\]
By~\eqref{jet:structure}, this is equivalent to
the condition
\[
\zeta([p]_r)([q]_s)
=\zeta([p']_r)([q']_s)
\quad\text{whenever}\quad
[pq]_{r+s}=[p'q']_{r+s}.
\]
Thus a holonomic iterated jet assigns a value to the
class of the concatenated path independently of its
decomposition into two paths.

The relation between this construction and the
holonomic jets of Flood--Mantegazza--Winther is
established in Theorem~\ref{dif:fmw}.

For a simplicial map $f:K\to L$, the base change
morphism~\eqref{cat:base-change} is given in these
coordinates by substitution $[p]_r\mapsto[f(p)]_r$,
where $f(p)$ is obtained by deleting stationary steps
from the image vertex sequence.

The structural morphisms $\delta_{r,s}$ are natural in
the coefficient bundle. Thus, for every bundle morphism
$h:E\to F$, the following diagram commutes in $\Fam_\kk(V)$:
\begin{equation}\label{jet:naturality-diagram}
	\begin{tikzcd}[column sep=large,row sep=large]
		\J^{r+s}E
		\arrow[r,hook,"\delta_{r,s,E}"]
		\arrow[d,"\J^{r+s}h"']
		&\J^r\J^sE
		\arrow[d,"\J^r\J^sh"]\\
		\J^{r+s}F
		\arrow[r,hook,"\delta_{r,s,F}"']
		&\J^r\J^sF.
	\end{tikzcd}
\end{equation}
The commutativity of this diagram follows from the
universal construction. It can also be seen directly
from~\eqref{jet:structure}: both composites apply
$h_{t(q)}$ to the value on the class $[pq]_{r+s}$.

For the tensor and module descriptions, put $A=\kk^V$.
Since $V$ is finite, we identify a bundle $E$ with its
module of sections $\Gamma E$ through the equivalence
\[
\Fam_\kk(V)\simeq A\text{-}\mathsf{Mod}.
\]
We use the same convention for $\J^rE$.

The finite realization~\eqref{cat:finite-kernel} gives
the identification
\[
\J^rE\simeq B(N_r)\otimes_A E,
\qquad B(N_r)=\kk^{N_r}.
\]
Similarly, composition of correspondences gives
\[
B(N_r\times_VN_s)
\simeq B(N_r)\otimes_A B(N_s).
\]
Under this identification, pullback of functions
along $\mu_{r,s}$ defines a bimodule morphism
\[
\mu_{r,s}^*:B(N_{r+s})\longrightarrow
B(N_r)\otimes_A B(N_s)
\]
given by
\[
(\mu_{r,s}^*\varphi)([p]_r,[q]_s)
=\varphi([pq]_{r+s}).
\]
The structural morphism $\delta_{r,s,E}$ is therefore
identified with
\[
\mu_{r,s}^*\otimes_A\id_E:
B(N_{r+s})\otimes_A E
\longrightarrow
B(N_r)\otimes_A B(N_s)\otimes_A E.
\]

This description relates the geometric composition
of path correspondences to the tensor products of
bimodules used in the comparison with noncommutative
jets.

The order projections $\pi^{r,m}$ and the structural
morphisms $\delta_{r,s}$ are $A$-linear, whereas the
prolongation $j^r$ is $\kk$-linear but in general not
$A$-linear. Indeed, for $a\in A$ and $\sigma\in\Gamma E$,
we have
\[
(j^r(a\sigma))_x([p]_r)
=a_{t(p)}\sigma_{t(p)},
\qquad
(a\,j^r\sigma)_x([p]_r)
=a_{s(p)}\sigma_{t(p)},
\]
where $s(p)=x$.
Thus prolongation evaluates the scalar function at
the target of the path, while the $A$-module action
on jets is determined by its source.

\subsection{Pointwise realizable jets and projections}

Let $d_G$ denote the graph distance in the edge graph
of $K$, with $d_G(x,y)=+\infty$ when $x$ and $y$ belong
to different connected components. For $r\ge0$, let
\[
B_r(x)=\{y\in V:d_G(x,y)\le r\}
\]
be the closed ball of radius $r$ centered at $x$.

Consider the correspondence
\[
R_r=\{(x,y)\in V\times V:d_G(x,y)\le r\},
\]
with source and target given by the two coordinate
projections. The endpoint map $(s_r,t_r)$ factors
through the surjection
\[
q_r:N_r\twoheadrightarrow R_r,\qquad
[p]_r\longmapsto(s(p),t(p)).
\]

Put $\Rj^r=\J_{R_r}$. Since $q_r$ is surjective,
the restriction morphism
\[
\operatorname{res}_{q_r}:\Rj^r\longrightarrow\J^r
\]
is a monomorphism. It assigns the same value to all
path classes with the same endpoints. We henceforth
regard $\Rj^r$ as a subfunctor of $\J^r$.

For each $x\in V$, write
\[
j_x^r:\Gamma E\longrightarrow(\J^rE)_x,\qquad
j_x^r(\sigma)=(j^r\sigma)_x,
\]
for prolongation followed by evaluation at $x$.
A jet $\xi\in(\J^rE)_x$ is \emph{pointwise realizable}
if $\xi=j_x^r(\sigma)$ for some section $\sigma\in\Gamma E$.
A jet field $\xi\in\Gamma\J^rE$ is \emph{holonomic}
if there exists a single section $\sigma\in\Gamma E$
such that $\xi=j^r\sigma$.

Pointwise realizability is a condition at an individual
center, whereas holonomicity of a jet field requires
the same section to realize the jets at all centers.
The following proposition identifies the pointwise
realizable jets with the fibers of $\Rj^rE$.

\begin{proposition}\label{jet:realizable}
	A jet $\xi\in(\J^rE)_x$ is pointwise realizable if and
	only if its value on a path class depends only on the
	final vertex of the path. The fibers of $\Rj^rE$ are
	precisely the pointwise images of prolongation:
	\begin{equation}\label{jet:realized-subbundle}
		(\Rj^rE)_x=\im(j_x^r)\simeq
		\prod_{y\in B_r(x)}E_y
		\lhook\joinrel\longrightarrow(\J^rE)_x,
		\qquad
		(u_y)_y\longmapsto(u_{t(p)})_{[p]_r}.
	\end{equation}
	
	A $\kk$-linear operator $D:\Gamma E\to\Gamma F$
	is called \emph{$r$-local} if, for every $x\in V$,
	the value $D(\sigma)_x$ depends only on the restriction
	$\sigma|_{B_r(x)}$.
	Such an operator is $r$-local if and only if there
	exists a unique morphism $\bar D:\Rj^rE\to F$ such that
	\[
	D=\bar D\,j_{R_r},
	\]
	where $j_{R_r}:\Gamma E\to\Gamma\Rj^rE$ is the
	prolongation associated with the correspondence $R_r$.
	
	Denote the space of $r$-local linear operators by
	$\operatorname{Loc}_r(E,F)$.
	We obtain a natural isomorphism of $\kk$-vector spaces
	\begin{equation}\label{jet:local-universality}
		\Hom_A(\Rj^rE,F)\simeq\operatorname{Loc}_r(E,F),
		\qquad
		\bar D\longmapsto\bar D\,j_{R_r},
	\end{equation}
	and an exact sequence
	\begin{equation}\label{jet:operator-defect}
		\begin{aligned}
			0\longrightarrow\Hom_A(\J^rE/\Rj^rE,F)
			&\longrightarrow\Hom_A(\J^rE,F)\\
			&\xrightarrow{P\mapsto Pj^r}
			\operatorname{Loc}_r(E,F)\longrightarrow0.
		\end{aligned}
	\end{equation}
	
	Consequently, for every $r$-local operator $D$,
	the set of morphisms $P:\J^rE\to F$ satisfying
	$D=Pj^r$ is an affine space over the vector space
	$\Hom_A(\J^rE/\Rj^rE,F)$.
\end{proposition}

\begin{proof}
	By~\eqref{jet:fibres}, a pointwise realizable jet has
	the same value on all path classes with the same final
	vertex. Conversely, suppose that $\xi$ has this property.
	For each $y\in B_r(x)$, choose a path $p$ from $x$ to $y$
	of length at most $r$ and set
	\[
	\sigma_y=\xi([p]_r).
	\]
	This value is independent of the chosen path.
	Set $\sigma_y=0$ outside $B_r(x)$. The resulting section
	$\sigma\in\Gamma E$ satisfies $j_x^r(\sigma)=\xi$.
	Thus the image of $j_x^r$ coincides with the image of
	the fiber map induced by $\operatorname{res}_{q_r}$,
	which proves~\eqref{jet:realized-subbundle}.
	
	For each $x\in V$, consider the restriction map
	\[
	\Gamma E\longrightarrow\prod_{y\in B_r(x)}E_y,
	\qquad
	\sigma\longmapsto(\sigma_y)_{y\in B_r(x)}.
	\]
	This map is surjective, since any section over the ball
	can be extended by zero to the whole vertex set.
	Hence locality of $D$ is equivalent to the existence
	of a unique linear map
	\[
	\bar D_x:\prod_{y\in B_r(x)}E_y\longrightarrow F_x
	\]
	through which the map $\sigma\mapsto D(\sigma)_x$
	factors. Collecting these maps over all $x\in V$ gives
	a unique morphism $\bar D:\Rj^rE\to F$ satisfying
	$D=\bar D\,j_{R_r}$.
	This correspondence is linear and natural in $E$ and $F$,
	giving~\eqref{jet:local-universality}.
	
	Let $i:\Rj^rE\hookrightarrow\J^rE$ denote the inclusion.
	Since $j^r=i\,j_{R_r}$, the map $P\mapsto Pj^r$
	corresponds under~\eqref{jet:local-universality}
	to restriction $P\mapsto Pi$.
	
	The algebra $A$ is semisimple, so the inclusion $i$
	splits as a morphism of $A$-modules. Consequently,
	every morphism $\bar D:\Rj^rE\to F$ extends to an
	$A$-linear morphism $P:\J^rE\to F$.
	This proves surjectivity of the last map in
	\eqref{jet:operator-defect}.
	
	The factorization of $D$ and the extension of $\bar D$
	are illustrated by the following commutative diagram:
	
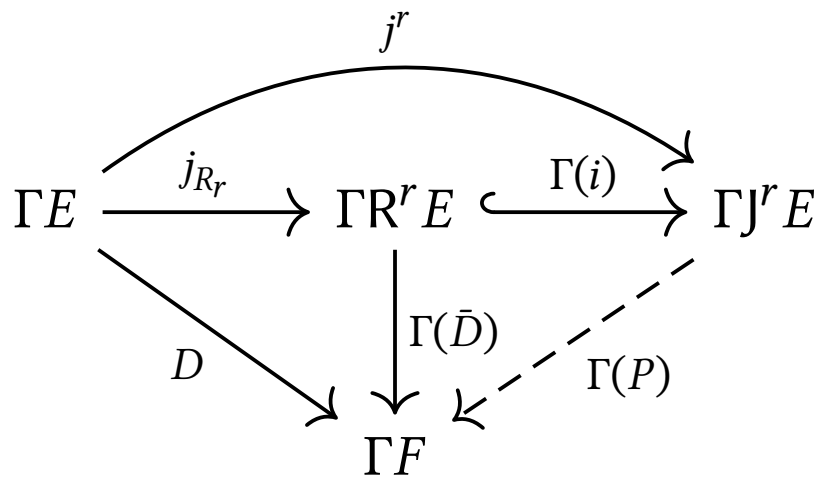
\[
	\begin{tikzcd}[column sep=large,row sep=large]
		\Gamma E
		\arrow[r,"j_{R_r}"]
		\arrow[rr,bend left=35,"j^r"]
		\arrow[dr,"D"']
		&\Gamma\Rj^rE
		\arrow[r,hook,"\Gamma(i)"]
		\arrow[d,"\Gamma(\bar D)"]
		&\Gamma\J^rE
		\arrow[dl,dashed,"\Gamma(P)"]\\
		&\Gamma F&
	\end{tikzcd}
	\]
	where $\bar D$ is uniquely determined by $D$,
	whereas its extension $P$ need not be unique.
	
	The kernel of the map $P\mapsto Pj^r$ consists precisely
	of the morphisms vanishing on $\Rj^rE$. These are exactly
	the morphisms that factor uniquely through the quotient
	$\J^rE/\Rj^rE$.
	This proves exactness of~\eqref{jet:operator-defect}.
	
	The representatives of a given $r$-local operator
	form a nonempty fiber of this surjective linear map,
	and hence an affine space over its kernel
	$\Hom_A(\J^rE/\Rj^rE,F)$.
\end{proof}

The space of pointwise realizable jet fields
$\Gamma\Rj^rE$ need not coincide with the image
$j^r(\Gamma E)$ of prolongation. Indeed, data on
neighboring balls may be independently realizable
without being restrictions of a single section.
% BEGIN ADDITION: single-edge-example
For example, let $K$ consist of a single edge $x-y$ and take
$E_x=E_y=\kk$. Write a first-order jet field as
$\xi_x=(a,b)$ and $\xi_y=(c,d)$, ordering both pairs by the
final vertices $x,y$. Each of these jets is pointwise realizable.
They come from one section precisely when $a=c$ and $b=d$.
% END ADDITION: single-edge-example

Since $V$ is finite, we have
\[
\Gamma\Rj^rE=A\,j^r(\Gamma E),
\]
where the right-hand side denotes the $A$-submodule
generated by prolongations of sections. This follows
from the fact that the idempotents $e_x$ select the
individual fibers.

Under the comparison established in
Theorem~\ref{dif:fmw}, this submodule corresponds
to the module of \emph{elemental jets} introduced
by Flood, Mantegazza and Winther
\cite[Definition~3.1]{Symbols}.

The order projections and structural morphisms
restrict to morphisms
\[
\pi^{r,m}:\Rj^rE\longrightarrow\Rj^mE,
\qquad
\delta_{r,s}:\Rj^{r+s}E\longrightarrow\Rj^r\Rj^sE.
\]
Indeed, by~\eqref{jet:structure}, restriction preserves
dependence on the final vertex, while concatenation
evaluates the data at the final vertex of the
concatenated path.

The universal properties expressed by
\eqref{cat:universal-hom} and
\eqref{jet:local-universality} concern different kinds
of data. The former describes morphisms over the
correspondence of path classes, whereas the latter
describes local linear operators on sections.

When $\Rj^rE$ is a proper submodule of $\J^rE$,
a local operator may admit more than one representing
morphism $P:\J^rE\to F$.
The kernel in~\eqref{jet:operator-defect} measures
precisely this freedom of choice.

\begin{proposition}\label{jet:projections}
	Let $0\le m\le r$. For every bundle $E$ and every
	$x\in V$, the image of the projection
	\[
	(\pi^{r,m}_E)_x:(\J^rE)_x\longrightarrow(\J^mE)_x
	\]
	consists precisely of the data on $s_m^{-1}(x)$ that
	are constant on the fibers of the transition map
	$i_{m,r}$. Consequently, $\pi^{r,m}_E$ is surjective
	for every bundle $E$ if and only if $i_{m,r}$ is injective.
	
	More precisely, let $\kk[S]$ denote the free vector
	space on a set $S$. For $x,y\in V$, define the relation
	space
	\[
	L_{m,r}(x,y)=
	\ker\bigl(
	\kk[N_m(x,y)]\longrightarrow\kk[N_r(x,y)]
	\bigr),
	\]
	where the linear map is induced by $i_{m,r}$.
	Define the obstruction bundle $\mathcal O^{r,m}(E)$ by
	\[
	\mathcal O^{r,m}(E)_x
	=\prod_{y\in V}\Hom_\kk(L_{m,r}(x,y),E_y).
	\]
	
	There is a canonical exact sequence in $\Fam_\kk(V)$:
	\begin{equation}\label{jet:relation-exact}
		0\longrightarrow\ker\pi^{r,m}\longrightarrow\J^rE
		\xrightarrow{\pi^{r,m}}\J^mE
		\xrightarrow{o^{r,m}}\mathcal O^{r,m}(E)
		\longrightarrow0.
	\end{equation}
	
	For a jet $\xi\in(\J^mE)_x$, let
	\[
	\widetilde\xi_{x,y}:\kk[N_m(x,y)]\longrightarrow E_y
	\]
	be the linear extension of its coordinate map on
	$N_m(x,y)$. The obstruction morphism is given by
	\[
	o^{r,m}_x(\xi)=
	\bigl(
	\widetilde\xi_{x,y}|_{L_{m,r}(x,y)}
	\bigr)_{y\in V}.
	\]
	
	A jet $\xi\in(\J^mE)_x$ admits an extension to order
	$r$ if and only if $o^{r,m}_x(\xi)=0$.
\end{proposition}

\begin{proof}
	By~\eqref{jet:structure}, restriction along $i_{m,r}$
	gives data that are constant on the fibers of this map.
	Conversely, any such data determine values on the image
	of $i_{m,r}$, which can be extended by zero to the
	remaining path classes in $N_r$.
	
	In particular, if $i_{m,r}$ is injective, then
	$\pi^{r,m}_E$ is surjective for every bundle $E$.
	If two distinct classes are identified by $i_{m,r}$,
	we can use the constant one-dimensional bundle and
	assign different values to these classes. The resulting
	jet does not belong to the image of the projection.
	
	For fixed $x,y\in V$, consider the linear map
	\[
	u_{x,y}:\kk[N_m(x,y)]\longrightarrow\kk[N_r(x,y)]
	\]
	induced by $i_{m,r}$. Its kernel is $L_{m,r}(x,y)$,
	and its cokernel is canonically identified with
	\[
	C_{x,y}:=
	\kk[N_r(x,y)\setminus i_{m,r}(N_m(x,y))].
	\]
	We therefore have an exact sequence
	\[
	0\longrightarrow L_{m,r}(x,y)
	\longrightarrow\kk[N_m(x,y)]
	\xrightarrow{u_{x,y}}\kk[N_r(x,y)]
	\longrightarrow C_{x,y}\longrightarrow0.
	\]
	
	Applying the contravariant functor $\Hom_\kk(-,E_y)$
	gives the exact sequence
	\[
	\begin{aligned}
		0\longrightarrow\Hom_\kk(C_{x,y},E_y)
		&\longrightarrow\Hom_\kk(\kk[N_r(x,y)],E_y)\\
		&\xrightarrow{u_{x,y}^*}
		\Hom_\kk(\kk[N_m(x,y)],E_y)\\
		&\longrightarrow\Hom_\kk(L_{m,r}(x,y),E_y)
		\longrightarrow0.
	\end{aligned}
	\]
	Exactness follows from the fact that every linear map
	from a vector subspace to $E_y$ extends to the whole
	vector space.
	
	Under the identification of path coordinates with
	linear maps from the corresponding free vector spaces,
	$u_{x,y}^*$ is restriction along $i_{m,r}$.
	The last nonzero morphism is restriction to the
	relation space $L_{m,r}(x,y)$.
	
	Taking the product over $y\in V$ gives, at each center
	$x$, the fiber of the exact sequence
	\eqref{jet:relation-exact}. In particular, the last
	nonzero morphism is precisely $o^{r,m}$, and its
	surjectivity follows from the extension of linear maps
	defined on $L_{m,r}(x,y)$.
	
	Exactness at $\J^mE$ now shows that a jet admits an
	extension to order $r$ if and only if its obstruction
	vanishes.
\end{proof}

The relation space $L_{m,r}(x,y)$ is generated by
differences of basis vectors $e_\alpha-e_\beta$,
where $\alpha,\beta\in N_m(x,y)$ have the same image
under $i_{m,r}$.

More precisely, there is a canonical decomposition
\[
L_{m,r}(x,y)
=\bigoplus_S\ker\bigl(\kk[S]\xrightarrow{\sum}\kk\bigr)
\simeq\bigoplus_S\widetilde H_0(S;\kk),
\]
where $S$ ranges over the nonempty fibers of the
restriction of $i_{m,r}$ to $N_m(x,y)$, regarded as
discrete spaces, and the map $\sum$ adds the coefficients
of the basis vectors.

Thus the kernel of the jet projection consists of data
supported on order-$r$ path classes with no representative
of length at most $m$, whereas its cokernel records the
new identifications among order-$m$ path classes.

The obstruction to extending an individual jet to a
higher order should be distinguished from the differential
compatibility conditions for a jet field to arise from
a single section, which we shall study below.

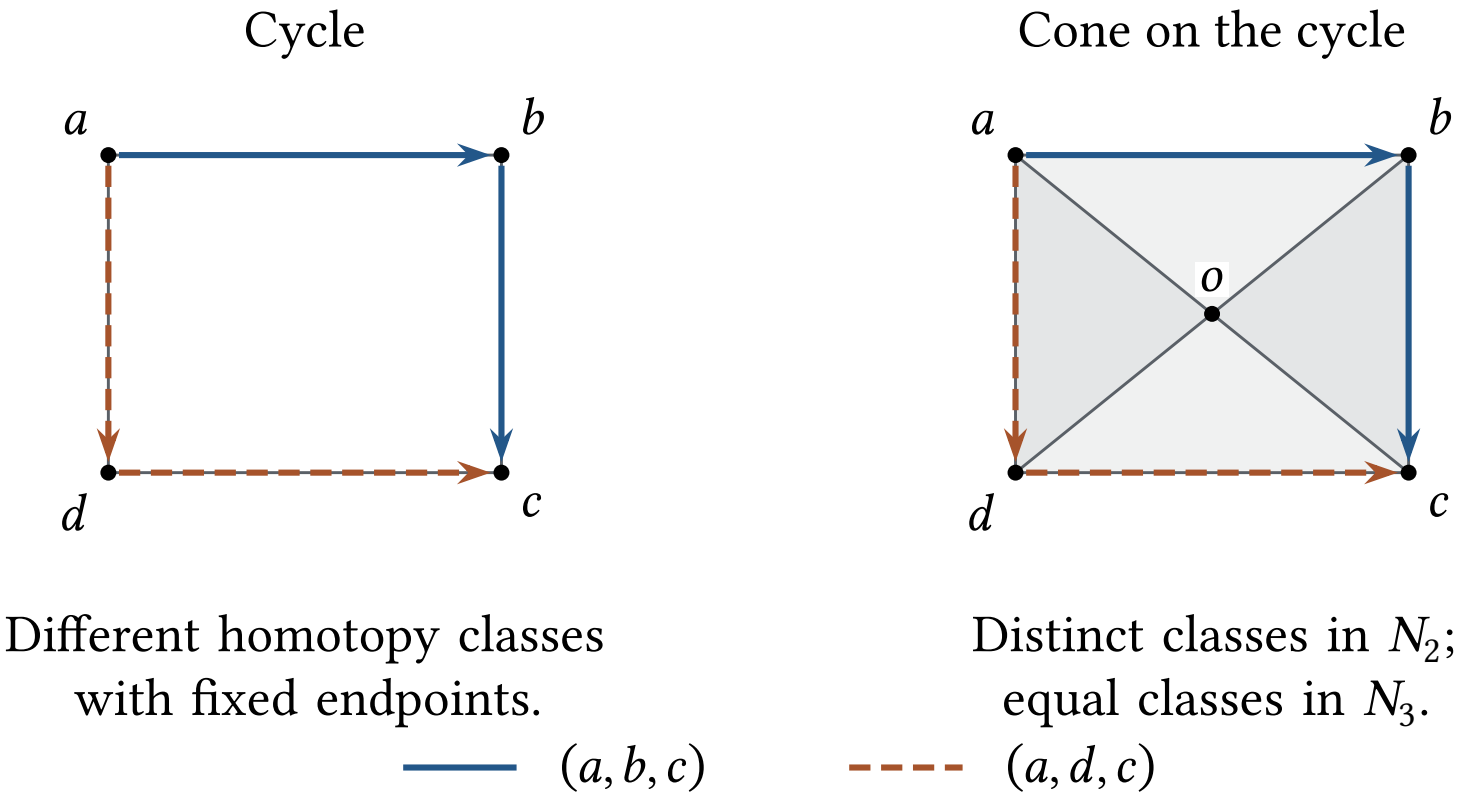
\begin{example}\label{jet:late-relation}
	Let $K$ be the cone with apex $o$ over the four-edge
	cycle $a,b,c,d,a$. Its maximal simplices are
	$oab$, $obc$, $ocd$ and $oda$.

% BEGIN ADDITION: bounded-paths-figure
\begin{figure}[tbp]
\centering
\begin{tikzpicture}[
  x=1cm,y=1cm,
  every node/.style={font=\small},
  base edge/.style={draw=jetgray,line width=.55pt},
  first path/.style={
    draw=jetblue,line width=1.15pt,
    -{Stealth[length=2.2mm,width=1.5mm]},
    shorten <=2pt,shorten >=2pt},
  second path/.style={
    draw=jetrust,line width=1.15pt,dash pattern=on 4pt off 2pt,
    -{Stealth[length=2.2mm,width=1.5mm]},
    shorten <=2pt,shorten >=2pt}]

  \begin{scope}[xshift=-3cm]
    \coordinate (a) at (-1.3,1.05);
    \coordinate (b) at (1.3,1.05);
    \coordinate (c) at (1.3,-1.05);
    \coordinate (d) at (-1.3,-1.05);
    \node at (0,1.85) {Cycle};
    \draw[base edge] (a)--(b)--(c)--(d)--cycle;
    \draw[first path] (a)--(b);
    \draw[first path] (b)--(c);
    \draw[second path] (a)--(d);
    \draw[second path] (d)--(c);
    \foreach \v in {a,b,c,d}
      \fill (\v) circle (1.5pt);
    \node[above left] at (a) {$a$};
    \node[above right] at (b) {$b$};
    \node[below right] at (c) {$c$};
    \node[below left] at (d) {$d$};
    \node[anchor=north,align=center,text width=5.1cm] at (0,-1.85)
      {Different homotopy classes\\ with fixed endpoints.};
  \end{scope}

  \begin{scope}[xshift=3cm]
    \coordinate (a) at (-1.3,1.05);
    \coordinate (b) at (1.3,1.05);
    \coordinate (c) at (1.3,-1.05);
    \coordinate (d) at (-1.3,-1.05);
    \coordinate (o) at (0,0);
    \node at (0,1.85) {Cone on the cycle};
    \fill[jetgray!9] (o)--(a)--(b)--cycle;
    \fill[jetgray!16] (o)--(b)--(c)--cycle;
    \fill[jetgray!9] (o)--(c)--(d)--cycle;
    \fill[jetgray!16] (o)--(d)--(a)--cycle;
    \draw[base edge] (a)--(b)--(c)--(d)--cycle;
    \draw[base edge] (a)--(o)--(c);
    \draw[base edge] (b)--(o)--(d);
    \draw[first path] (a)--(b);
    \draw[first path] (b)--(c);
    \draw[second path] (a)--(d);
    \draw[second path] (d)--(c);
    \foreach \v in {a,b,c,d,o}
      \fill (\v) circle (1.5pt);
    \node[above left] at (a) {$a$};
    \node[above right] at (b) {$b$};
    \node[below right] at (c) {$c$};
    \node[below left] at (d) {$d$};
    \node[above=3pt,fill=white,inner sep=1pt] at (o) {$o$};
    \node[anchor=north,align=center,text width=5.1cm] at (0,-1.85)
      {Distinct classes in $N_2$;\\ equal classes in $N_3$.};
  \end{scope}

  \draw[draw=jetblue,line width=1.15pt]
    (-2.35,-3.0)--(-1.6,-3.0);
  \node[anchor=west] at (-1.45,-3.0) {$(a,b,c)$};
  \draw[draw=jetrust,line width=1.15pt,
    dash pattern=on 4pt off 2pt]
    (.6,-3.0)--(1.35,-3.0);
  \node[anchor=west] at (1.5,-3.0) {$(a,d,c)$};
\end{tikzpicture}

\smallskip
{\small In the cone:}
\[
\begin{array}{c@{\quad}c@{\;}c@{\;}c@{\;}c@{\;}c@{\;}c@{\;}c@{\;}c@{\;}c}
 & (a,b,c)&\longrightarrow&(a,o,b,c)&\longrightarrow&(a,o,c)
   &\longrightarrow&(a,o,d,c)&\longrightarrow&(a,d,c)\\[3pt]
 \text{length}&2&&3&&2&&3&&2
\end{array}
\]
\caption{Two paths with the same endpoints. In the cycle, the
highlighted paths represent different homotopy classes. In the
filled cone they are homotopic, but their classes remain distinct
under the length bound $2$. The displayed sequence realizes their
equality under the bound $3$; its second row gives the intermediate
path lengths. Solid and dashed lines distinguish the two paths.}
\label{fig:bounded-paths}
\end{figure}
% END ADDITION: bounded-paths-figure

	The paths $(a,b,c)$ and $(a,d,c)$ represent distinct
	classes in $N_2(a,c)$. Neither path admits a
	length-decreasing elementary move, and length-increasing
	moves are forbidden at order two.
	
	At order three, however, the two paths become equivalent:
	\[
	(a,b,c)\sim(a,o,b,c)\sim(a,o,c)
	\sim(a,o,d,c)\sim(a,d,c).
	\]
	Thus two distinct classes at order two have the same
	image under $i_{2,3}$.
	
	For a constant bundle with nonzero fiber, the values
	on these two classes can be prescribed independently
	at order two, but they must coincide if the jet is to
	admit an extension to order three.
	Consequently, $\pi^{3,2}$ is not surjective,
	even though $K$ is contractible.
\end{example}

\subsection{Infinite-order jets and compatible extensions}

The conditions of Theorem~\ref{cat:infinite} are satisfied
for categories of families over sets. Hence the colimit
of the path correspondences
\[
\Pi(K)=\colim_r N_r(K)
\]
defines a comonad on $\Fam_\kk(V)$.

Passing to the colimit removes the length restriction
on intermediate paths: two edge paths represent the
same arrow in $\Pi(K)$ if and only if they are related
by a finite sequence of elementary moves
\eqref{jet:path-relations}, without a prescribed length
bound.

The resulting category is a groupoid. The inverse of
an arrow represented by a path $p$ is represented by
the reversed path $p^{-1}$, since successive deletion
of backtracks reduces $pp^{-1}$ and $p^{-1}p$ to the
identity paths at their respective endpoints.

Viewing an edge path as a path in the geometric
realization $|K|$ defines a canonical functor
\[
\Pi(K)\longrightarrow\Pi_1(|K|;V),
\]
where $\Pi_1(|K|;V)$ is the fundamental groupoid
with object set $V$ and arrows given by homotopy
classes of paths with fixed endpoints.

This functor is an isomorphism. Indeed, choosing a
maximal tree in the edge graph of each connected
component gives generators corresponding to the
edges outside the tree, with relations imposed by
the boundaries of the triangular faces.
Simplices of dimension greater than two do not affect
the fundamental group
\cite[Propositions~1.26 and~1A.2]{Hatcher}.
The tree paths from a chosen base vertex to the other
vertices identify the corresponding arrow sets with
the fundamental group at that vertex.
Thus the canonical functor induces a bijection on
every arrow set.

Denote the correspondence functor associated with
$\Pi(K)$ by $\J^\infty$. By
Theorem~\ref{cat:infinite}, we have
\begin{equation}\label{jet:infinite-fibre}
	(\J^\infty E)_x
	=\prod_{a\in\Pi(K)(x,-)}E_{t(a)}
	\simeq\lim_r(\J^rE)_x.
\end{equation}
Theorem~\ref{cat:representations} then gives an
equivalence of categories
\begin{equation}\label{jet:groupoid-coalgebras}
	\mathsf{Coalg}(\J^\infty)
	\simeq
	\mathsf{Fun}(\Pi_1(|K|;V),\Vect_\kk).
\end{equation}

Since $\Pi(K)$ is a groupoid, the transport maps
$T_a:E_{s(a)}\to E_{t(a)}$ in such a representation
are all isomorphisms.

An arbitrary splitting $\sigma:E\to\J^1E$ of
$\pi^{1,0}_E$ does not necessarily extend to a
$\J^\infty$-coalgebra structure on $E$.
As we shall show in
Proposition~\ref{con:flat-representations},
such an extension exists if and only if the
connection determined by $\sigma$ is flat.

A jet $\xi\in(\J^rE)_x$ is said to \emph{admit a
	compatible extension to all orders} if there exists
a family of jets
\[
\xi_n\in(\J^nE)_x,\qquad n\ge0,
\]
such that
\[
\xi_r=\xi,\qquad
(\pi^{n,m}_E)_x(\xi_n)=\xi_m
\quad\text{for all }0\le m\le n.
\]
Equivalently, $\xi$ lies in the image of the canonical
projection $(\J^\infty E)_x\to(\J^rE)_x$.

\begin{corollary}\label{jet:extendibility}
	A jet $\xi\in(\J^rE)_x$ admits a compatible extension
	to all orders if and only if its values are constant
	on the fibers of the canonical map
	\[
	N_r(K;x,-)\longrightarrow\Pi(K)(x,-).
	\]
\end{corollary}

\begin{proof}
	By~\eqref{jet:infinite-fibre}, every jet admitting
	a compatible extension to all orders is obtained
	by restriction of an element of $(\J^\infty E)_x$.
	Its values are therefore constant on the fibers of
	the canonical map $N_r(K;x,-)\to\Pi(K)(x,-)$.
	
	Conversely, suppose that $\xi$ is constant on these
	fibers. It then determines well-defined values on
	the image of $N_r(K;x,-)$ in $\Pi(K)(x,-)$.
	Extend these values by zero to the remaining arrows
	with source $x$. This gives an element
	$\xi_\infty\in(\J^\infty E)_x$.
	
	Restricting $\xi_\infty$ along the canonical maps
	$N_m(K;x,-)\to\Pi(K)(x,-)$ for all $m\ge0$
	gives a compatible family of jets whose order-$r$
	component is $\xi$.
\end{proof}

Let $N_r^\infty=\im(N_r\to\Pi(K))$ be the set of
arrows of the fundamental groupoid that admit an
edge-path representative of length at most $r$.
By Corollary~\ref{jet:extendibility}, the jets admitting
a compatible extension to all orders form the subbundle
\begin{equation}\label{jet:extendible-part}
	\J_\infty^{r}E:=\im(\J^\infty E\to\J^rE),
	\qquad
	(\J_\infty^{r}E)_x
	\simeq\prod_{a\in N_r^\infty(x,-)}E_{t(a)}.
\end{equation}
The image is taken in the category of families.

The transition maps $N_m^\infty\to N_r^\infty$ for
$m\le r$ are inclusions, and composition in $\Pi(K)$
restricts to maps
\[
N_r^\infty\times_VN_s^\infty
\longrightarrow N_{r+s}^\infty,
\qquad (a,b)\longmapsto ab.
\]
Indeed, concatenating representatives of length at
most $r$ and $s$ gives a representative of length
at most $r+s$.

Restriction along the canonical surjection
$N_r\twoheadrightarrow N_r^\infty$ identifies the
correspondence functor $\J_{N_r^\infty}$ with the
subfunctor $\J_\infty^r\subseteq\J^r$.

\begin{theorem}[The maximal subsystem with surjective projections]
	\label{jet:extendible-tower}
	For every bundle $E$, the inclusions
	\eqref{jet:extendible-part} define an inverse subsystem
	$(\J_\infty^rE)_r$ of $(\J^rE)_r$ with surjective
	order projections.
	The prolongations $j^r$ take values in
	$\Gamma\J_\infty^rE$, and the structural morphisms
	$\delta_{r,s}$ restrict to morphisms
	\[
	\J_\infty^{r+s}E
	\longrightarrow\J_\infty^r\J_\infty^sE.
	\]
	Moreover,
	\begin{equation}\label{jet:extendible-intersection}
		\J_\infty^rE
		=\bigcap_{n\ge r}
		\im(\pi^{n,r}:\J^nE\to\J^rE),
		\qquad
		\lim_r\J_\infty^rE\simeq\J^\infty E.
	\end{equation}
	
	Let $(T^r)_r$ be any inverse system in $\Fam_\kk(V)$
	with surjective transition maps $T^{r+1}\to T^r$.
	Every morphism of inverse systems
	\[
	(T^r)_r\longrightarrow(\J^rE)_r
	\]
	factors uniquely through the subsystem
	$(\J_\infty^rE)_r$.
	In particular, $(\J_\infty^rE)_r$ is the largest
	subsystem of $(\J^rE)_r$ with surjective transition maps.
	
	Since a pointwise realizable jet depends only on the
	final vertex of the path, it is constant on the fibers
	of the canonical map $N_r\to\Pi(K)$.
	We therefore have natural inclusions
	\[
	\Rj^rE\hookrightarrow\J_\infty^rE
	\hookrightarrow\J^rE,
	\]
	compatible with the order projections.
	For $0\le m\le r$, the following diagram commutes
	in $\Fam_\kk(V)$:
	\begin{equation}\label{jet:three-towers}
		\begin{tikzcd}[column sep=large,row sep=large]
			\Rj^rE
			\arrow[r,hook]
			\arrow[d,two heads]
			&\J_\infty^rE
			\arrow[r,hook]
			\arrow[d,two heads]
			&\J^rE
			\arrow[d,"\pi^{r,m}"]\\
			\Rj^mE
			\arrow[r,hook]
			&\J_\infty^mE
			\arrow[r,hook]
			&\J^mE.
		\end{tikzcd}
	\end{equation}
	At orders $r=0,1$, both horizontal inclusions
	are isomorphisms.
\end{theorem}
\begin{proof}
	For $m\le r$, we have
	$N_m^\infty(x,y)\subseteq N_r^\infty(x,y)$.
	The corresponding order projections of
	$(\J_\infty^r)_r$ are therefore surjective, since
	restriction to a subset of coordinates is surjective.
	
	Prolongation depends only on the final vertex of
	the path and hence takes values in $\Gamma\J_\infty^rE$.
	The composition maps
	\[
	N_r^\infty\times_VN_s^\infty
	\longrightarrow N_{r+s}^\infty
	\]
	are compatible with the composition maps of the original
	system through the canonical surjections
	$N_r\to N_r^\infty$.
	By Theorem~\ref{cat:tower}, they induce the structural
	morphisms of $(\J_\infty^r)_r$, and the inclusions
	$\J_\infty^r\hookrightarrow\J^r$ are compatible with
	these morphisms.
	
	Since
	\[
	\bigcup_{r\ge0}N_r^\infty=\Pi(K),
	\]
	a compatible family of jets in $(\J_\infty^rE)_r$
	is precisely a family of values indexed by the arrows
	of $\Pi(K)$, as in~\eqref{jet:infinite-fibre}.
	This gives the limit isomorphism in
	\eqref{jet:extendible-intersection}.
	
	By Proposition~\ref{jet:projections}, a jet belongs
	to every image $\im\pi^{n,r}$, $n\ge r$, if and only
	if its values agree on every pair of order-$r$ path
	classes identified at some finite order.
	Two such classes are identified at some finite order
	if and only if they have the same image in $\Pi(K)$.
	Indeed, every finite sequence of elementary moves
	is realized under a sufficiently large length bound.
	Corollary~\ref{jet:extendibility} therefore gives
	\[
	\J_\infty^rE
	=\bigcap_{n\ge r}\im\pi^{n,r}.
	\]
	In particular, every jet belonging to this intersection
	admits a compatible extension to all orders.
	
	Now let $\varphi^r:T^r\to\J^rE$ be the components
	of a morphism of inverse systems as in the statement.
	Fix $x\in V$ and $t\in(T^r)_x$.
	For every $n\ge r$, surjectivity of the transition
	maps gives a lift of $t$ to $(T^n)_x$.
	Compatibility of the morphisms $\varphi^r$ with the
	order projections implies that
	\[
	\varphi_x^r(t)\in\im(\pi^{n,r}_E)_x
	\qquad\text{for every }n\ge r.
	\]
	By the intersection formula just proved, we have
	$\varphi_x^r(t)\in(\J_\infty^rE)_x$.
	Thus each $\varphi^r$ factors through the inclusion
	$\J_\infty^rE\hookrightarrow\J^rE$.
	These factorizations are linear and compatible with
	the transition maps, and they are unique because
	the inclusions are monomorphisms.
	This proves the asserted universal property and
	maximality.
	
	Finally, a pointwise realizable jet assigns the
	same value to all paths with the same final vertex.
	In particular, its values agree on classes having
	the same image in $\Pi(K)$.
	This gives the inclusion
	$\Rj^rE\hookrightarrow\J_\infty^rE$.
	Commutativity of~\eqref{jet:three-towers} follows
	from the restriction formulas, and surjectivity of
	the projections in the left column follows from
	$B_m(x)\subseteq B_r(x)$.
	
	At orders $r=0,1$, there is at most one path class
	between any two fixed vertices. Thus a jet at either
	order automatically depends only on the final vertex,
	and both inclusions are isomorphisms.
\end{proof}
% BEGIN ADDITION: two-inclusions-example
The two panels of Figure~\ref{fig:bounded-paths} also illustrate
the different inclusions in~\eqref{jet:three-towers}. Take the
constant family with fiber $\kk$ and the center $a$. On the
four-edge cycle, the two paths from $a$ to $c$ represent different
arrows of the fundamental groupoid, and
\[
 (\Rj^2E)_a\subsetneq(\J_\infty^2E)_a=(\J^2E)_a.
\]
For the cone, the fundamental groupoid has a unique arrow between
any two vertices, whereas the two paths remain distinct at order
two. Hence
\[
 (\Rj^2E)_a=(\J_\infty^2E)_a\subsetneq(\J^2E)_a.
\]
% END ADDITION: two-inclusions-example

For a finite complex $K$ and a fixed order $r$, the set
$N_r(K)$ is finite. Hence all pairs of its elements
that have the same image in $\Pi(K)$ are already
identified at some common finite order.
As stated in Lemma~\ref{app:finite-stabilization},
there exists an integer $b_K(r)\ge r$, depending only
on $K$ and $r$, such that
\[
\im(\pi^{n,r}_E)=\J_\infty^rE
\qquad\text{for all }n\ge b_K(r)
\]
and every coefficient bundle $E$.
In particular, stabilization does not require the
fibers of $E$ to be finite-dimensional.

This is precisely the Mittag--Leffler condition.
Passing to the stable images of an inverse system
satisfying this condition gives a system with
surjective transition maps and the same inverse
limit \cite[Tags~0594 and~0596]{StacksML}.
Formula~\eqref{jet:extendible-part} gives a geometric
description of these stable images in terms of arrows
of the fundamental groupoid and makes the construction
compatible with the structural morphisms $\delta_{r,s}$.

The three systems in~\eqref{jet:three-towers} thus
distinguish three kinds of data. At a fixed center,
a jet in $\Rj^rE$ is determined by the final vertices
of paths, a jet in $\J_\infty^rE$ by their homotopy
classes with fixed endpoints, and a jet in $\J^rE$
by their equivalence classes under the prescribed
length bound on intermediate paths.

For a jet field, however, pointwise realizability
does not imply that there exists a single section
$\sigma$ such that $\xi=j^r\sigma$.
This holonomicity condition will be characterized
by the Spencer operator in Theorem~\ref{dif:spencer}.

The constructions of this section also apply to
locally finite simplicial complexes when working
in the category of families $\Fam_\kk(V)$.
Indeed, for each vertex $x$ and each finite order
$r$, both the ball $B_r(x)$ and the set of edge
paths of length at most $r$ starting at $x$ are finite.

In this setting, Proposition~\ref{jet:path-model},
the fiberwise formulas
\eqref{jet:fibres}--\eqref{jet:structure},
the characterization of pointwise realizability
and the universal property for local operators
in Proposition~\ref{jet:realizable}, and the
description of projections in
Proposition~\ref{jet:projections} remain valid.
In~\eqref{jet:local-universality}--\eqref{jet:operator-defect},
the morphism spaces $\Hom_A$ are replaced by
$\Hom_V$ in the category of families.
The extension of a representing morphism is obtained
by splitting the inclusion
$\Rj^rE\hookrightarrow\J^rE$ fiberwise.

The limit description~\eqref{jet:infinite-fibre},
the equivalence of categories
\eqref{jet:groupoid-coalgebras}, the criterion in
Corollary~\ref{jet:extendibility}, and the maximality
property of Theorem~\ref{jet:extendible-tower}
also remain valid.

The global module equivalence
\[
\Fam_\kk(V)\simeq A\text{-}\mathsf{Mod},
\]
the tensor identification
\[
\Gamma\J^rE\simeq B(N_r)\otimes_A\Gamma E,
\]
and the equality
\[
\Gamma\Rj^rE=A\,j^r(\Gamma E)
\]
are used in this paper only for finite vertex sets $V$.

% BEGIN ADDITION: locally-finite-stabilization
For a locally finite complex, the stabilization argument applies
at each fixed vertex. The uniform bound $b_K(r)$ stated above
uses finiteness of $K$.
% END ADDITION: locally-finite-stabilization
\section{Differential calculus and holonomicity}
\label{dif:section}
% BEGIN ADDITION: purpose-of-calculus
The path relations have so far been imposed geometrically.
We now recover them as holonomicity conditions for a differential
calculus on $K$. Its first two degrees describe the first jet
sequence and the second-order relations from which the higher
holonomic jets are built.
% END ADDITION: purpose-of-calculus

\subsection{Normalized cochains}

Let $K$ be the finite simplicial complex with vertex
set $V$ considered in Section~\ref{jet:section},
and retain the algebra $A=\kk^V$.

For each $q\geq0$, define
\[
S(K)_q
=\{(x_0,\ldots,x_q):\{x_0,\ldots,x_q\}\in K\}.
\]
Thus $S(K)_q$ consists of ordered sequences of $q+1$
vertices whose support is a simplex of $K$.
Here the support of a sequence is the set of vertices
occurring in it. Repetitions of vertices are allowed,
and no ordering of the vertex set $V$ is required.

Deleting a vertex and repeating a vertex in its
position define the face and degeneracy maps,
respectively, making $S(K)$ a simplicial set.

The normalized chain complex
$C_*^{\rm n}(S(K);\kk)$ is obtained by taking the
free $\kk$-vector space on $S(K)_q$ in each degree $q$
and quotienting by the subspace generated by degenerate
simplices. Its boundary is the alternating sum of
the face maps.

A simplex of $S(K)$ is degenerate if and only if
its vertex sequence contains two equal consecutive
vertices. The normalized cochains
\[
\Omega^q(K)
:=\Hom_\kk(C_q^{\rm n}(S(K);\kk),\kk)
\]
can therefore be identified with functions on vertex
sequences whose support is a simplex of $K$ and which
have no adjacent repetitions. We regard these functions
as defined on all of $S(K)_q$ by extending them by zero
on degenerate simplices.

In particular, $\Omega^0(K)=A$. As before, $e_x\in A$
denotes the characteristic function of the vertex $x$.

By a differential graded algebra (DGA), we mean a
unital graded associative algebra equipped with a
differential $d$ of degree $1$ satisfying $d^2=0$
and the graded Leibniz rule.
We do not assume graded commutativity.

\begin{proposition}\label{dif:dga}
	For $\alpha\in\Omega^p(K)$ and $\beta\in\Omega^q(K)$,
	define the differential and the product by
	\begin{align}
		(d\alpha)_{x_0\ldots x_{p+1}}
		&=\sum_{i=0}^{p+1}(-1)^i
		\alpha_{x_0\ldots\widehat{x_i}\ldots x_{p+1}},
		\label{dif:derivative}\\
		(\alpha\wedge\beta)_{x_0\ldots x_{p+q}}
		&=\alpha_{x_0\ldots x_p}\beta_{x_p\ldots x_{p+q}}.
		\label{dif:aw}
	\end{align}
	These operations make
	$\Omega^\bullet(K)=\bigoplus_{p\ge0}\Omega^p(K)$
	a differential graded algebra, generated as a graded
	algebra by $A=\Omega^0(K)$ and $dA\subseteq\Omega^1(K)$.
	
	The left and right $A$-module structures on
	$\Omega^p(K)$ are given by
	\[
	(a\alpha b)_{x_0\ldots x_p}
	=a_{x_0}\alpha_{x_0\ldots x_p}b_{x_p},
	\qquad a,b\in A.
	\]
	
	For a simplicial map $f:K\to L$, the pullback
	\[
	f^*:\Omega^\bullet(L)\longrightarrow\Omega^\bullet(K),
	\qquad
	(f^*\gamma)_{x_0\ldots x_q}
	=\gamma_{f(x_0)\ldots f(x_q)},
	\]
	where $\gamma\in\Omega^q(L)$, is a morphism of
	differential graded algebras.
\end{proposition}

\begin{proof}
	The DGA identities follow from the standard properties
	of the differential and the Alexander--Whitney product
	on normalized cochains.
	The left and right $A$-module structures follow
	directly from~\eqref{dif:aw} by taking factors of
	degree zero.
	A simplicial map $f:K\to L$ induces a simplicial map
	$S(K)\to S(L)$ and hence a morphism of the corresponding
	cochain DGAs.
	
	For a nondegenerate sequence $(x_0,\ldots,x_q)$,
	its characteristic cochain satisfies
	\[
	\omega_{x_0\ldots x_q}
	=e_{x_0}\,de_{x_1}\wedge\cdots\wedge de_{x_q}.
	\]
	Indeed, since consecutive vertices are distinct,
	the right-hand side evaluates to one on the specified
	sequence and to zero on every other sequence.
	These characteristic cochains form a basis of
	$\Omega^q(K)$, proving the generation statement.
\end{proof}

The Alexander--Whitney product~\eqref{dif:aw} is
generally not graded commutative. For graph reductions
of the universal differential calculus, see
\cite[\S~III]{DMH}.

Since nonadjacent repetitions are allowed, the degree
of a normalized cochain is not bounded by the dimension
of its simplicial support. Indeed, alternating two
vertices along a single edge gives nondegenerate
sequences of arbitrary length. Thus, whenever $K$
contains an edge, $\Omega^q(K)$ is nonzero for every
$q\geq0$.

This distinguishes $\Omega^\bullet(K)$ from the
ordinary oriented simplicial cochains $C^\bullet(K)$
used for integration, which vanish in degrees above
$\dim K$.

The importance of retaining nonadjacent repetitions
can be seen from the simplicial map
$f:\Delta^2\to\Delta^1$ defined by
$f(0)=f(2)=0$ and $f(1)=1$.
By~\eqref{dif:aw}, we have
\[
e_0f^*(e_0de_1de_0)e_2=e_0de_1de_2,
\]
where the idempotents outside $f^*$ belong to
$\Omega^0(\Delta^2)$.

Suppose that for each simplicial complex $K$ we
replace $\Omega^\bullet(K)$ by a quotient by a
differential graded ideal $I_K$, leaving degrees
zero and one unchanged. For pullbacks along all
simplicial maps to descend to these quotients,
we require
\[
f^*(I_L)\subseteq I_K
\qquad\text{for every simplicial map }f:K\to L.
\]
If the backtracking form $e_0de_1de_0$ belongs to
$I_{\Delta^1}$, the identity above implies that
$e_0de_1de_2$ belongs to $I_{\Delta^2}$.

The same argument applies to any ordered triangle
$(x,y,z)$ in $K$, using the simplicial map
$K\to\Delta^1$ that sends $y$ to $1$ and every
other vertex to $0$.
Thus removing all nonadjacent repetitions in
such a functorial quotient also eliminates the
degree-two characteristic cochains of ordered
triangles. These are precisely the cochains needed
to express the triangle components of curvature
in Section~\ref{con:section}.

In Schubel's dissertation, the product of scalar
cochains on an oriented simplicial complex is
obtained by alternating the cup product and is
not associative in general
\cite[Definition~2.1.6]{Schubel2018}.
It therefore differs from the Alexander--Whitney
product~\eqref{dif:aw}.
The action of cochains with values in linear maps
between fibers on vector-valued cochains is defined
there separately, without this alternation
\cite[Definition~5.1.5]{Schubel2018}.
\subsection{The first jet sequence}

Using the equivalence
$\Fam_\kk(V)\simeq A\text{-}\mathsf{Mod}$
for finite $V$, we identify each family $E$ with
its left $A$-module of sections in tensor expressions.
The same convention applies to $\J^rE$.

Let $B=B(N_1)=\kk^{N_1(K)}$, regarded as an
$A$-bimodule through the source and target maps:
\[
(a\varphi b)(\nu)
=a_{s_1(\nu)}\varphi(\nu)b_{t_1(\nu)},
\qquad a,b\in A,\quad \varphi\in B.
\]
Restriction to identity paths defines an
$A$-bimodule morphism $\epsilon:B\to A$.
Extending normalized $1$-cochains by zero on
identity paths identifies $\Omega^1(K)$ with
$\ker\epsilon$.

Let $e\in B$ be the constant function $1$.
Under this identification, the differential of
$a\in A$ is given by
\[
da=ea-ae,
\qquad (da)_{xy}=a_y-a_x.
\]
By the tensor identification~\eqref{cat:finite-kernel},
we have
\[
\J^1E\simeq B\otimes_A E.
\]

\begin{proposition}\label{dif:first-sequence}
	The following sequence is exact in the category
	of left $A$-modules:
	\begin{equation}\label{dif:sequence}
		\begin{tikzcd}[column sep=large]
			0\arrow[r]
			&\Omega^1\otimes_A E\arrow[r,hook,"i_E"]
			&\J^1E\arrow[r,two heads,"\epsilon_E"]
			&E\arrow[l,bend left=35,dashed,"j^1"]
			\arrow[r]&0.
		\end{tikzcd}
	\end{equation}
	Here $i_E$ and $\epsilon_E$ are induced by the
	inclusion $\Omega^1\hookrightarrow B$ and the
	restriction map $\epsilon:B\to A$, respectively.
	
	The prolongation $j^1(s)=e\otimes s$ is a
	$\kk$-linear splitting of $\epsilon_E$ and satisfies
	\begin{equation}\label{dif:jet-leibniz}
		j^1(as)=a\,j^1(s)+i_E(da\otimes s),
		\qquad a\in A,\quad s\in E.
	\end{equation}
	The dashed arrow in~\eqref{dif:sequence} denotes
	this $\kk$-linear splitting.

% BEGIN ADDITION: first-spencer-category
The kernel inclusion also has its universal property in the
underlying category of $\kk$-vector spaces; we use it there
to factor the $\kk$-linear map $j^1\epsilon_E-\id$.
% END ADDITION: first-spencer-category
	By the universal property of the kernel, there is
	a unique $\kk$-linear map
	\begin{equation}\label{dif:first-spencer}
		S_E^1:\J^1E\longrightarrow\Omega^1\otimes_A E,
		\qquad
		i_ES_E^1=j^1\epsilon_E-\id_{\J^1E}.
	\end{equation}
	We call $S_E^1$ the \emph{first Spencer operator}.
	It satisfies
	\begin{equation}\label{dif:spencer-leibniz}
		\begin{gathered}
			S_E^1(a\xi)=da\otimes\epsilon_E(\xi)+aS_E^1(\xi),
			\\
			S_E^1j^1=0,\qquad
			S_E^1i_E=-\id_{\Omega^1\otimes_A E},
		\end{gathered}
	\end{equation}
	for all $a\in A$ and $\xi\in\J^1E$.
\end{proposition}

\begin{proof}
	Since $A=\kk^V$ is a finite product of fields,
	every left $A$-module is flat. Tensoring the exact
	sequence of $A$-bimodules
	\[
	0\longrightarrow\Omega^1\longrightarrow B
	\xrightarrow{\epsilon} A\longrightarrow0
	\]
	with $E$ over $A$ therefore gives the exact sequence
	\eqref{dif:sequence} of left $A$-modules.
	
	Since $\epsilon(e)=1$, we have
	$\epsilon_Ej^1=\id_E$.
	Identity~\eqref{dif:jet-leibniz} follows directly
	from $ea=ae+da$.
	
	The map $j^1\epsilon_E-\id_{\J^1E}$ takes values
	in $\ker\epsilon_E$ and hence factors uniquely
	through $i_E$, defining the $\kk$-linear operator
	$S_E^1$.
	
	Using~\eqref{dif:jet-leibniz}, we obtain
	\begin{align*}
		i_ES_E^1(a\xi)
		&=j^1(a\epsilon_E(\xi))-a\xi\\
		&=a\,i_ES_E^1(\xi)+i_E(da\otimes\epsilon_E(\xi)).
	\end{align*}
	Injectivity of $i_E$ gives the Leibniz rule
	in~\eqref{dif:spencer-leibniz}.
	The remaining identities follow directly from
	$\epsilon_Ej^1=\id_E$ and $\epsilon_Ei_E=0$.
\end{proof}

For a first-order jet field $\xi\in\Gamma\J^1E$, write
$\xi_{x;y}\in E_y$ for its value on the identity path
or directed edge from $x$ to $y$. On vertices and directed
edges, respectively, we have
\begin{equation}\label{dif:first-coordinates}
	(\epsilon_E\xi)_x=\xi_{x;x},\qquad
	(S_E^1\xi)_{xy}=\xi_{y;y}-\xi_{x;y}.
\end{equation}
% BEGIN ADDITION: single-edge-spencer
For the single-edge field $\xi_x=(a,b)$, $\xi_y=(c,d)$ considered
in Section~\ref{jet:section}, these components are $d-b$ and
$a-c$. Their vanishing is exactly the agreement of the two
pointwise realizations.
% END ADDITION: single-edge-spencer

Setting
\[
m_x=\xi_{x;x},\qquad
\eta_{xy}=\xi_{x;y}-m_y,
\]
we obtain the $\kk$-linear decomposition
\[
\J^1E\simeq E\oplus(\Omega^1\otimes_A E),
\qquad
\xi\longmapsto(\epsilon_E\xi,-S_E^1\xi).
\]
In this decomposition, the left $A$-action and the
Spencer operator are given by
\[
a(m,\eta)=(am,a\eta-da\otimes m),
\qquad S_E^1(m,\eta)=-\eta.
\]

This decomposition and the left $A$-action agree with
those of Flood, Mantegazza and Winther
\cite[(2.18), (2.23)]{FMW}.
Under this identification, their inclusion
$\iota^1_{d,E}$ corresponds to $i_E$, and their
$\kk$-linear retraction $\rho_{d,E}$
\cite[(2.30)]{FMW} corresponds to $-S_E^1$.
Our sign convention for the Spencer operator thus
agrees with~\cite[Remark~3.6, (3.6)]{Higher}
at $n=1$, $m=0$.

For a morphism of left $A$-modules $f:E\to F$,
the naturality of $j^1$, $\epsilon$ and $i$ implies
the naturality of the first Spencer operator.
Thus the following diagram commutes in the category
of $\kk$-vector spaces:
\[
\begin{tikzcd}[column sep=large]
	\J^1E\arrow[r,"S_E^1"]\arrow[d,"\J^1f"']
	&\Omega^1\otimes_A E\arrow[d,"\id\otimes f"]\\
	\J^1F\arrow[r,"S_F^1"']
	&\Omega^1\otimes_A F.
\end{tikzcd}
\]
Indeed, composing both paths with $i_F$ gives the
same map by~\eqref{dif:first-spencer} and the
naturality of the maps in the first jet sequence.
The horizontal arrows are $\kk$-linear, whereas
the vertical arrows are $A$-linear.

\subsection{Semiholonomic jets and the obstruction to holonomicity}

The coordinates $\zeta_{x;y;z}\in E_z$ of an iterated
first jet in $\J^1\J^1E$ are indexed by sequences of
two steps, each of which is either an edge or a
stationary step.

The two natural projections to $\J^1E$ are given by
\[
(\epsilon_{\J^1E}\zeta)_{x;z}=\zeta_{x;x;z},
\qquad
(\J^1\epsilon_E\zeta)_{x;z}=\zeta_{x;z;z}.
\]
The module of \emph{second-order semiholonomic jets}
is defined as their equalizer in the category of
left $A$-modules:
\begin{equation}\label{dif:semiholonomic}
	\overline\J^2E=\Eq(\epsilon_{\J^1E},\J^1\epsilon_E),
	\qquad
	\zeta_{x;x;z}=\zeta_{x;z;z}.
\end{equation}
Thus semiholonomicity means that the value assigned
to a one-edge path is independent of the position
of the stationary step.

Writing $u_E$ for the canonical inclusion, we have
the equalizer diagram
\[
\begin{tikzcd}[column sep=large]
	\overline\J^2E\arrow[r,hook,"u_E"]
	&\J^1\J^1E
	\arrow[r,shift left=.6ex,"\epsilon_{\J^1E}"]
	\arrow[r,shift right=.6ex,"\J^1\epsilon_E"']
	&\J^1E.
\end{tikzcd}
\]
By the universal property of the equalizer, every
$A$-linear map $v:F\to\J^1\J^1E$ satisfying
\[
\epsilon_{\J^1E}v=\J^1\epsilon_E\,v
\]
factors uniquely through $u_E$.

For each $p\geq0$, extend the first Spencer operator
to a $\kk$-linear map
\[
S_E^{1,p}:\Omega^p\otimes_A\J^1E
\longrightarrow\Omega^{p+1}\otimes_A E
\]
by setting
\begin{equation}\label{dif:extended-first}
	S_E^{1,p}(\alpha\otimes\xi)
	=d\alpha\otimes\epsilon_E(\xi)
	+(-1)^p\alpha\wedge S_E^1(\xi).
\end{equation}
Here the product with $\alpha$ acts on the form
component of $\Omega^1\otimes_A E$.

The formula is well defined on the tensor product:
the expressions for $\alpha a\otimes\xi$ and
$\alpha\otimes a\xi$ agree by the graded Leibniz
rule for $d$ and~\eqref{dif:spencer-leibniz}.

Consider the composite
\[
\J^1\J^1E
\xrightarrow{S^1_{\J^1E}}
\Omega^1\otimes_A\J^1E
\xrightarrow{S_E^{1,1}}
\Omega^2\otimes_A E.
\]
We denote this composite and its restriction to
semiholonomic jets by
\begin{equation}\label{dif:quadratic-operator}
	\widetilde C_E=S_E^{1,1}S^1_{\J^1E},
	\qquad
	C_E=\widetilde C_Eu_E:
	\overline\J^2E\longrightarrow\Omega^2\otimes_A E.
\end{equation}

\begin{proposition}\label{dif:quadratic}
	The structural morphism
	$\delta_{1,1}:\J^2E\to\J^1\J^1E$
	factors uniquely through the semiholonomic module
	as
	\[
	\delta_{1,1}=u_E\bar\delta_{1,1},
	\qquad
	\bar\delta_{1,1}:\J^2E\to\overline\J^2E.
	\]
	The map $C_E$ is $A$-linear, and the sequence
	\[
	\begin{tikzcd}[column sep=large]
		0\arrow[r]
		&\J^2E\arrow[r,hook,"\bar\delta_{1,1}"]
		&\overline\J^2E\arrow[r,"C_E"]
		&\Omega^2\otimes_A E\arrow[r]&0
	\end{tikzcd}
	\]
	is exact in the category of left $A$-modules.
	Moreover, $C_E$ admits an $A$-linear right inverse,
	natural in $E$.
	
	Thus $\bar\delta_{1,1}$ identifies $\J^2E$ with
	$\ker C_E$, and $C_E$ measures the obstruction
	to holonomicity of a second-order semiholonomic jet.
	
	In coordinates, this obstruction is given by
	\begin{equation}\label{dif:quadratic-coordinates}
		(C_E\zeta)_{xyz}
		=\zeta_{x;z;z}-\zeta_{x;y;z},
	\end{equation}
	for every $(x,y,z)\in S(K)_2$ with $x\ne y$
	and $y\ne z$, including the case $z=x$.
\end{proposition}

\begin{proof}
	Let $\zeta\in\J^1\J^1E$ and set
	$\alpha=S^1_{\J^1E}(\zeta)$.
	By~\eqref{dif:first-coordinates}, its components are
	\[
	\alpha_{xy;z}
	=\zeta_{y;y;z}-\zeta_{x;y;z}.
	\]
	As usual, components with a degenerate form index
	are understood to be zero.
	
	For a nondegenerate sequence $(x,y,z)\in S(K)_2$,
	formula~\eqref{dif:extended-first} gives
	\[
	(S_E^{1,1}\alpha)_{xyz}
	=\alpha_{yz;z}-\alpha_{xz;z}+\alpha_{xy;z}.
	\]
	Substituting the coordinate expression for $\alpha$,
	we obtain
	\[
	\begin{aligned}
		(\widetilde C_E\zeta)_{xyz}
		={}&\zeta_{x;z;z}-\zeta_{x;y;z}\\
		&+\zeta_{y;y;z}-\zeta_{y;z;z}.
	\end{aligned}
	\]
	If $\zeta$ is semiholonomic, the last two terms
	cancel by~\eqref{dif:semiholonomic}.
	This proves~\eqref{dif:quadratic-coordinates},
	including the case $z=x$.
	The resulting map $C_E$ is $A$-linear, since both
	terms in~\eqref{dif:quadratic-coordinates} are
	multiplied by $a_x$ under the left action of $a\in A$.
	
	By the coordinate formula for $\delta_{1,1}$
	in~\eqref{jet:structure}, its values depend only on
	the class of the concatenated path in $N_2(K)$.
	In particular, they are independent of the position
	of a stationary step. Thus $\delta_{1,1}$ takes values
	in the equalizer~\eqref{dif:semiholonomic}, whose
	universal property gives the unique factorization
	\[
	\delta_{1,1}=u_E\bar\delta_{1,1}.
	\]
	Since $\delta_{1,1}$ is injective, so is
	$\bar\delta_{1,1}$.
	
	It remains to identify the kernel of $C_E$.
	Semiholonomicity gives the relation
	\[
	\zeta_{x;x;z}=\zeta_{x;z;z},
	\]
	so the coordinates of a semiholonomic jet may be
	regarded as values on paths of length at most two,
	independently of the position of stationary steps.
	
	The condition $C_E\zeta=0$ gives the relations
	\[
	\zeta_{x;y;z}=\zeta_{x;z;z}
	\]
	when $\{x,y,z\}$ is a triangular face with distinct
	vertices, and
	\[
	\zeta_{x;y;x}=\zeta_{x;x;x}
	\]
	when $\{x,y\}$ is an edge.
	These are precisely the elementary path relations
	of Definition~\ref{jet:path-definition} at order two.
	
	Consequently, a semiholonomic jet belongs to
	$\ker C_E$ if and only if its values are constant
	on the equivalence classes in $N_2(K)$.
	By~\eqref{jet:structure}, these are exactly the
	elements in the image of $\bar\delta_{1,1}$.
	Hence
	\[
	\ker C_E=\im\bar\delta_{1,1},
	\]
	which proves exactness at $\overline\J^2E$.
	
	To construct a right inverse of $C_E$, let
	$\eta\in\Omega^2\otimes_A E$ and set
	\[
	\zeta_{x;y;z}=\begin{cases}
	-\eta_{xyz},& (x,y,z)\in S(K)_2,\quad x\ne y,\ y\ne z,\\
	0,&\text{otherwise},
	\end{cases}
	\]
	for the coordinates of an iterated first jet.
	Both coordinates in the semiholonomic condition
	\eqref{dif:semiholonomic} vanish, so $\zeta$ is
	semiholonomic. Formula~\eqref{dif:quadratic-coordinates}
	gives $C_E\zeta=\eta$, including the case $z=x$.
	The assignment $\eta\mapsto\zeta$ is $A$-linear
	and natural in $E$, since it acts coordinatewise.
\end{proof}

Thus second-order semiholonomic jets are obtained as
the equalizer of two natural projections, and the
holonomic jets form the kernel of the split surjection
$C_E$ on this equalizer.
% BEGIN ADDITION: two-step-figure
Figure~\ref{fig:two-step-holonomicity} shows the two kinds of
coordinate equality on a filled triangle.
\begin{figure}[htbp]
\centering
\definecolor{jetblue}{RGB}{35,87,137}
\definecolor{jetrust}{RGB}{166,83,43}
\definecolor{jetgray}{RGB}{90,96,103}
\begin{tikzpicture}[x=1cm,y=1cm,>=Latex,
  every node/.style={font=\small},
  vertex/.style={circle,fill=black,inner sep=1.5pt},
  edge step/.style={jetblue,thick,->},
  stationary/.style={jetgray,dashed,thick,->}]
  % Columns denote positions in an iterated first jet.
  \node[jetgray] at (0,0.72) {position $0$};
  \node[jetgray] at (1.8,0.72) {position $1$};
  \node[jetgray] at (3.6,0.72) {position $2$};
  \draw[stationary] (0,0)--node[above] {stationary} (1.8,0);
  \draw[edge step] (1.8,0)--(3.6,0);
  \node[vertex,label=below:$x$] at (0,0) {};
  \node[vertex,label=below:$x$] at (1.8,0) {};
  \node[vertex,label=below:$z$] at (3.6,0) {};
  \node[anchor=west] at (4.35,0) {$\zeta_{x;x;z}$};
  \draw[jetrust,thick,->] (0,-1.25)--(1.8,-1.25);
  \draw[jetrust,thick,->] (1.8,-1.25)--(3.6,-1.25);
  \node[vertex,label=below:$x$] at (0,-1.25) {};
  \node[vertex,label=below:$y$] at (1.8,-1.25) {};
  \node[vertex,label=below:$z$] at (3.6,-1.25) {};
  \node[anchor=west] at (4.35,-1.25) {$\zeta_{x;y;z}$};
  \draw[edge step] (0,-2.5)--(1.8,-2.5);
  \draw[stationary] (1.8,-2.5)--node[above] {stationary} (3.6,-2.5);
  \node[vertex,label=below:$x$] at (0,-2.5) {};
  \node[vertex,label=below:$z$] at (1.8,-2.5) {};
  \node[vertex,label=below:$z$] at (3.6,-2.5) {};
  \node[anchor=west] at (4.35,-2.5) {$\zeta_{x;z;z}$};
\end{tikzpicture}
\par\smallskip
{\small
\begin{tabular}{@{}ll@{}}
Semiholonomicity:
  &$\zeta_{x;x;z}=\zeta_{x;z;z}$.\\[3pt]
Holonomicity on the triangle:
  &$\zeta_{x;x;z}=\zeta_{x;y;z}=\zeta_{x;z;z}$.
\end{tabular}}
\caption{Three coordinates of an iterated first jet, for distinct
vertices $x,y,z$ spanning a filled triangle. Semiholonomicity removes
dependence on the position of a stationary step. The triangle
condition then identifies the two-edge path with the direct edge.
The columns show positions in a jet coordinate, not distinct vertices
of a geometric simplex. In particular, the padded coordinates shown
here are not normalized form components.}
\label{fig:two-step-holonomicity}
\end{figure}
% END ADDITION: two-step-figure

\subsection{Holonomic jets of all orders and comparison with noncommutative jets}

For $r\geq1$, iterating the structural morphisms
$\delta$ gives a canonical embedding
\[
\iota_r:\J^rE\hookrightarrow(\J^1)^rE.
\]
The coordinates of $(\J^1)^rE$ are indexed by
sequences of $r$ steps, each of which is either
an edge or a stationary step.

For $1\leq i\leq r$, applying the counit to the
$i$th factor defines a morphism of left $A$-modules
\[
\epsilon_i=(\J^1)^{i-1}
\epsilon_{(\J^1)^{r-i}E}:
(\J^1)^rE\longrightarrow(\J^1)^{r-1}E.
\]
In coordinates, this morphism selects the sequences
with a stationary step at position $i$ and deletes
that step.

For $r\geq2$, the module of semiholonomic jets
of order $r$ is defined as the simultaneous
equalizer of the maps $\epsilon_i$.
The coordinates of a semiholonomic jet depend only
on the path obtained by deleting stationary steps,
and not on the positions of those steps.

To see this, fix a path $(x_0,\ldots,x_\ell)$
of length $\ell\leq r$. A padding of this path
to $r$ steps is specified by nonnegative integers
$(n_0,\ldots,n_\ell)$ satisfying
\[
\sum_{j=0}^{\ell}n_j=r-\ell,
\]
where $n_j$ is the number of stationary steps
inserted at the vertex $x_j$.
The equality of adjacent counit maps identifies
the values on sequences differing by the replacement
\[
(x,x,y)\longleftrightarrow(x,y,y),
\]
with all other steps fixed.
This allows one stationary step to be moved
between consecutive vertices of the path.
Moving all stationary steps to the initial vertex
and then distributing them among the prescribed
positions connects any two paddings of the same
path. This proves independence of the padding.

The holonomic submodule is obtained by imposing
the second-order conditions
\eqref{dif:quadratic-coordinates} on every pair
of adjacent steps, with all other steps fixed.

Let $\J^r_{\mathrm{FMW}}$ denote the holonomic
jet functors of Flood, Mantegazza and Winther
\cite{FMW} associated with the differential
calculus defined by~\eqref{dif:derivative}
and~\eqref{dif:aw}.

\begin{theorem}\label{dif:fmw}
	For every $r\geq0$, there is a natural isomorphism
	\[
	\J^r_{\mathrm{FMW}}E\simeq\J^rE.
	\]
	These isomorphisms are compatible with prolongations,
	order projections, and the embeddings into the
	iterated first jet functors $(\J^1)^r$.
	Under these embeddings, the structural morphisms
	$\delta_{r,s}$ correspond to grouping the first
	jet factors into two blocks of lengths $r$ and $s$.
	
	For $r\geq2$, the image of
	\[
	\iota_r:\J^rE\hookrightarrow(\J^1)^rE
	\]
	consists precisely of the elements satisfying
	conditions~\eqref{dif:semiholonomic}
	and~\eqref{dif:quadratic-coordinates}
	on every pair of adjacent steps.
	
	The comparison uses only the differential calculus
	in degrees zero, one and two, including the
	bimodule structures, differentials and products
	in these degrees.
\end{theorem}

\begin{proof}
	For $r=0$, both functors are the identity.
	
	For $r=1$, consider the natural $A$-linear map
	\[
	q_E:A\otimes_\kk E\longrightarrow\J^1E,
	\qquad
	a\otimes m\longmapsto(a_xm_y)_{x;y},
	\]
	where $A$ acts on the first tensor factor.
	
	By~\eqref{dif:first-coordinates}, for
	$u=\sum_i a_i\otimes m_i$ we have
	\[
	\epsilon_E(q_E(u))=\sum_i a_im_i,
	\qquad
	S_E^1(q_E(u))=\sum_i da_i\otimes m_i.
	\]
	Since $\epsilon_E$ and $S_E^1$ have trivial common
	kernel, it follows that
	\[
	\ker q_E=
	\left\{
	\sum_i a_i\otimes m_i\ \middle|\
	\sum_i a_im_i=0,\quad
	\sum_i da_i\otimes m_i=0
	\right\}.
	\]
	This is precisely the submodule $N_d(E)$ defining
	the first jet module of Flood, Mantegazza and Winther
	\cite[(2.19), (2.22)]{FMW}.
	
	The map $q_E$ is surjective: taking $a=e_x$ and
	$m$ supported at $y$, we obtain an arbitrary value
	in the coordinate $(x;y)$ and zero in all other
	coordinates. Since the set of coordinates is finite,
	such elements generate $\J^1E$.
	
	Consequently, $q_E$ induces a natural isomorphism
	\[
	\J^1_{\mathrm{FMW}}E
	\simeq (A\otimes_\kk E)/N_d(E)
	\xrightarrow{\;\sim\;}\J^1E.
	\]
	Under this isomorphism, the FMW prolongation
	$m\mapsto[1\otimes m]$ corresponds to $j^1$,
	and the projection $[a\otimes m]\mapsto am$
	corresponds to $\epsilon_E$.
	
	Moreover,
	\[
	q_E(1\otimes am-a\otimes m)
	=i_E(da\otimes m),
	\]
	so the inclusion of $\Omega^1\otimes_A E$ also
	agrees with that in~\eqref{dif:sequence}.

At order two, the FMW holonomic jet module is
defined as the kernel of an operator with values in
\[
T(E)=(\Omega^1\ltimes\Omega^2)\otimes_A E
\]
\cite[Definition~7.7]{FMW}.
Here $\Omega^1\ltimes\Omega^2$ is the twisted
$A$-bimodule with componentwise right action
and left action
\[
a\star(\alpha,\beta)
=(a\alpha,da\wedge\alpha+a\beta)
\]
\cite[Lemma~7.4, (7.11)]{FMW}.
Consequently, as a $\kk$-vector space,
\[
T(E)\simeq
(\Omega^1\otimes_A E)\oplus(\Omega^2\otimes_A E),
\]
with the left $A$-action induced by the formula
above. No right $A$-module structure on $E$
is required.

Under the first-order identification established
above, the first component of the FMW operator is
the map
\[
B_E:\J^1\J^1E\longrightarrow\Omega^1\otimes_A E,
\qquad
i_EB_E=\J^1\epsilon_E-\epsilon_{\J^1E}
\]
\cite[(5.47)]{FMW}.
The difference on the right takes values in
$\ker\epsilon_E$, so $B_E$ is well defined.

The second component is $-\widetilde C_E$.
Indeed, the identification $\rho_{d,E}=-S_E^1$
gives
\[
\begin{aligned}
	W^{\mathrm{II}}_{d,E}(\alpha\otimes\xi)
	&=d\alpha\otimes\epsilon_E(\xi)
	+\alpha\wedge\rho_{d,E}(\xi)\\
	&=S_E^{1,1}(\alpha\otimes\xi).
\end{aligned}
\]
Hence the second component is
\[
W^{\mathrm{II}}_{d,E}\rho_{d,\J^1E}
=-S_E^{1,1}S^1_{\J^1E}
=-\widetilde C_E,
\]
by~\eqref{dif:quadratic-operator} and
\cite[(7.12), Proposition~7.6]{FMW}.

We therefore write the full operator as
\[
\mathcal D_E=(B_E,-\widetilde C_E):
\J^1\J^1E\longrightarrow T(E).
\]
Its $A$-linearity can also be seen directly
in our coordinates. We have
\[
(B_E\zeta)_{xy}
=\zeta_{x;y;y}-\zeta_{x;x;y},
\]
and consequently
\[
\begin{aligned}
	B_E(a\zeta)&=aB_E(\zeta),\\
	\widetilde C_E(a\zeta)
	&=a\widetilde C_E(\zeta)-da\wedge B_E(\zeta).
\end{aligned}
\]
Indeed, the coordinate expression for
$\widetilde C_E$ obtained in the proof of
Proposition~\ref{dif:quadratic} gives
\[
\begin{aligned}
	&\bigl(\widetilde C_E(a\zeta)
	-a\widetilde C_E(\zeta)\bigr)_{xyz}\\
	&\qquad=(a_y-a_x)
	(\zeta_{y;y;z}-\zeta_{y;z;z})\\
	&\qquad=-(da\wedge B_E(\zeta))_{xyz}.
\end{aligned}
\]
Thus, with the twisted action on $T(E)$,
\[
\begin{aligned}
	\mathcal D_E(a\zeta)
	&=\bigl(aB_E(\zeta),
	da\wedge B_E(\zeta)
	-a\widetilde C_E(\zeta)\bigr)\\
	&=a\star\mathcal D_E(\zeta).
\end{aligned}
\]
Naturality of $\mathcal D_E$ follows from that of
the projections, inclusions and Spencer operators.

The condition $B_E(\zeta)=0$ is precisely
semiholonomicity. On the equalizer
$\overline\J^2E$, the second condition
$\widetilde C_E(\zeta)=0$ becomes $C_E(\zeta)=0$.
Proposition~\ref{dif:quadratic} therefore gives
\[
\J^2_{\mathrm{FMW}}E
\simeq\ker\mathcal D_E
=\im\delta_{1,1}
\simeq\J^2E,
\]
which proves the comparison at order two.

For higher orders, we use the recursive construction
of holonomic jets in~\cite[Definition~8.1]{FMW}.
Since $A=\kk^V$ is semisimple, every right $A$-module
is flat. In particular, $\Omega^1$ and $\Omega^2$
are flat as right $A$-modules, and both functors
\[
\J^1=B\otimes_A-,
\qquad
T=(\Omega^1\ltimes\Omega^2)\otimes_A-
\]
are exact.

Thus the hypotheses of~\cite[Lemma~8.5]{FMW}
are satisfied. Under the first-order identification
established above, the FMW holonomic jet module
of order $r$ is canonically identified with
the submodule
\[
\bigcap_{i=1}^{r-1}
\ker\Bigl(
(\J^1)^{i-1}
\mathcal D_{(\J^1)^{r-i-1}E}
\Bigr)
\subseteq(\J^1)^rE.
\]
All these kernels are taken in the category of
left $A$-modules, with the twisted action on $T$
ensuring the $A$-linearity of the defining maps.

In our coordinates, the $i$th kernel imposes
the second-order conditions on the steps at
positions $i$ and $i+1$, with the preceding and
following steps fixed.
By the second-order comparison above, these are
precisely the semiholonomicity condition
\eqref{dif:semiholonomic} and the vanishing
condition~\eqref{dif:quadratic-coordinates}
on that pair of steps.

Consequently, $\J^r_{\mathrm{FMW}}E$ is identified
with the submodule of $(\J^1)^rE$ satisfying
these conditions on every pair of adjacent steps.

It remains to show that the adjacent conditions
describe precisely the equivalence of paths with
length bound $r$.

Given a path of length $\ell\leq r$, pad it to
$r$ steps by inserting $r-\ell$ stationary steps.
By semiholonomicity, the value assigned to this
sequence is independent of the positions of
the stationary steps.

In the padded sequences, the second-order
conditions identify
\[
(x,y,z)\longleftrightarrow(x,z,z)
\]
whenever $x,y,z$ are distinct vertices of a
triangular face, and
\[
(x,y,x)\longleftrightarrow(x,x,x)
\]
whenever $\{x,y\}$ is an edge.
All other steps remain unchanged.

To perform a contraction, we may first move
the stationary steps so that the two edges
to be contracted are adjacent.
Conversely, expanding an edge across a triangle
requires one stationary step at its final vertex,
whereas inserting a backtrack requires two
stationary steps at the vertex of insertion.
Semiholonomicity allows these steps to be moved
to the required positions.

For a path of length $\ell$, the number of
available stationary steps is $r-\ell$.
Thus an expansion increasing the length by
$k\in\{1,2\}$ can be performed precisely when
\[
\ell+k\leq r.
\]
It follows that every sequence of elementary
moves~\eqref{jet:path-relations} whose intermediate
paths have length at most $r$ can be realized
by the adjacent relations on padded sequences.

Conversely, after deleting stationary steps,
each adjacent relation either leaves the path
unchanged or becomes one of the elementary
moves~\eqref{jet:path-relations}.
Since every padded sequence has $r$ steps,
all resulting paths have length at most $r$.

Consequently, two padded sequences are related
by the adjacent relations if and only if their
underlying paths represent the same class in
$N_r(K)$.
The elements satisfying all adjacent conditions
are therefore precisely the families of values
on $N_r(K)$, embedded into $(\J^1)^rE$ by $\iota_r$.

Under the identifications established above,
the prolongations in both constructions assign
to each path the value of the section at its
final vertex.

The projections to lower orders also agree:
in both constructions, they are obtained by
restricting the coordinates to paths of the
corresponding length bound, padded with stationary
steps.

Grouping the $r+s$ first jet factors into two
blocks of lengths $r$ and $s$ gives the structural
morphism $\delta_{r,s}$. Indeed, for composable
paths $p$ and $q$ of lengths at most $r$ and $s$,
respectively, the corresponding coordinate is
\[
(\delta_{r,s}\xi)_x([p]_r)([q]_s)
=\xi_x([pq]_{r+s}),
\]
in agreement with~\eqref{jet:structure}.

Finally, a coefficient morphism $f:E\to F$ acts
on each coordinate through its component at the
final vertex of the corresponding path.
It therefore commutes with the identifications
and all the structural maps.

This proves naturality and all the stated
compatibilities.
\end{proof}

The choice of differential calculus is essential:
the adjacency graph alone does not determine
the holonomic jet functors. Adding a triangular
face whose edges are already present leaves
$A$ and $\Omega^1$ unchanged but changes $\Omega^2$
and introduces new relations on jets of order
two and higher.

Denote the natural isomorphisms of
Theorem~\ref{dif:fmw} by
$\phi_r:\J^r_{\mathrm{FMW}}\xrightarrow{\sim}\J^r$,
with components $\phi_{r,E}$.
For $0\leq m\leq r$, compatibility with
prolongations and order projections is expressed
by the following commutative diagram in the
category of $\kk$-vector spaces:
\[
\begin{tikzcd}[column sep=large]
	E\arrow[r,"j^r_{\mathrm{FMW}}"]\arrow[d,equal]
	&\J^r_{\mathrm{FMW}}E
	\arrow[r,"\pi^{r,m}_{\mathrm{FMW}}"]
	\arrow[d,"\phi_{r,E}"',"\sim"]
	&\J^m_{\mathrm{FMW}}E
	\arrow[d,"\phi_{m,E}","\sim"']\\
	E\arrow[r,"j^r"']
	&\J^rE\arrow[r,"\pi^{r,m}"']
	&\J^mE.
\end{tikzcd}
\]

Write $\delta^{\mathrm{FMW}}_{r,s,E}$ for the
canonical morphism $l^{r,s}_{d,E}$ constructed
in~\cite[Lemma~8.17, (8.29)--(8.30)]{FMW}.
Under the first-order identification, this
morphism is obtained by factoring the full embedding
\[
\J^{r+s}_{\mathrm{FMW}}E
\hookrightarrow(\J^1)^{r+s}E
\]
through $\J^r_{\mathrm{FMW}}\J^s_{\mathrm{FMW}}E$,
by grouping the steps into two blocks.
Such a factorization exists because the adjacent
conditions within each block are among those
satisfied by the full sequence.

For $r=0$, this map is the identity, and for $r=1$
it is the recursive embedding.
For $r>1$, grouping the coordinates satisfies
the defining square~(8.29) of~\cite{FMW}:
both composites separate the first step from
the remaining blocks of lengths $r-1$ and $s$.
Since the recursive embedding is a monomorphism,
this square determines the map uniquely.

Define the natural isomorphism
\[
\Phi_{r,s,E}
=\J^r(\phi_{s,E})
\circ\phi_{r,\J^s_{\mathrm{FMW}}E}.
\]
Compatibility of the structural morphisms is
expressed by the following commutative square
in the category of left $A$-modules:
\[
\begin{tikzcd}[column sep=huge]
	\J^{r+s}_{\mathrm{FMW}}E
	\arrow[r,"\delta^{\mathrm{FMW}}_{r,s,E}"]
	\arrow[d,"\phi_{r+s,E}"',"\sim"]
	&\J^r_{\mathrm{FMW}}\J^s_{\mathrm{FMW}}E
	\arrow[d,"\Phi_{r,s,E}","\sim"']\\
	\J^{r+s}E\arrow[r,"\delta_{r,s,E}"']
	&\J^r\J^sE.
\end{tikzcd}
\]
Indeed, both composites assign to a pair of
composable paths the value on their concatenation.

Thus Theorem~\ref{dif:fmw} realizes the adjacent conditions
of~\cite[Lemma~8.5]{FMW} by bounded path classes, compatibly
with the full system of jet functors.

A related construction of higher noncommutative jets
was developed by Majid and Sim\~ao
\cite[Theorems~4.8 and~5.9; \S6]{MajidSimao2023}.
Their construction uses symmetric tensors and
bimodule connections satisfying additional
compatibility conditions.
The underlying direct sum descriptions of the jet
modules give rise to surjective order projections.
By contrast, the holonomic jet functors considered
in Theorem~\ref{dif:fmw} are determined by a fixed
differential calculus, without a choice of connection,
and their order projections need not be surjective,
as shown in Proposition~\ref{jet:projections}.

Throughout this section, holonomicity refers to
the conditions on the coordinates of an iterated
first jet in $(\J^1)^rE$.
For a jet field $\xi\in\Gamma\J^rE$, the existence
of a global section $s$ such that $\xi=j^rs$
is a further condition, whose differential
characterization will be given in the next section.
As explained in Section~\ref{jet:section}, this
condition must also be distinguished from pointwise
realizability and compatible extension to all orders.

\section{The Spencer complex: cohomology and symbols}
\label{sp:section}
% BEGIN ADDITION: purpose-of-spencer-complex
We now ask when a field of holonomic jets is the prolongation
of a single section. This requires compatibility between the
values at different vertices. The bar construction below lets
us express this compatibility and study the higher cohomology
of the resulting Spencer complex.
% END ADDITION: purpose-of-spencer-complex

In the definition of $N_r$, the length bound $r$
applies not only to the initial and final paths
but also to every intermediate path in a sequence
of elementary moves.

To construct the Spencer complex, we first introduce
a bar construction in which paths are divided into
blocks by marked cuts. Elementary path relations
are applied within individual blocks, while a single
bound $r$ is imposed on their total length at every
intermediate stage.
The Spencer complex is then obtained by restricting
cochains to a suitable simplicial subset of this
bar construction.

Throughout this section, we work with complexes
of $\kk$-vector spaces of sections.
Their terms also carry left $A$-module structures,
but their differentials need not be $A$-linear.
We shall show that the differentials of the symbol
complex are $A$-linear.

\subsection{The bar construction for paths of bounded length}

\begin{definition}\label{sp:bar-definition}
	For $z\in V$ and nonnegative integers $r,p$,
	consider tuples of composable edge paths
	\[
	(a_1,\ldots,a_p;q),\qquad
	a_i:x_{i-1}\to x_i,\quad q:x_p\to z,
	\]
	satisfying the total length bound
	\[
	|a_1|+\cdots+|a_p|+|q|\leq r.
	\]
	We call $a_1,\ldots,a_p$ the \emph{initial blocks}
	and $q$ the \emph{terminal block}.
	Blocks of length zero are allowed and represent
	identity paths at their respective vertices.
	
	Two such tuples are equivalent if one can be
	obtained from the other by a finite sequence of
	elementary path relations~\eqref{jet:path-relations},
	each applied within a single block, such that
	the total length of every intermediate tuple
	does not exceed $r$.
	In particular, the endpoints of every block
	remain fixed, and no elementary relation may
	cross a marked cut.
	
	Let $\mathbb B_r(z)_p$ denote the set of the
	resulting equivalence classes.
	For the augmentation, set
	$\mathbb B_r(z)_{-1}=\{*\}$.
\end{definition}

In degree zero, there is only the terminal block,
so that
\[
\mathbb B_r(z)_0=\coprod_{x\in V}N_r(x,z).
\]
In higher degrees, we consider equivalence classes
of entire tuples, rather than products of independently
computed path classes: the possibility of lengthening
one block depends on the total length of the other
blocks.

As before, $ab$ denotes the concatenation of paths,
first $a$ and then $b$.
For $p\geq1$, the face maps
\[
d_i:\mathbb B_r(z)_p\longrightarrow
\mathbb B_r(z)_{p-1},
\qquad 0\leq i\leq p,
\]
are given on representatives by
\begin{align*}
	d_0(a_1,\ldots,a_p;q)
	&= (a_2,\ldots,a_p;q),\\
	d_i(a_1,\ldots,a_p;q)
	&= (a_1,\ldots,a_ia_{i+1},\ldots,a_p;q),
	&&0<i<p,\\
	d_p(a_1,\ldots,a_p;q)
	&= (a_1,\ldots,a_{p-1};a_pq).
\end{align*}
Thus the first face deletes the first initial block,
the inner faces concatenate two neighboring initial
blocks, and the last face concatenates the last
initial block with the terminal block.

In degree zero, the augmentation is the unique map
\[
\mathbb B_r(z)_0\longrightarrow\mathbb B_r(z)_{-1}.
\]
For $p\geq0$ and $0\leq i\leq p$, the degeneracy map
\[
s_i:\mathbb B_r(z)_p\longrightarrow
\mathbb B_r(z)_{p+1}
\]
is given by
\[
s_i(a_1,\ldots,a_p;q)
=(a_1,\ldots,a_i,1_{x_i},a_{i+1},\ldots,a_p;q),
\]
where $1_{x_i}$ is the identity path at $x_i$.
For $i=0$, it is inserted before the first block,
and for $i=p$, immediately before the terminal block.

\begin{lemma}\label{sp:bar-simplicial}
	The face and degeneracy maps defined above make
	$\mathbb B_r(z)$ an augmented simplicial set
	\[
	\mathbb B_r(z)\longrightarrow\{*\}.
	\]
	Its normalized chain complex over $\kk$ is
	concentrated in degrees $0,\ldots,r$.
	If $K$ is finite, each chain space is
	finite-dimensional.
\end{lemma}
\begin{proof}
	Deleting the first block does not increase the
	total length, whereas concatenating two blocks
	or inserting an identity path preserves it.
	
	Under a face map, an elementary path relation
	either disappears with the deleted block or
	remains a relation within a retained or merged
	block. Inserting an identity path leaves every
	relation unchanged.
	Since these operations preserve the total length
	bound at every intermediate stage, all face and
	degeneracy maps are well defined on equivalence
	classes.
	
	The simplicial identities hold on representatives
	by associativity of path concatenation and the
	identity path laws, and hence descend to the
	equivalence classes.
	
	If $p>r$, every representative must contain
	a block of length zero among its $p$ initial
	blocks. Removing this block gives a representative
	of a $(p-1)$-simplex whose image under the
	corresponding degeneracy map is the original
	$p$-simplex.
	Thus every simplex of degree $p>r$ is degenerate,
	and the normalized chain spaces vanish in these
	degrees.
	
	If $K$ is finite, there are only finitely many
	tuples of paths of bounded total length for each
	fixed $p$, even before taking the quotient.
	Consequently, each normalized chain space is
	finite-dimensional.
\end{proof}

As in Section~\ref{dif:section}, for a simplicial
set $T$ we denote by $C_p^{\rm n}(T;\kk)$ its
normalized chain space in degree $p$.
Degenerate simplices represent zero, and the
boundary is given by
$\partial=\sum_i(-1)^id_i$.

Define the bar cochain spaces with coefficients
in $E$ by
\begin{equation}\label{sp:bar-cochains}
	\mathcal B_r^p(E)=
	\prod_{z\in V}
	\Hom_\kk(C_p^{\rm n}(\mathbb B_r(z);\kk),E_z),
	\qquad
	\mathcal B_r^{-1}(E)=\Gamma E,
\end{equation}
where $p\geq0$ in the first expression.

The coboundary
\[
b_r^p:\mathcal B_r^p(E)\longrightarrow
\mathcal B_r^{p+1}(E)
\]
is induced by the normalized chain boundary:
\[
(b_r^p\omega)_z(c)=\omega_z(\partial c),
\qquad
c\in C_{p+1}^{\rm n}(\mathbb B_r(z);\kk).
\]

For a simplex $c$ represented by a tuple starting
at $x_0$, the formula
\[
(a\omega)_z(c)=a_{x_0}\omega_z(c),
\qquad a\in A,
\]
defines a left $A$-module structure on each
cochain space in nonnegative degree.

Since
$\mathbb B_r(z)_0=\coprod_{x\in V}N_r(x,z)$,
there is a canonical identification
\[
\mathcal B_r^0(E)\simeq\Gamma\J^rE.
\]
The coaugmentation
$b_r^{-1}:\Gamma E\to\mathcal B_r^0(E)$
assigns to each path class ending at $z$ the
value $s_z$ of a section $s$.
Under the above identification, we therefore have
$b_r^{-1}=j^r$.

Unless the augmentation is explicitly included,
$\mathcal B_r^\bullet(E)$ denotes the cochain
complex in nonnegative degrees. The term
$\Gamma E$ in degree $-1$ belongs to the augmented
complex.

Thus $N_r$ is the set of path classes,
$\mathbb B_r(z)$ is the simplicial set of classes
of tuples ending at $z$, and
$\mathcal B_r^\bullet(E)$ is the associated
cochain complex with coefficients in $E$.

\begin{theorem}[Bar resolution]\label{sp:bar-resolution}
	For every finite simplicial complex $K$, every
	field $\kk$, every coefficient family $E$ and
	every $r\geq0$, the sequence
	\begin{equation}\label{sp:bar-exact}
		\begin{aligned}
			0\longrightarrow\Gamma E
			&\xrightarrow{j^r}\mathcal B_r^0(E)
			\xrightarrow{b_r^0}\mathcal B_r^1(E)\\
			&\longrightarrow\cdots
			\longrightarrow\mathcal B_r^r(E)
			\longrightarrow0
		\end{aligned}
	\end{equation}
	is exact in the category of $\kk$-vector spaces.
	Moreover, the augmented complex admits a
	contracting homotopy natural in $E$.
\end{theorem}
\begin{proof}
	For $p\geq0$, define a cone map
	\[
	c_p:\mathbb B_r(z)_p\longrightarrow
	\mathbb B_r(z)_{p+1}
	\]
	by moving the terminal block into the list of
	initial blocks and replacing it by the identity
	path at $z$:
	\[
	c_p(a_1,\ldots,a_p;q)
	=(a_1,\ldots,a_p,q;1_z).
	\]
	In degree $-1$, set $c_{-1}(*)=(1_z)$.
	
	The total length is unchanged, and elementary
	relations within $q$ become relations within
	the new initial block. Hence the cone map is
	well defined on equivalence classes.
	It also preserves degenerate simplices, since
	every initial block of length zero remains
	an initial block.
	
	The face maps satisfy
	\[
	d_ic_p=c_{p-1}d_i\quad(0\leq i\leq p),
	\qquad d_{p+1}c_p=\id.
	\]
	For $p=0$, the first identity involves
	the augmentation.
	
	On the normalized chain complex, define
	\[
	h_p=(-1)^{p+1}c_p\quad(p\geq0),
	\qquad h_{-1}=c_{-1},
	\]
	using the linear extensions of the cone maps.
	The face identities give
	\[
	\partial_{p+1}h_p+h_{p-1}\partial_p
	=\id\qquad(p\geq0),
	\]
	since the terms involving the first $p+1$ faces
	cancel in pairs and the last face recovers
	the original simplex.
	In degree $-1$, we have
	$\partial_0h_{-1}=\id$.
	Thus $\partial h+h\partial=\id$ on the augmented
	normalized chain complex.
	Moreover, applying the cone map twice inserts
	an identity path among the initial blocks,
	so $h^2=0$ after normalization.
	
	Dualizing with coefficients in $E_z$ and taking
	the product over $z\in V$, we obtain maps
	\[
	H_r^p:\mathcal B_r^p(E)\longrightarrow
	\mathcal B_r^{p-1}(E),\qquad p\geq0,
	\]
	given by
	\begin{align*}
		(H_r^0\xi)_z&=\xi_z(1_z),\\
		(H_r^p\omega)_z(a_1,\ldots,a_{p-1};q)
		&=(-1)^p
		\omega_z(a_1,\ldots,a_{p-1},q;1_z),
		\qquad p\geq1.
	\end{align*}
	The chain homotopy identity yields
	\[
	b_rH_r+H_rb_r=\id
	\]
	on the augmented cochain complex.
	In degree zero, this reads
	\[
	\xi=j^rH_r^0\xi+H_r^1b_r^0\xi.
	\]
	
	In degree $r$, the cone map takes degenerate
	values. Indeed, in a nondegenerate $r$-simplex
	all $r$ initial blocks are nonempty.
	The total length bound forces each of them
	to consist of a single edge and the terminal
	block to be an identity path.
	The contracting homotopy therefore remains valid
	at the right-hand end of~\eqref{sp:bar-exact}.
	
	All operations commute with morphisms of coefficient
	families. Hence the contracting homotopy is natural
	in $E$, and the augmented bar complex is exact.
\end{proof}

The use of extra degeneracies to construct
contracting homotopies is standard; see
\cite[Definition~3.11, Proposition~3.12]{Dugger}.
In our construction, compatibility with the total
length bound is essential, since concatenation
does not in general define an everywhere-defined
composition on $N_r$.

Related constructions occur in magnitude homology.
Leinster and Shulman use an enriched bar
construction
\cite[Definition~5.7, Remark~5.11]{LeinsterShulman2021},
while Asao considers a filtration of the nerve
of an enriched category by the sum of the degrees
of its morphisms
\cite[Definitions~3.1, 4.2--4.5]{Asao2023}.

In our model, the length bound also applies to
every intermediate tuple occurring in a sequence
of elementary path relations within the blocks.
Increasing $r$ may therefore identify previously
distinct classes. The resulting system is not,
in general, a filtration by inclusions in a fixed
category.

In degree zero, the bar coboundary is given by
\[
(b_r^0\xi)(a;q)
=\xi_y([q]_r)-\xi_x([aq]_r),
\qquad a:x\to y.
\]
If $a=\gamma_1\cdots\gamma_\ell$, where each
$\gamma_i$ is a single edge, then
\[
(b_r^0\xi)(a;q)
=\sum_{i=1}^{\ell}
(b_r^0\xi)(\gamma_i;
\gamma_{i+1}\cdots\gamma_\ell q).
\]
Thus the difference associated with a long block
is a telescoping sum of differences associated
with individual edges.

% BEGIN ADDITION: purpose-of-simplicial-restriction
Thus single-edge initial blocks already detect degree-zero
compatibility. In higher degrees, requiring the initial vertices
to lie in a simplex will produce the form factor $\Omega^p$,
while the terminal path carries the remaining jet order $r-p$.
% END ADDITION: purpose-of-simplicial-restriction
\subsection{Simplicial restriction and the Spencer operator}

For each $z\in V$, let
$\mathbb T_r(z)_p\subseteq\mathbb B_r(z)_p$
consist of the equivalence classes admitting
a representative $(a_1,\ldots,a_p;q)$ in which
each initial block is an edge or an identity path,
and the vertices $x_0,\ldots,x_p$ lie in a single
simplex of $K$.

No further restriction is imposed on the terminal
block $q$ beyond the total length bound.

As we shall show in the following proposition,
these subsets form a simplicial subset
$\mathbb T_r(z)\subseteq\mathbb B_r(z)$.
We denote the corresponding normalized cochain
spaces by
\[
\Sp_r^p(E)=
\prod_{z\in V}
\Hom_\kk(C_p^{\rm n}(\mathbb T_r(z);\kk),E_z).
\]
As for the bar cochains, multiplication of a
cochain value by $a_{x_0}$ defines a left
$A$-module structure.

The following proposition identifies these
$A$-modules in terms of differential forms
and jet functors.

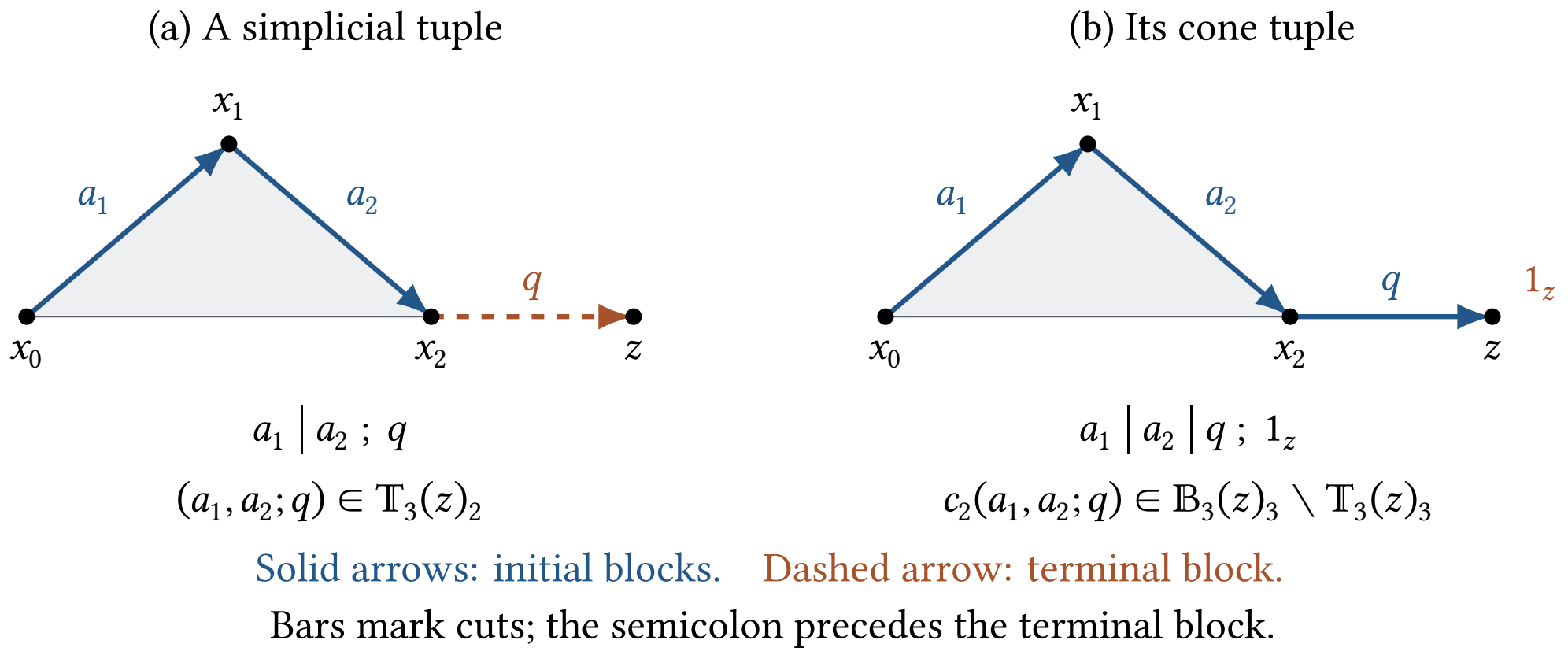
\begin{figure}[htbp]
\centering
\definecolor{jetblue}{RGB}{35,87,137}
\definecolor{jetrust}{RGB}{166,83,43}
\definecolor{jetgray}{RGB}{90,96,103}
\begin{minipage}[t]{7.1cm}
\centering
\small (a) A simplicial tuple\par\medskip
\begin{tikzpicture}[x=1cm,y=1cm,>=Latex,
  every node/.style={font=\small},
  initial/.style={jetblue,very thick,->},
  terminal/.style={jetrust,very thick,dashed,->},
  vertex/.style={circle,fill=black,inner sep=1.4pt}]
  \coordinate (a) at (0,0);
  \coordinate (b) at (1.7,1.45);
  \coordinate (c) at (3.4,0);
  \coordinate (z) at (5.1,0);
  \fill[jetgray!10] (a)--(b)--(c)--cycle;
  \draw[jetgray] (a)--(c);
  \draw[initial] (a)--node[above left] {$a_1$} (b);
  \draw[initial] (b)--node[above right] {$a_2$} (c);
  \draw[terminal] (c)--node[above] {$q$} (z);
  \node[vertex,label=below:$x_0$] at (a) {};
  \node[vertex,label=above:$x_1$] at (b) {};
  \node[vertex,label=below:$x_2$] at (c) {};
  \node[vertex,label=below:$z$] at (z) {};
  \node at (2.55,-0.95)
    {$a_1\ \big|\ a_2\ ;\ q$};
  \node at (2.55,-1.55)
    {$(a_1,a_2;q)\in\mathbb T_3(z)_2$};
\end{tikzpicture}
\end{minipage}\hspace{0.35cm}%
\begin{minipage}[t]{7.1cm}
\centering
\small (b) Its cone tuple\par\medskip
\begin{tikzpicture}[x=1cm,y=1cm,>=Latex,
  every node/.style={font=\small},
  initial/.style={jetblue,very thick,->},
  vertex/.style={circle,fill=black,inner sep=1.4pt}]
  \coordinate (a) at (0,0);
  \coordinate (b) at (1.7,1.45);
  \coordinate (c) at (3.4,0);
  \coordinate (z) at (5.1,0);
  \fill[jetgray!10] (a)--(b)--(c)--cycle;
  \draw[jetgray] (a)--(c);
  \draw[initial] (a)--node[above left] {$a_1$} (b);
  \draw[initial] (b)--node[above right] {$a_2$} (c);
  \draw[initial] (c)--node[above] {$q$} (z);
  \node[vertex,label=below:$x_0$] at (a) {};
  \node[vertex,label=above:$x_1$] at (b) {};
  \node[vertex,label=below:$x_2$] at (c) {};
  \node[vertex,label=below:$z$] at (z) {};
  \node[jetrust,anchor=west] at (5.23,0.28) {$1_z$};
  \node at (2.55,-0.95)
    {$a_1\ \big|\ a_2\ \big|\ q\ ;\ 1_z$};
  \node at (2.55,-1.55)
    {$c_2(a_1,a_2;q)\in
       \mathbb B_3(z)_3\setminus\mathbb T_3(z)_3$};
\end{tikzpicture}
\end{minipage}
\par\smallskip
{\small
\textcolor{jetblue}{Solid arrows: initial blocks.}\quad
\textcolor{jetrust}{Dashed arrow: terminal block.}\par
Bars mark cuts; the semicolon precedes the terminal block.}
\caption{A filled triangle with one additional edge, at total length
three. The two initial edges in (a) give the $\Omega^2$ factor,
while $q$ indexes the remaining $\J^1E$ factor. The map $c_2$ moves
$q$ into the initial blocks without changing the path or its length.
The four marked vertices in (b) have no common simplex, so the cone
tuple lies outside $\mathbb T_3(z)$. Here $1_z$ is a terminal identity
block and $h_2=-c_2$. Failure of this cone map to preserve the subset
does not itself imply nonzero Spencer cohomology.}
\label{fig:bar-restriction}
\end{figure}

\begin{proposition}\label{sp:geometric-realization}
	For every $z\in V$, the subsets $\mathbb T_r(z)_p$
	form a simplicial subset
	$\mathbb T_r(z)\subseteq\mathbb B_r(z)$.
	
	For $0\leq p\leq r$, its nondegenerate $p$-simplices
	are in canonical bijection with the data
	\[
	(x_0,\ldots,x_p)\in S(K)_p,\qquad
	x_i\ne x_{i+1}\quad(0\leq i<p),
	\]
	\[
	[q]_{r-p}\in N_{r-p}(x_p,z).
	\]
	The corresponding simplex is represented by
	$(a_1,\ldots,a_p;q)$, where
	$a_i=(x_{i-1},x_i)$ for $1\leq i\leq p$.
	
	Consequently, there are isomorphisms of left
	$A$-modules, natural in $E$,
	\begin{equation}\label{sp:geometric-terms}
		\begin{aligned}
			\Sp_r^p(E)&\simeq\Omega^p(K)\otimes_A\J^{r-p}E,
			&&0\leq p\leq r,\\
			\Sp_r^p(E)&=0,
			&&p>r.
		\end{aligned}
	\end{equation}
\end{proposition}
\begin{proof}
	We first verify that $\mathbb T_r(z)$ is a
	simplicial subset of $\mathbb B_r(z)$.
	Consider a representative satisfying the defining
	conditions of $\mathbb T_r(z)_p$.
	
	An inner face concatenates two neighboring
	initial blocks. If either block is an identity
	path, the concatenation is again an edge or
	an identity path. If both blocks are edges,
	their three vertices lie in a common simplex.
	When these vertices are distinct, the concatenated
	path contracts across the triangular face to
	a single edge; otherwise, the backtrack contracts
	to an identity path.
	
	The first face deletes the first initial block,
	the last face concatenates the last initial block
	with the terminal block, and the degeneracies
	insert identity paths.
	All these operations preserve the condition that
	the initial vertices lie in a single simplex.
	The concatenations and subsequent contractions
	do not increase the total length.
	Hence $\mathbb T_r(z)$ is closed under the face
	and degeneracy maps.
	
	A representative with $x_i=x_{i+1}$ contains
	an identity initial block and therefore represents
	a degenerate simplex of $\mathbb T_r(z)$.
	Conversely, if $x_i\ne x_{i+1}$ for every
	$0\leq i<p$, each initial block has distinct
	endpoints. Since elementary relations preserve
	the endpoints of every block, no representative
	of this class can contain an identity initial block.
	Such a simplex is therefore nondegenerate even
	in $\mathbb B_r(z)$.
	
	Now fix a nondegenerate initial vertex sequence
	$(x_0,\ldots,x_p)\in S(K)_p$.
	In every intermediate representative of the class,
	each of the $p$ initial blocks has length at least
	one. Their total length is therefore at least $p$,
	and the terminal block has length at most $r-p$
	throughout any sequence of elementary relations.
	
	It follows that if two tuples with the same
	initial edge blocks represent the same simplex
	of $\mathbb B_r(z)$, their terminal paths are
	equivalent in $N_{r-p}(x_p,z)$.
	Indeed, retaining only the transformations
	within the terminal block gives a sequence of
	path relations with length bound $r-p$.
	
	Conversely, any such sequence of transformations
	of the terminal path can be performed while
	keeping the $p$ initial edge blocks unchanged,
	without exceeding the total length bound $r$.
	Distinct initial vertex sequences cannot be
	identified, since all block endpoints are preserved.
	This proves the asserted canonical indexing.
	
	Finally, let $\omega_{\mathbf x}$ denote the
	characteristic cochain of a nondegenerate sequence
	$\mathbf x=(x_0,\ldots,x_p)\in S(K)_p$.
	The right $A$-action on this cochain is given by
	\[
	\omega_{\mathbf x}a=a_{x_p}\omega_{\mathbf x},
	\]
	while the left action is multiplication by $a_{x_0}$.
	Consequently,
	\[
	\Omega^p(K)\otimes_A\J^{r-p}E
	\simeq
	\bigoplus_{\mathbf x}
	(\J^{r-p}E)_{x_p},
	\]
	where the sum ranges over all nondegenerate
	sequences in $S(K)_p$.
	
	Since $K$ is finite, this direct sum agrees
	canonically with the corresponding finite product.
	By the coordinate description of the jet fibers
	and the indexing established above, this product
	is precisely $\Sp_r^p(E)$.
	The identification preserves the left $A$-action
	and is natural in $E$.
	
	For $p>r$, there are no nondegenerate simplices,
	so $\Sp_r^p(E)=0$.
	This proves~\eqref{sp:geometric-terms}.
\end{proof}
% BEGIN ADDITION: bar-restriction-figure
Figure~\ref{fig:bar-restriction} displays this decomposition
and the effect of the cone operation on the marked blocks.
% END ADDITION: bar-restriction-figure

The normalized cochain differential of
$\mathbb T_r(z)$ induces $\kk$-linear maps
\[
S_r^p:\Sp_r^p(E)\longrightarrow\Sp_r^{p+1}(E),
\]
which commute with restriction of cochains from
$\mathbb B_r(z)$.

For $r\geq1$, set $\ell_r=\delta_{1,r-1}$.
Using the first Spencer operator, define
\begin{equation}\label{dif:higher-spencer}
	S_r=S^1_{\J^{r-1}E}\circ\ell_r:
	\J^rE\longrightarrow\Omega^1\otimes_A\J^{r-1}E.
\end{equation}
Under the identification~\eqref{sp:geometric-terms},
this operator coincides with $S_r^0$.

More generally, on decomposable elements of
$\Omega^p\otimes_A\J^{r-p}E$, the differential
is given by
\begin{equation}\label{dif:spencer-complex}
	\begin{aligned}
		S_r^p(\alpha\otimes\xi)
		={}&d\alpha\otimes\pi^{r-p,r-p-1}\xi\\
		&+(-1)^p\alpha\wedge S_{r-p}\xi,
		\qquad 0\leq p<r,
	\end{aligned}
\end{equation}
and $S_r^r=0$.

Since $\ell_r$ is $A$-linear and
$\epsilon_{\J^{r-1}E}\ell_r=\pi^{r,r-1}$,
the first-order Leibniz rule
\eqref{dif:spencer-leibniz} gives
\[
S_r(a\xi)
=da\otimes\pi^{r,r-1}\xi+aS_r\xi.
\]
Together with the graded Leibniz rule for $d$,
this ensures that~\eqref{dif:spencer-complex}
is well defined on the tensor product over $A$.

The operator~\eqref{dif:spencer-complex} is a
discrete realization of the classical Spencer
operator
\cite[\S1.3, (1.3.1), Proposition~1.3.1]{Spencer1969}.
Under the comparison of Theorem~\ref{dif:fmw},
it coincides with the noncommutative Spencer
operator $\mathcal S_{d,E}^{r-p,p}$ of
\cite[Definition~3.1, Proposition~3.3]{Higher}.

Indeed, for $0\leq p<r$, the normalized
coboundary gives
\begin{align}\label{dif:spencer-coordinates}
	(S_r^p\omega)(x_0,\ldots,x_{p+1};q)
	={}&\sum_{i=0}^{p}(-1)^i
	\omega(x_0,\ldots,\widehat{x_i},\ldots,x_{p+1};q)
	\notag\\
	&+(-1)^{p+1}
	\omega(x_0,\ldots,x_p;(x_p,x_{p+1})q).
\end{align}
Terms with degenerate initial vertex sequences
are understood to be zero.

Here the terminal path $q$ has length at most
$r-p-1$. In the first sum, its class is taken
at order $r-p$ via the canonical map
\[
N_{r-p-1}\longrightarrow N_{r-p},
\]
which need not be injective.
In the last term, the edge $(x_p,x_{p+1})$
is prepended to $q$, giving a path of length
at most $r-p$.

For $p=0$, this coordinate expression agrees
with~\eqref{dif:higher-spencer} by the coordinate
formulas for $\ell_r$ and the first Spencer
operator.

For a decomposable element $\omega=\alpha\otimes\xi$,
put $n=r-p$. Under~\eqref{sp:geometric-terms},
we have
\[
\omega(x_0,\ldots,x_p;q)
=\alpha(x_0,\ldots,x_p)\xi_{x_p}([q]_n).
\]
The last summand in the expression for
$d\alpha\otimes\pi^{n,n-1}\xi$ is
\[
(-1)^{p+1}\alpha(x_0,\ldots,x_p)
\xi_{x_{p+1}}([q]_n).
\]
It cancels with the corresponding summand in
$(-1)^p\alpha\wedge S_n\xi$, leaving
\[
(-1)^{p+1}\alpha(x_0,\ldots,x_p)
\xi_{x_p}([(x_p,x_{p+1})q]_n).
\]
This is precisely the last term of
\eqref{dif:spencer-coordinates}, while the
remaining summands come from the first $p+1$
terms of $d\alpha$.

Since decomposable elements generate the tensor
product, this proves~\eqref{dif:spencer-complex}.

\begin{theorem}\label{dif:spencer}
	For every $r\geq0$, $\Sp_r^\bullet(E)$ with
	differential $S_r^\bullet$ is a cochain complex,
	natural in the coefficient family $E$.
	For $0\leq m\leq r$, reduction of order induces
	a morphism of complexes
	\[
	\Sp_r^\bullet(E)\longrightarrow\Sp_m^\bullet(E).
	\]
	
	For $r\geq1$, the sequence
	\begin{equation}\label{dif:initial-exactness}
		0\longrightarrow\Gamma E
		\xrightarrow{j^r}\Gamma\J^rE
		\xrightarrow{S_r}\Omega^1\otimes_A\J^{r-1}E
	\end{equation}
	is exact at $\Gamma E$ and $\Gamma\J^rE$.
	
	Consequently, a jet field $\xi\in\Gamma\J^rE$
	satisfies $S_r\xi=0$ if and only if there exists
	a unique section $s\in\Gamma E$ such that
	$\xi=j^rs$.
\end{theorem}
\begin{proof}
	Since $S_r^\bullet$ is the normalized cochain
	differential of $\mathbb T_r(z)$ with coefficients,
	we have $S_r^{p+1}S_r^p=0$.
	
	For a prolonged section $\xi=j^rs$, both terms
	in the coordinate expression for $S_r\xi$ at
	an edge $(x,y)$ and a terminal path $q$ are equal
	to $s_{t(q)}$. Hence $S_rj^r=0$.
	
	Conversely, suppose that $S_r\xi=0$.
	Then, for every edge $(x,y)$ and every path $q$
	starting at $y$ with $|q|\leq r-1$, we have
	\[
	\xi_y([q]_r)=\xi_x([(x,y)q]_r).
	\]
	Applying this identity successively removes the
	first edge of any path of length at most $r$.
	We thus obtain
	\[
	\xi_x([q]_r)=\xi_{t(q)}(1_{t(q)})
	\]
	for every path $q$ starting at $x$ with
	$|q|\leq r$.
	
	Define a section $s$ by $s_z=\xi_z(1_z)$.
	The preceding identity gives $\xi=j^rs$.
	Evaluation at identity paths recovers the original
	section from its prolongation, so $j^r$ is injective
	and the section $s$ is unique.
	
	Naturality in $E$ follows by applying a coefficient
	morphism $E_z\to F_z$ to each cochain value
	associated with a tuple ending at $z$.
	
	For $m\leq r$, increasing the allowed total length
	defines a simplicial map
	\[
	\mathbb T_m(z)\longrightarrow\mathbb T_r(z).
	\]
	Pullback of normalized cochains therefore induces
	a morphism of complexes
	\[
	\Sp_r^\bullet(E)\longrightarrow\Sp_m^\bullet(E),
	\]
	which, under~\eqref{sp:geometric-terms}, is precisely
	the morphism induced by reduction of jet order.
\end{proof}

This construction derives all Spencer differentials
from simplicial restriction, with their square-zero
property following directly from the simplicial
identities. The corresponding result for general
noncommutative jets is established
in~\cite[Theorem~3.16]{Higher}.

\subsection{The relative complex and exactness}
% BEGIN ADDITION: purpose-of-relative-complex
The cone map contracts the full bar complex, but it need not
preserve $\mathbb T_r(z)$, as in
Figure~\ref{fig:bar-restriction}. The relative complex describes
the positive-degree cohomology that can remain after restriction.
% END ADDITION: purpose-of-relative-complex

The inclusion of simplicial sets
$\mathbb T_r(z)\subseteq\mathbb B_r(z)$
defines the relative normalized chain complex
\[
C_\bullet^{\rm n}(\mathbb B_r(z),\mathbb T_r(z);\kk)
:=
\frac{C_\bullet^{\rm n}(\mathbb B_r(z);\kk)}
{C_\bullet^{\rm n}(\mathbb T_r(z);\kk)}.
\]
Define the relative cochain spaces by
\[
\mathcal N_r^p(E)=
\prod_{z\in V}\Hom_\kk
\bigl(C_p^{\rm n}(\mathbb B_r(z),\mathbb T_r(z);\kk),
E_z\bigr).
\]

Pullback along the quotient maps identifies
$\mathcal N_r^\bullet(E)$ with the subcomplex
of $\mathcal B_r^\bullet(E)$ consisting of
cochains vanishing on $\mathbb T_r(z)$ for every
$z\in V$.
These are precisely the bar cochains that vanish
on classes admitting a representative whose
initial blocks are edges or identity paths and
whose marked vertices $x_0,\ldots,x_p$ lie in
a single simplex of $K$.

We use the calligraphic notation
$\mathcal N_r^\bullet(E)$ to distinguish the
relative cochain complex from the path set $N_r$.

Since $\mathbb T_r(z)_0=\mathbb B_r(z)_0$,
the relative complex satisfies
$\mathcal N_r^0(E)=0$.

Let
\[
\rho_r:\mathcal B_r^\bullet(E)
\longrightarrow\Sp_r^\bullet(E)
\]
denote the restriction of cochains from
$\mathbb B_r(z)$ to $\mathbb T_r(z)$ for each
$z\in V$.

The long exact sequence in relative cohomology
and its connecting homomorphism are standard
\cite[\S3.1]{Hatcher}.
The identification~\eqref{sp:geometric-terms}
allows us to apply this sequence to the Spencer
complex and obtain a relative description of
its cohomology.

\begin{theorem}[Relative description of cohomology]
	\label{sp:relative}
	Restriction $\rho_r$ gives a short exact sequence
	of cochain complexes of $\kk$-vector spaces in
	nonnegative degrees, natural in $E$:
	\begin{equation}\label{sp:relative-sequence}
		0\longrightarrow\mathcal N_r^\bullet(E)
		\longrightarrow\mathcal B_r^\bullet(E)
		\xrightarrow{\rho_r}\Sp_r^\bullet(E)
		\longrightarrow0.
	\end{equation}
	For every $p\geq1$, the connecting homomorphism
	in cohomology gives a canonical isomorphism
	\begin{equation}\label{sp:relative-cohomology}
		H^p(\Sp_r(E))
		\xrightarrow{\;\sim\;}
		H^{p+1}(\mathcal N_r(E)).
	\end{equation}
	Moreover, prolongation $j^r$ induces a canonical
	isomorphism
	\[
	H^0(\Sp_r(E))\simeq\Gamma E,
	\]
	and
	\[
	H^0(\mathcal N_r(E))
	=H^1(\mathcal N_r(E))=0.
	\]
\end{theorem}
\begin{proof}
	The inclusion $\mathbb T_r(z)\subseteq\mathbb B_r(z)$
	preserves nondegenerate simplices. Extending cochains
	by zero on the remaining nondegenerate simplices
	of $\mathbb B_r(z)$ shows that $\rho_r$ is
	surjective in each degree.
	Its kernel is $\mathcal N_r^\bullet(E)$ by definition.
	Although extension by zero need not commute with
	the coboundaries, restriction does.
	This proves~\eqref{sp:relative-sequence},
	and naturality in $E$ follows from the construction.
	
	By Theorem~\ref{sp:bar-resolution},
	$H^p(\mathcal B_r(E))=0$ for $p>0$.
	Under the identifications of the degree-zero
	cohomology groups with $\Gamma E$,
	the map
	\[
	H^0(\mathcal B_r(E))\longrightarrow H^0(\Sp_r(E))
	\]
	induced by $\rho_r$ is the identity.
	The long exact cohomology sequence therefore gives
	all the stated isomorphisms and vanishing groups.
	
	More explicitly, let $p\geq1$ and let
	$\omega\in\Sp_r^p(E)$ satisfy $S_r\omega=0$.
	Choose an extension
	$\widetilde\omega\in\mathcal B_r^p(E)$.
	Then
	$b_r\widetilde\omega\in\mathcal N_r^{p+1}(E)$,
	and the connecting homomorphism sends
	\[
	[\omega]\longmapsto[b_r\widetilde\omega].
	\]
	Changing the extension changes
	$b_r\widetilde\omega$ by a coboundary in
	$\mathcal N_r^\bullet(E)$.
	
	The inverse is induced by the contracting
	homotopy $H_r$ of the bar complex.
	For a relative cocycle
	$\eta\in\mathcal N_r^{p+1}(E)$, set
	\[
	[\eta]\longmapsto[\rho_rH_r\eta].
	\]
	Since $b_r\eta=0$, the homotopy identity gives
	$b_rH_r\eta=\eta$. Hence
	\[
	S_r\rho_rH_r\eta=\rho_r\eta=0.
	\]
	Taking $H_r\eta$ as an extension of $\rho_rH_r\eta$,
	we see that the connecting homomorphism sends
	$[\rho_rH_r\eta]$ to $[\eta]$.
	
	Conversely, for an extension $\widetilde\omega$
	of a Spencer cocycle $\omega$, we have
	\[
	\rho_rH_rb_r\widetilde\omega
	=\omega-S_r\rho_rH_r\widetilde\omega.
	\]
	Thus $[\rho_rH_rb_r\widetilde\omega]=[\omega]$.
	
	Finally, if $\eta$ is replaced by $\eta+b_r\nu$
	with $\nu\in\mathcal N_r^p(E)$, then
	\[
	\rho_rH_rb_r\nu=-S_r\rho_rH_r\nu,
	\]
	since $\rho_r\nu=0$.
	The inverse map is therefore well defined
	on cohomology classes.
\end{proof}

Exactness of the Spencer complex in positive
degrees is therefore equivalent to the vanishing
of relative cohomology in degrees at least two.
In particular,
\[
H^r(\Sp_r(E))=0,\qquad r\geq1,
\]
since $\mathcal N_r^{r+1}(E)=0$.

The cone maps used to contract the bar complex
need not preserve $\mathbb T_r(z)$.
Indeed, when the terminal path $q$ becomes
an initial block, it may not be reducible to
an edge or an identity path by the allowed
transformations. Moreover, the terminal vertex
$z$ need not lie in a common simplex with the
initial vertices.

For a Spencer cocycle $\omega\in\Sp_r^p(E)$,
$p\geq1$, and a bar extension $\widetilde\omega$,
the relative class
\[
[b_r\widetilde\omega]\in H^{p+1}(\mathcal N_r(E))
\]
vanishes if and only if $\omega$ admits a closed
bar extension.
Indeed, if $b_r\widetilde\omega=b_r\nu$ for some
$\nu\in\mathcal N_r^p(E)$, then
$\widetilde\omega-\nu$ is such an extension.
Conversely, any closed bar extension differs
from $\widetilde\omega$ by a relative cochain,
so the relative class vanishes.

This is an obstruction to exactness of the
Spencer complex, distinct from the obstruction
to lifting an individual jet through a
jet projection.

For $0\leq m\leq r$, increasing the allowed
total length defines a simplicial map
\[
\mathbb B_m(z)\longrightarrow\mathbb B_r(z)
\]
which sends $\mathbb T_m(z)$ into $\mathbb T_r(z)$.
Pullback of normalized cochains therefore induces
a morphism of complexes
\[
P^{r,m}:\mathcal B_r^\bullet
\longrightarrow\mathcal B_m^\bullet.
\]

Since cochains vanishing on $\mathbb T_r(z)$
pull back to cochains vanishing on $\mathbb T_m(z)$,
this morphism restricts to
\[
P_{\mathcal N}:\mathcal N_r^\bullet
\longrightarrow\mathcal N_m^\bullet.
\]

Under the identification~\eqref{sp:geometric-terms},
the induced morphism of Spencer complexes
$\pi^{r,m}:\Sp_r^\bullet\to\Sp_m^\bullet$
is given in degree $p\leq m$ by
\[
\id_{\Omega^p}\otimes\pi^{r-p,m-p},
\]
and is zero in degrees $p>m$.

We thus obtain the following commutative diagram
with exact rows in the category of complexes of
$\kk$-vector spaces, omitting $E$ from the notation:
\[
\begin{tikzcd}[column sep=large]
	0\arrow[r]&
	\mathcal N_r^\bullet\arrow[r]
	\arrow[d,"P_{\mathcal N}"']&
	\mathcal B_r^\bullet\arrow[r,"\rho_r"]
	\arrow[d,"P^{r,m}"]&
	\Sp_r^\bullet\arrow[r]
	\arrow[d,"\pi^{r,m}"]&0\\
	0\arrow[r]&
	\mathcal N_m^\bullet\arrow[r]&
	\mathcal B_m^\bullet\arrow[r,"\rho_m"']&
	\Sp_m^\bullet\arrow[r]&0.
\end{tikzcd}
\]

The left square commutes by the definition
of $P_{\mathcal N}$, and the right square
expresses compatibility of cochain restriction
with pullback under the simplicial maps.

The maps on simplices may identify previously
distinct classes or send nondegenerate simplices
to degenerate ones. Hence the vertical morphisms
are not asserted to be degreewise surjective.

\begin{proposition}\label{sp:bar-order-defects}
	For $0\leq m\leq r$, extend $P^{r,m}$ to the
	augmented bar complexes by the identity on
	$\Gamma E$ in degree $-1$.
	
	The augmented complexes
	$\ker P^{r,m}$, $\im P^{r,m}$ and
	$\coker P^{r,m}$ are contractible.
	The kernel and cokernel complexes vanish in
	degree $-1$, and their degree-zero terms are,
	respectively,
	\[
	\ker(\Gamma\J^rE\to\Gamma\J^mE)
	\quad\text{and}\quad
	\coker(\Gamma\J^rE\to\Gamma\J^mE).
	\]
\end{proposition}

\begin{proof}
	The simplicial maps
	$\mathbb B_m(z)\to\mathbb B_r(z)$ commute with
	the cone maps, since the latter preserve total
	length and act on representatives independently
	of the length bound.
	Passing to normalized cochains gives
	\[
	P^{r,m}H_r=H_mP^{r,m}.
	\]
	
	Consequently, $H_r$ preserves $\ker P^{r,m}$,
	while $H_m$ preserves $\im P^{r,m}$ and induces
	a homotopy on $\coker P^{r,m}$.
	The contracting homotopy identity
	\[
	bH+Hb=\id
	\]
	therefore holds on all three complexes.
	
	In degree $-1$, the map $P^{r,m}$ is
	$\id_{\Gamma E}$, so the kernel and cokernel
	complexes vanish in this degree, while the
	image complex has augmentation term $\Gamma E$.
	In degree zero, $P^{r,m}$ is the projection
	$\Gamma\J^rE\to\Gamma\J^mE$, which gives the
	asserted descriptions.
\end{proof}

The kernels and cokernels of jet projections
thus appear as the initial terms of exact
cochain sequences obtained from the bar construction.
Their higher terms are in general different
from those of the symbol complex introduced below.

\subsection{Infinite order and the universal covering}
% BEGIN ADDITION: purpose-of-covering
At infinite order, the terminal path is recorded by its class
in $\Pi(K)$. Reversing an arrow $q:x\to z$ turns this class
into the datum of a vertex over $x$ in the universal covering
based at $z$.
% END ADDITION: purpose-of-covering

For each $z\in V$, let $\widetilde K_z$ be the
universal simplicial covering of the connected
component of $K$ containing $z$, with a
distinguished lift of $z$.

The vertices of $\widetilde K_z$ are canonically
described by pairs $(x,[\gamma])$, where $\gamma$
is an edge path from $z$ to $x$ and
$[\gamma]\in\Pi(K)(z,x)$ is its class in the
fundamental groupoid.
The covering projection sends $(x,[\gamma])$
to $x$, and the distinguished lift of $z$
corresponds to $(z,[1_z])$;
see~\cite[\S1.3, Proposition~1.37]{Hatcher}.

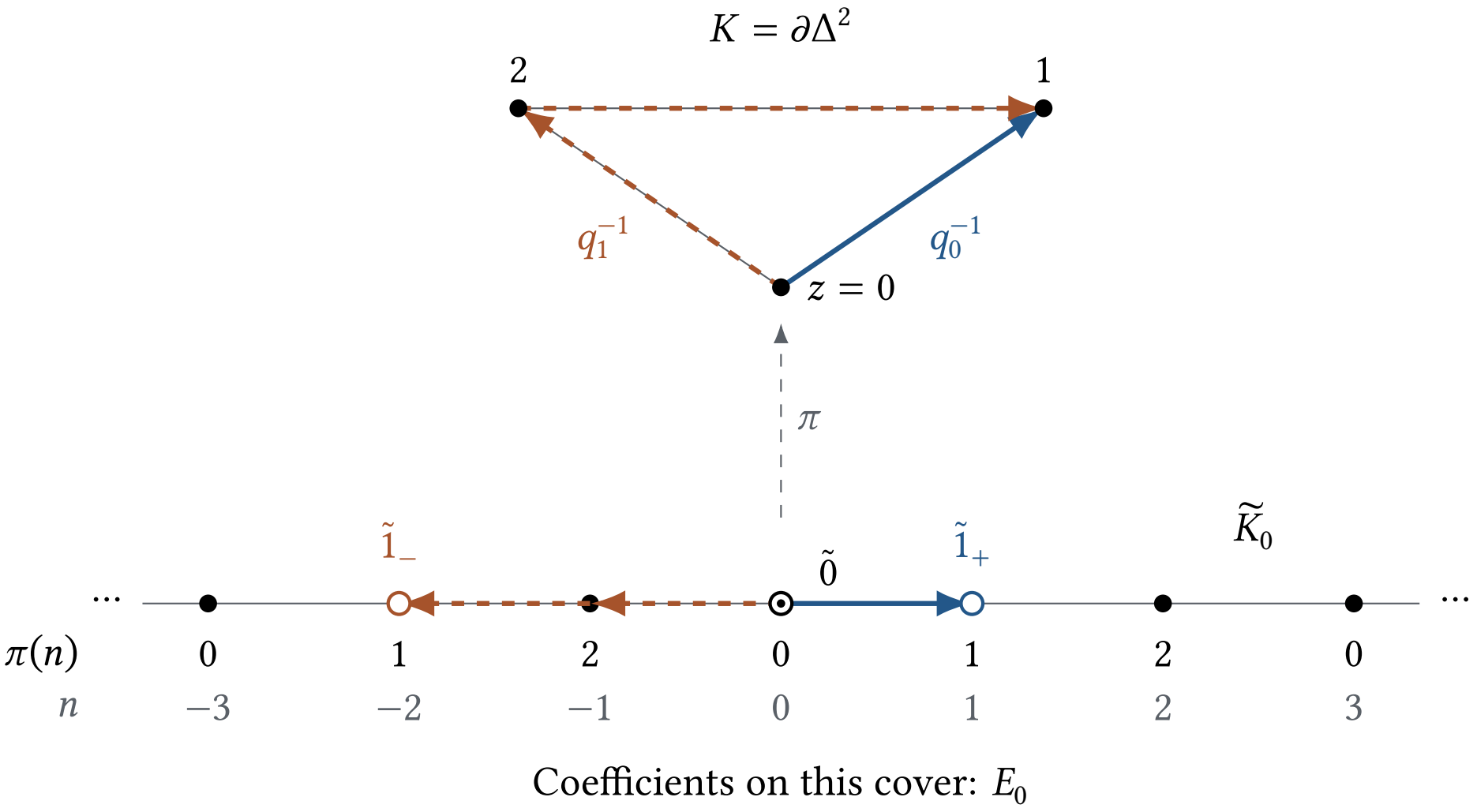
\begin{figure}[htbp]
\centering
\definecolor{jetblue}{RGB}{35,87,137}
\definecolor{jetrust}{RGB}{166,83,43}
\definecolor{jetgray}{RGB}{90,96,103}
\begin{tikzpicture}[x=1cm,y=1cm,>=Latex,
  every node/.style={font=\small},
  vertex/.style={circle,fill=black,inner sep=1.5pt},
  first path/.style={jetblue,very thick,->},
  second path/.style={jetrust,very thick,dashed,->}]
  % The base is the boundary of the triangle, without its interior.
  \coordinate (base0) at (0,2.65);
  \coordinate (base1) at (2.2,4.15);
  \coordinate (base2) at (-2.2,4.15);
  \node at (0,4.85) {$K=\partial\Delta^2$};
  \draw[jetgray] (base0)--(base1)--(base2)--cycle;
  \draw[first path] (base0)--node[below right] {$q_0^{-1}$} (base1);
  \draw[second path] (base0)--node[below left] {$q_1^{-1}$} (base2);
  \draw[second path] (base2)--(base1);
  \node[vertex,label=right:{$z=0$}] at (base0) {};
  \node[vertex,label=above:$1$] at (base1) {};
  \node[vertex,label=above:$2$] at (base2) {};
  % A finite window in the universal cover.
  \draw[jetgray] (-5.35,0)--(5.35,0);
  \node at (-5.65,0) {$\cdots$};
  \node at (5.65,0) {$\cdots$};
  \foreach \n/\base in {-3/0,-2/1,-1/2,0/0,1/1,2/2,3/0} {
    \coordinate (lift\n) at ({1.6*\n},0);
    \node[vertex] at (lift\n) {};
    \node at ({1.6*\n},-0.42) {$\base$};
    \node[jetgray] at ({1.6*\n},-0.87) {$\n$};
  }
  \node[anchor=east] at (-5.75,-0.42) {$\pi(n)$};
  \node[anchor=east,jetgray] at (-5.75,-0.87) {$n$};
  \draw[first path] (lift0)--(lift1);
  \draw[second path] (lift0)--(lift-1);
  \draw[second path] (lift-1)--(lift-2);
  \draw[jetblue,thick,fill=white] (lift1) circle (2.6pt);
  \draw[jetrust,thick,fill=white] (lift-2) circle (2.6pt);
  \draw[black,thick,fill=white] (lift0) circle (2.6pt);
  \fill (lift0) circle (1pt);
  \node[jetblue,above=5pt] at (lift1) {$\widetilde 1_+$};
  \node[jetrust,above=5pt] at (lift-2) {$\widetilde 1_-$};
  \node[anchor=west] at (0.18,0.3) {$\widetilde 0$};
  \draw[jetgray,dashed,->] (0,0.72)--node[right] {$\pi$} (0,2.35);
  \node[anchor=west] at (3.65,0.65) {$\widetilde K_0$};
  \node at (0,-1.52) {Coefficients on this cover: $E_0$};
\end{tikzpicture}
\caption{Terminal paths and lifts for the unfilled triangle.
The cover has vertices $n\in\mathbb Z$, with
$\pi(n)=n\bmod 3$ and distinguished lift $n=0$.
The terminal paths $q_0=(1,0)$ and $q_1=(1,2,0)$ determine
different lifts of vertex $1$: their reverses reach
$\widetilde 1_+$ at $n=1$ and $\widetilde 1_-$ at $n=-2$.
The paths index lifts; no connection or parallel transport is
assumed. All cochain values for this fixed cover belong to $E_0$.}
\label{fig:universal-cover}
\end{figure}

\begin{theorem}\label{sp:infinite-cover}
	Let $\Sp_\infty^\bullet(E)$ be the inverse limit
	of the Spencer complexes, taken degreewise:
	\[
	\Sp_\infty^p(E)
	=\varprojlim_{r\geq p}\Sp_r^p(E),
	\qquad p\geq0,
	\]
	with the differential induced by the finite-order
	Spencer differentials.
	
	This complex is canonically isomorphic to the
	product over $z\in V$ of the normalized cochain
	complexes of $S(\widetilde K_z)$ with constant
	coefficients $E_z$.
	Consequently,
	\begin{equation}\label{sp:infinite-cohomology}
		H^p(\Sp_\infty(E))
		\simeq
		\prod_{z\in V}
		\Hom_\kk(H_p(\widetilde K_z;\kk),E_z),
		\qquad p\geq0.
	\end{equation}
	
	In degree zero, the coaugmentation induces
	a canonical isomorphism
	\[
	\Gamma E\simeq H^0(\Sp_\infty(E)).
	\]
	
	The augmented Spencer complex of infinite order
	is exact for every coefficient family $E$ if
	and only if
	\[
	H_p(\widetilde K_z;\kk)=0
	\qquad\text{for all }z\in V\text{ and }p\geq1.
	\]
	In particular, this condition holds if every
	connected component of $K$ is aspherical.
\end{theorem}
\begin{proof}
	We first compute the inverse limit of the complexes
	themselves.
	
	Fix an initial vertex sequence $(x_0,\ldots,x_p)$
	supported in a single simplex and having no
	consecutive repetitions.
	By~\eqref{sp:geometric-terms}, a compatible family
	of cochains determines a compatible family of
	functions on $N_{r-p}(x_p,z)$ with values in $E_z$.
	Such a family is equivalent to a function on
	$\Pi(K)(x_p,z)$.
	
	Indeed, every finite path appears at some finite
	order, and any equivalence between two paths in
	the fundamental groupoid is realized by a finite
	sequence of elementary transformations.
	The lengths of the intermediate paths have a
	finite maximum, so the two paths become equivalent
	at some sufficiently large order.
	Compatibility then identifies their values.
	Conversely, a function on $\Pi(K)(x_p,z)$
	restricts to a compatible family of functions
	at all finite orders.
	No surjectivity of the projections is required.
	
	We next identify the resulting indexing data
	with the simplices of $S(\widetilde K_z)$.
	For data $(x_0,\ldots,x_p;[q])$, where
	$[q]\in\Pi(K)(x_p,z)$, set
	\[
	p_i=(x_i,x_{i+1})\cdots(x_{p-1},x_p)q,
	\qquad
	\widetilde x_i=(x_i,[p_i^{-1}]),
	\qquad 0\leq i\leq p,
	\]
	with $p_p=q$.
	
	The lift $\widetilde x_p=(x_p,[q^{-1}])$
	uniquely determines a lift of the simplex
	supporting $(x_0,\ldots,x_p)$.
	Within that simplex, any two edge paths with
	the same endpoints are equivalent modulo the
	backtracking and triangle relations.
	Consequently, all the vertices $\widetilde x_i$
	belong to the same lifted simplex, and
	nonconsecutive repetitions of vertices give
	the corresponding repetitions of their lifts.
	
	Conversely, a vertex sequence
	$(\widetilde x_0,\ldots,\widetilde x_p)$
	supported in a single lifted simplex determines
	the sequence $(x_0,\ldots,x_p)$ by projection.
	Writing its last vertex as $(x_p,[\gamma])$,
	we recover the terminal path class by setting
	$[q]=[\gamma^{-1}]$.
	These constructions are mutually inverse.
	
	The correspondence also respects the face maps.
	Deleting the first vertex leaves the terminal
	path unchanged, while deleting an internal vertex
	corresponds to contracting two successive edges
	within the supporting simplex.
	Deleting the last vertex replaces the terminal
	path $q$ by $(x_{p-1},x_p)q$.
	
	Allowing consecutive repetitions and interpreting
	$(x_i,x_i)$ as the identity path, the same
	correspondence respects degeneracies.
	It therefore identifies the normalized indexing
	sets and their face operations.
	
	We obtain a canonical isomorphism of cochain
	complexes
	\[
	\Sp_\infty^\bullet(E)
	\simeq
	\prod_{z\in V}
	\Hom_\kk
	\bigl(C_\bullet^{\rm n}(S(\widetilde K_z);\kk),
	E_z\bigr).
	\]
	
	By Lemma~\ref{app:word-chains}, the normalized
	chain complex of $S(\widetilde K_z)$ is chain
	homotopy equivalent to the oriented simplicial
	chain complex of $\widetilde K_z$.
	This remains valid for the possibly infinite
	covering, since the chain argument preserves
	supports and chains have finite support.
	
	Over a field, $\Hom_\kk(-,E_z)$ is exact.
	The chain spaces are direct sums over simplices,
	whereas the corresponding cochain spaces
	are products.
	Hence the cohomology of the normalized cochain
	complex with coefficients in $E_z$ is naturally
	isomorphic to
	\[
	\Hom_\kk(H_p(\widetilde K_z;\kk),E_z).
	\]
	Taking the product over the finite set $V$
	gives~\eqref{sp:infinite-cohomology}.
	
	Since each $\widetilde K_z$ is connected,
	$H_0(\widetilde K_z;\kk)\simeq\kk$.
	Under the above identification, prolongation
	assigns to every vertex of $\widetilde K_z$
	the constant value $s_z$.
	Thus the coaugmentation identifies the
	degree-zero cohomology with $\Gamma E$.
	
	If every $\widetilde K_z$ is acyclic over $\kk$
	in positive degrees, exactness of the augmented
	complex follows from~\eqref{sp:infinite-cohomology}.
	Conversely, suppose that
	$H_p(\widetilde K_z;\kk)\ne0$ for some $z\in V$
	and $p\geq1$.
	Choose the coefficient family with $E_z=\kk$
	and zero fibers at all other vertices.
	Since a nonzero vector space over a field admits
	a nonzero linear functional,
	\eqref{sp:infinite-cohomology} gives
	$H^p(\Sp_\infty(E))\ne0$.
	
	Finally, if a connected component of $K$ is
	aspherical, its universal covering is a connected
	CW complex with vanishing positive-degree
	homotopy groups and is therefore contractible
	by Whitehead's theorem
	\cite[Proposition~4.1, Theorem~4.5]{Hatcher}.
	In particular, it is acyclic over $\kk$
	in positive degrees.
\end{proof}
% BEGIN ADDITION: universal-cover-figure
Figure~\ref{fig:universal-cover} illustrates the correspondence
between terminal path classes and lifted vertices on a cycle.
% END ADDITION: universal-cover-figure

The comparison in Theorem~\ref{sp:infinite-cover}
is an identification of the cochain complexes
themselves, preserving faces and coefficients.
It does not require interchanging cohomology
with the inverse limit.
Exactness at infinite order alone does not
establish exactness at each finite order,
and acyclicity of the covering over $\kk$
is not the same as contractibility.

Related constructions involving filtered nerves
and coverings occur in the study of path homology
of digraphs by Di--Ivanov--Mukoseev--Zhang
\cite[\S\S1.3 and~3.9]{DiIvanovMukoseevZhang2024}.
Their construction concerns the path complex
of a digraph and its universal $2$-covering,
whereas Theorem~\ref{sp:infinite-cover} identifies
the infinite-order Spencer complex with normalized
cochains on universal simplicial coverings.

Removing the length bound also gives a categorical
description of the bar construction.
There is a canonical isomorphism of simplicial sets
\[
\varinjlim_r\mathbb B_r(z)
\simeq\operatorname{Nerve}(\Pi(K)/z).
\]
Here $\Pi(K)/z$ is the slice category whose
objects are arrows of $\Pi(K)$ ending at $z$.

A $p$-simplex of its nerve is determined by
composable arrows $[a_1],\ldots,[a_p]$ together
with a terminal arrow $[q]:x_p\to z$.
These are precisely the data of
Definition~\ref{sp:bar-definition}, now taken
in the fundamental groupoid without a length bound.
The earlier objects of the string in the slice
category are determined by composition with $[q]$.

Every such string can be represented by a tuple
of finite paths.
Moreover, equality of the corresponding arrows
in the fundamental groupoid can be realized by
finitely many elementary transformations within
the blocks, all under a sufficiently large
common length bound.
The face and degeneracy maps agree under this
identification, giving the asserted isomorphism.

The terminal object $1_z$ of $\Pi(K)/z$
induces the cone map used above to contract
the bar complex.

The natural map
\[
\varinjlim_r\mathbb T_r(z)
\longrightarrow
\varinjlim_r\mathbb B_r(z)
\]
is injective in each simplicial degree, even
though the transition maps need not be injective.
Indeed, equality in the direct limit is witnessed
at a common finite level, where
$\mathbb T_n(z)\subseteq\mathbb B_n(z)$
is an inclusion.

Thus the simplicial subset
\[
\mathbb T_\infty(z):=
\varinjlim_r\mathbb T_r(z)
\]
is canonically isomorphic to $S(\widetilde K_z)$
by the correspondence established in the proof
of Theorem~\ref{sp:infinite-cover}.

\subsection{Symbols and projections between orders}
% BEGIN ADDITION: return-to-finite-order
We now return to finite order. Exactness at infinite order
need not imply exactness at each finite stage. To study how
cohomology changes with the order, we compare consecutive
Spencer complexes.
% END ADDITION: return-to-finite-order

Define the symbol modules by
\begin{equation}\label{dif:symbol-definition}
	\begin{aligned}
		Q^0(E)&=E,\\
		Q^n(E)&=\ker(\pi^{n,n-1}:\J^nE\to\J^{n-1}E),
		\qquad n\geq1.
	\end{aligned}
\end{equation}
Thus, for $n\geq1$, the symbol module $Q^n(E)$
consists of jets of order $n$ whose projection
to order $n-1$ is zero.

The cokernel of the same projection measures
a different obstruction, namely whether a jet
of order $n-1$ can be lifted to order $n$.
In the path model, this obstruction arises from
the identification of previously distinct path
classes, as described in~\eqref{jet:relation-exact}.

Since the jet projections need not be surjective,
the kernel and cokernel enter into separate
short exact sequences of complexes.

\begin{proposition}\label{dif:symbols}
	For $r\geq1$, let
	\[
	\pi=\pi^{r,r-1}:\Sp_r^\bullet(E)
	\longrightarrow\Sp_{r-1}^\bullet(E)
	\]
	be the morphism induced by reduction of order.
	
	Under the identification~\eqref{sp:geometric-terms},
	its kernel is the symbol complex $G_r^\bullet(E)$
	with terms
	\[
	G_r^p(E)=\Omega^p\otimes_AQ^{r-p}(E),
	\qquad 0\leq p\leq r.
	\]
	The induced differential $\delta_{\rm sym}$
	is $A$-linear.
	
	Write $\mathcal U_r=\im\pi$ and
	$\mathcal D_r=\coker\pi$, and extend the complexes
	by zero outside their specified degrees.
	Omitting $E$ from the notation, we obtain
	two short exact sequences of cochain complexes
	over $\kk$:
	\begin{equation}\label{dif:two-exact-sequences}
		\begin{aligned}
			0&\longrightarrow G_r
			\longrightarrow\Sp_r
			\longrightarrow\mathcal U_r
			\longrightarrow0,\\
			0&\longrightarrow\mathcal U_r
			\longrightarrow\Sp_{r-1}
			\longrightarrow\mathcal D_r
			\longrightarrow0.
		\end{aligned}
	\end{equation}
	For $0\leq p<r$, there is a canonical identification
	\[
	\mathcal D_r^p\simeq
	\Omega^p\otimes_A
	\coker(\pi^{r-p,r-p-1}:
	\J^{r-p}E\to\J^{r-p-1}E),
	\]
	while $\mathcal D_r^r=0$.
\end{proposition}
\begin{proof}
	Since $A=\kk^V$ is semisimple, every right
	$A$-module $\Omega^p$ is flat.
	The functor $\Omega^p\otimes_A-$ is therefore
	exact and preserves the kernels and cokernels
	of the jet projections.
	This gives the stated descriptions of $G_r^p(E)$
	and $\mathcal D_r^p(E)$ for $0\leq p<r$.
	
	In degree $r$, the target complex is zero, so
	\[
	G_r^r(E)=\Omega^r\otimes_A E,
	\qquad \mathcal D_r^r(E)=0,
	\]
	in agreement with the convention $Q^0(E)=E$.
	
	Since $\pi$ commutes with the Spencer
	differentials, its kernel, image and cokernel
	inherit cochain differentials, giving the
	short exact sequences~\eqref{dif:two-exact-sequences}.
	
	It remains to verify the $A$-linearity of the
	symbol differential.
	By~\eqref{dif:spencer-complex} and the graded
	Leibniz rule for $d$, for $\omega\in\Sp_r^p(E)$
	with $p<r$ and $a\in A$ we have
	\[
	S_r^p(a\omega)
	=aS_r^p\omega+da\wedge\pi\omega.
	\]
	If $\omega\in G_r^p(E)=\ker\pi$, the second
	summand vanishes. Hence
	\[
	\delta_{\rm sym}(a\omega)
	=a\delta_{\rm sym}\omega.
	\]
	In degree $r$, the differential is zero.
	Thus $\delta_{\rm sym}$ is $A$-linear
	in every degree.
\end{proof}

We obtain the following commutative diagram
of $\kk$-vector spaces:
\[
\begin{tikzcd}[column sep=large]
	G_r^p\arrow[r,hook]
	\arrow[d,"\delta_{\rm sym}"']&
	\Sp_r^p\arrow[r,"\pi"]
	\arrow[d,"S_r^p"]&
	\Sp_{r-1}^p\arrow[d,"S_{r-1}^p"]\\
	G_r^{p+1}\arrow[r,hook]&
	\Sp_r^{p+1}\arrow[r,"\pi"']&
	\Sp_{r-1}^{p+1}.
\end{tikzcd}
\]
The left square expresses the restriction of
the Spencer differential to the kernel of $\pi$,
while the right square expresses compatibility
with reduction of order.
All horizontal arrows and the symbol differential
$\delta_{\rm sym}$ are $A$-linear.
The remaining vertical arrows are in general
only $\kk$-linear.

Under the comparison of Theorem~\ref{dif:fmw},
our symbol differential is related to the
Spencer $\delta$-differential of FMW by
\[
\delta_{\rm sym}=-\delta_d.
\]
This sign agrees with the left column of
diagram~(3.59) in
\cite[Proposition~3.28]{Higher}
and with the definition of $\delta_d$
in~\cite[(6.30)]{FMW}.

The rightmost map in each row need not be
surjective.
If $\pi$ is surjective in every degree, the
diagram gives the short exact sequence of
complexes used in~\cite[Theorem~3.30]{Higher}.
In general, the two short exact sequences
in~\eqref{dif:two-exact-sequences} are needed.

\begin{corollary}\label{sp:acyclic-induction}
	Suppose that the jet projections
	$\pi^{m,m-1}:\J^mE\to\J^{m-1}E$
	are surjective for $1\leq m\leq r$.
	If $G_m^\bullet(E)$ is acyclic for
	$1\leq m\leq r$, then the augmented Spencer
	complex $\Sp_r^\bullet(E)$ is exact.
	
	If all jet projections are surjective,
	exactness of the augmented Spencer complexes
	at every order is equivalent to acyclicity of
	$G_r^\bullet(E)$ for every $r\geq1$.
\end{corollary}

\begin{proof}
	Under the surjectivity assumption,
	$\mathcal D_m=0$, and the sequences
	in~\eqref{dif:two-exact-sequences} reduce to
	the short exact sequence
	\[
	0\longrightarrow G_m^\bullet(E)
	\longrightarrow\Sp_m^\bullet(E)
	\longrightarrow\Sp_{m-1}^\bullet(E)
	\longrightarrow0.
	\]
	By Theorem~\ref{dif:spencer}, the degree-zero
	cohomology of each Spencer complex is identified
	with $\Gamma E$ by prolongation, and the induced
	map between these groups is the identity.
	
	The long exact cohomology sequence therefore
	gives the first assertion by induction on $m$,
	starting with $\Sp_0^\bullet(E)$, which consists
	of $\Gamma E$ in degree zero.
	
	Conversely, if the augmented Spencer complexes
	at orders $m$ and $m-1$ are exact, the same
	long exact sequence, together with the identity
	on degree-zero cohomology, implies that
	$G_m^\bullet(E)$ is acyclic.
\end{proof}

\subsection{A geometric criterion for acyclicity of symbols}

For the DGA of normalized cochains introduced
in Section~\ref{dif:section}, acyclicity of all
symbol complexes is governed by the intersections
of the maximal simplices of $K$.

Call an edge path irreducible if the support
of no three consecutive vertices is a simplex
of $K$.

\begin{lemma}\label{sp:irreducible-symbol}
	For $n\geq1$ and $x\in V$, there is a canonical
	isomorphism
	\[
	(Q^n(E))_x
	\simeq
	\prod_{\substack{
			w=(x=x_0,\ldots,x_n)\\
			w\ \mathrm{irreducible}
	}}
	E_{x_n}.
	\]
	The product is indexed by irreducible edge paths
	of length exactly $n$ starting at $x$, before
	taking the quotient by path relations.
\end{lemma}

\begin{proof}
	A jet in the kernel of $\pi^{n,n-1}$ vanishes
	on all path classes in the image of
	$N_{n-1}\to N_n$.
	Every class outside this image has a representative
	of length exactly $n$.
	
	If such a representative contains a backtrack
	or two consecutive edges of a filled triangle,
	the corresponding elementary reduction produces
	a path of length less than $n$.
	Its class therefore belongs to the image of
	$N_{n-1}\to N_n$.
	
	Conversely, an irreducible path of length $n$
	admits no elementary transformation under the
	length bound $n$: no shortening transformation
	is possible, and every expanding transformation
	would exceed the length bound.
	
	Thus each irreducible path of length $n$
	forms a singleton equivalence class, which
	does not belong to the image of $N_{n-1}\to N_n$.
	The values on these classes are unrestricted
	and give precisely the factors in the stated
	product.
\end{proof}

\begin{figure}[tbp]
\centering
\definecolor{jetblue}{RGB}{35,87,137}
\definecolor{jetrust}{RGB}{166,83,43}
\definecolor{jetgray}{RGB}{90,96,103}
\begin{minipage}[t]{7.1cm}
\centering
\textbf{One admissible cut}\par\smallskip
\begin{tikzpicture}[
  x=1cm,y=1cm,font=\small,
  edge/.style={draw=jetgray,line width=.45pt},
  route/.style={draw=jetblue,line width=1pt,
    -{Stealth[length=2.2mm,width=1.6mm]},
    shorten <=2.5pt,shorten >=2.5pt},
  vertex/.style={circle,fill=black,inner sep=1.6pt}]
  \coordinate (a) at (-1.7,0);
  \coordinate (b) at (0,.9);
  \coordinate (c) at (0,-.9);
  \coordinate (d) at (1.7,0);
  \fill[jetgray!10] (a)--(b)--(c)--cycle;
  \fill[jetgray!18] (b)--(c)--(d)--cycle;
  \draw[edge] (a)--(b)--(d)--(c)--cycle;
  \draw[edge] (b)--(c);
  \draw[route] (a)--(b);
  \draw[route] (b)--(c);
  \draw[route] (c)--(d);
  \node[vertex,label=left:$a$] at (a) {};
  \node[vertex,label=above:$b$] at (b) {};
  \node[vertex,label=below:$c$] at (c) {};
  \node[vertex,label=right:$d$] at (d) {};
\end{tikzpicture}\par
$w=(a,b,c,d)$,\quad $h(w)=2$,\quad $b(w)=1$.\par\medskip
\begin{tikzpicture}[x=1cm,y=1cm,font=\small]
  \path[use as bounding box] (-1,-2.5) rectangle (4.2,.7);
  \node[anchor=east] at (-.45,0) {$p=2:$};
  \node at (0,0) {$a$};
  \node at (.85,0) {$b$};
  \node[circle,fill=jetblue!12,inner sep=2pt] at (1.7,0) {$c$};
  \node at (2.55,0) {$d$};
  % The brackets overlap at the cut vertex c.
  \draw[jetblue,line width=.7pt]
    (-.18,.18)--(-.18,.34)--(1.88,.34)--(1.88,.18);
  \node[anchor=south] at (.85,.36) {$\Omega^2$};
  \draw[jetrust,dashed,line width=.7pt]
    (1.52,-.18)--(1.52,-.34)--(2.73,-.34)--(2.73,-.18);
  \node[anchor=north] at (2.125,-.36) {$Q^1$};
  \node[align=center,text width=5.8cm] at (1.28,-1.65)
    {$p=0,1$: reducible tail\\
     $p=3$: nonsimplicial prefix};
\end{tikzpicture}\par
\small Word component:
\[
 0\longrightarrow\underset{p=2}{E_d}\longrightarrow0.
\]
\end{minipage}\hspace{.3cm}%
\begin{minipage}[t]{7.1cm}
\centering
\textbf{Two admissible cuts}\par\smallskip
\begin{tikzpicture}[
  x=1cm,y=1cm,font=\small,
  edge/.style={draw=jetgray,line width=.45pt},
  route/.style={draw=jetrust,dashed,line width=1pt,
    -{Stealth[length=2.2mm,width=1.6mm]},
    shorten <=2.5pt,shorten >=2.5pt},
  vertex/.style={circle,fill=black,inner sep=1.6pt}]
  \coordinate (a) at (-1.7,0);
  \coordinate (b) at (0,.9);
  \coordinate (c) at (0,-.9);
  \coordinate (d) at (1.7,0);
  \fill[jetgray!10] (a)--(b)--(c)--cycle;
  \fill[jetgray!18] (b)--(c)--(d)--cycle;
  \draw[edge] (a)--(b)--(d)--(c)--cycle;
  \draw[edge] (b)--(c);
  \draw[route] (a)--(b);
  \draw[route] (b)--(c);
  \draw[route] (c)--(a);
  \node[vertex,label=left:$a$] at (a) {};
  \node[vertex,label=above:$b$] at (b) {};
  \node[vertex,label=below:$c$] at (c) {};
  \node[vertex,label=right:$d$] at (d) {};
\end{tikzpicture}\par
$w'=(a,b,c,a)$,\quad $h(w')=3$,\quad $b(w')=1$.\par\medskip
\begin{tikzpicture}[x=1cm,y=1cm,font=\small]
  \path[use as bounding box] (-1,-2.5) rectangle (4.2,.7);
  \node[anchor=east] at (-.45,0) {$p=2:$};
  \node at (0,0) {$a$};
  \node at (.85,0) {$b$};
  \node[circle,fill=jetblue!12,inner sep=2pt] at (1.7,0) {$c$};
  \node at (2.55,0) {$a$};
  \draw[jetblue,line width=.7pt]
    (-.18,.18)--(-.18,.34)--(1.88,.34)--(1.88,.18);
  \node[anchor=south] at (.85,.36) {$\Omega^2$};
  \draw[jetrust,dashed,line width=.7pt]
    (1.52,-.18)--(1.52,-.34)--(2.73,-.34)--(2.73,-.18);
  \node[anchor=north] at (2.125,-.36) {$Q^1$};
  \node[anchor=east] at (-.45,-1.6) {$p=3:$};
  \node at (0,-1.6) {$a$};
  \node at (.85,-1.6) {$b$};
  \node at (1.7,-1.6) {$c$};
  \node[circle,fill=jetblue!12,inner sep=2pt] at (2.55,-1.6) {$a$};
  \draw[jetblue,line width=.7pt]
    (-.18,-1.42)--(-.18,-1.26)--(2.73,-1.26)--(2.73,-1.42);
  \node[anchor=south] at (1.275,-1.24) {$\Omega^3$};
  \draw[jetrust,dashed,line width=.7pt]
    (2.37,-1.78)--(2.37,-1.94)--(2.73,-1.94)--(2.73,-1.78);
  \node[anchor=north] at (2.55,-1.96) {$Q^0$};
\end{tikzpicture}\par
\small Word component:
\[
 0\longrightarrow\underset{p=2}{E_a}
   \xrightarrow{-\id}\underset{p=3}{E_a}\longrightarrow0.
\]
\end{minipage}
\caption{Word components of $G_3(E)$ for the complex with maximal
faces $abc$ and $bcd$. The rows beneath the drawings record word
positions. The upper solid bracket marks the initial sequence,
and the lower dashed bracket marks the terminal path; both contain
the highlighted cut vertex. The condition $b(w)+1\leq p\leq h(w)$
leaves one cut for $(a,b,c,d)$ and two cuts for $(a,b,c,a)$.
The former component contributes $E_d$ to degree-two cohomology;
the latter is exact.}
\label{fig:symbol-cuts}
\end{figure}
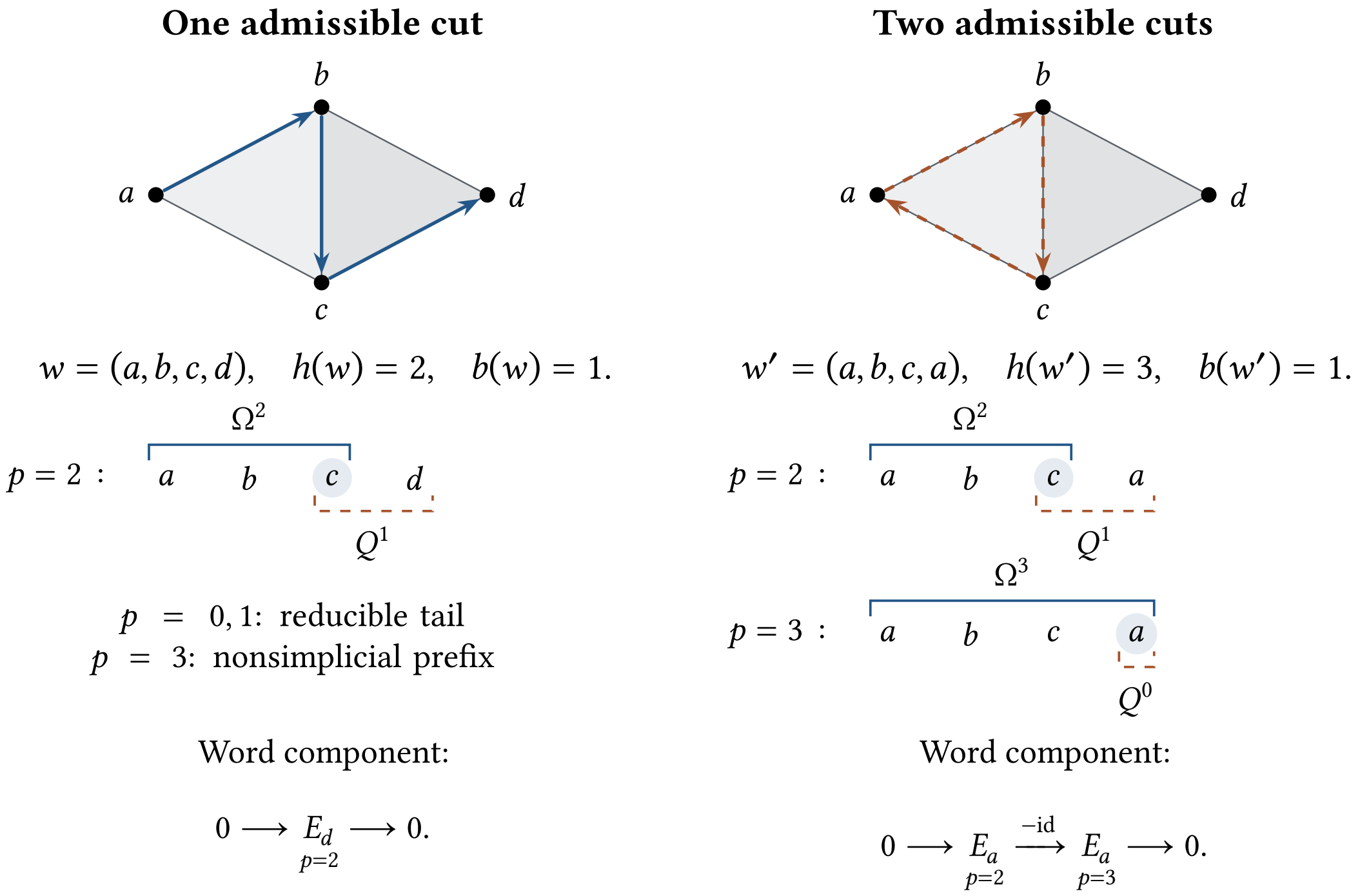

\begin{theorem}\label{sp:symbol-criterion}
	Let $K$ be a finite simplicial complex.
	The following conditions are equivalent:
	\begin{enumerate}
		\item $G_r^\bullet(E)$ is acyclic for every
		$r\geq1$ and every coefficient family $E$;
		
		\item $G_r^\bullet(A)$ is acyclic for every
		$r\geq1$, where $A$ is regarded as the regular
		left $A$-module;
		
		\item any two distinct maximal simplices of $K$
		intersect in at most one vertex.
	\end{enumerate}
	
	Moreover, if $d=\dim K$, these conditions are
	equivalent to the finite set of cohomological
	conditions
	\[
	H^p(G_{p+1}(A))=0,\qquad 2\leq p\leq d.
	\]
	For $d\leq1$, all three conditions hold
	automatically.
\end{theorem}
\begin{proof}
	By Lemma~\ref{sp:irreducible-symbol}, a coordinate
	of $G_r^p(E)$ is determined by an edge path
	\[
	w=(x_0,\ldots,x_r)
	\]
	together with a cut after $x_p$.
	The initial sequence $(x_0,\ldots,x_p)$ must be
	supported in a single simplex, while the terminal
	path $(x_p,\ldots,x_r)$ must be irreducible.
	For $p=r$, the terminal path is an identity path,
	in accordance with the convention $Q^0(E)=E$.
	
	For each such path $w$, set
	\[
	\begin{aligned}
		h=h(w)&=\max\{j:\{x_0,\ldots,x_j\}\in K\},\\
		b=b(w)&=\max\{i:\{x_i,x_{i+1},x_{i+2}\}\in K\},
	\end{aligned}
	\]
	where $0\leq j\leq r$, $0\leq i\leq r-2$,
	and $b=-1$ if the second set is empty.
	
	The condition on the initial sequence is
	equivalent to $p\leq h$.
	The irreducibility of the terminal path means
	that no reducible triple starts at a position
	$i\geq p$, or equivalently that $b<p$.
	Thus the admissible cuts are precisely those
	satisfying
	\[
	b+1\leq p\leq h.
	\]
	
	We next examine the symbol differential.
	In~\eqref{dif:spencer-coordinates}, all summands
	in the first sum vanish on symbols, since they
	evaluate the terminal path at a lower order.
	The last summand retains the same entire path
	$w$ and moves the cut from $x_p$ to $x_{p+1}$.
	
	If both cuts are admissible, the corresponding
	map between the two copies of $E_{x_r}$ is
	$(-1)^{p+1}\id$.
	If the cut in degree $p+1$ is admissible but
	the cut in degree $p$ is not, the terminal path
	starting at $x_p$ is reducible, and the last
	summand also vanishes on symbols.
	Consequently, coordinates belonging to distinct
	paths do not mix under the differential.
	
	The symbol complex therefore decomposes into
	a finite direct product of subcomplexes indexed
	by edge paths $w$ of length $r$.
	The subcomplex associated with $w$ has one copy
	of $E_{x_r}$ in each admissible degree and is
	zero in all other degrees.
	
	If $h\geq2$, the triple starting at $h-2$
	is supported in the initial simplex, so
	$b\geq h-2$.
	For $h=1$, the inequality $b\geq-1$ gives
	the same bound.
	Thus
	\[
	h-b\leq2,
	\]
	and each path has at most two admissible cuts.
	
	If there are two admissible cuts, they occur
	in consecutive degrees, and the differential
	between the corresponding terms is $\pm\id$.
	Such a subcomplex is exact.
	There is exactly one admissible cut, in degree
	$p$, if and only if
	\[
	h=p,\qquad b=p-1.
	\]
	
	Since $r\geq1$, we have $h\geq1$, so $p=0$
	is impossible.
	If $p=1$, then $b=0$ implies $h\geq2$,
	a contradiction.
	If $p=r$, then $b=r-1$ contradicts
	$b\leq r-2$.
	Hence a single admissible cut can occur only
	in degrees $2,\ldots,r-1$.
	
	Suppose that such a cut occurs in degree $p$.
	The equalities $h=p$ and $b=p-1$ imply that
	\[
	\sigma=\{x_0,\ldots,x_p\}\in K,
	\qquad
	\sigma\cup\{x_{p+1}\}\notin K,
	\]
	whereas
	\[
	\tau=\{x_{p-1},x_p,x_{p+1}\}\in K.
	\]
	Any maximal simplices containing $\sigma$ and
	$\tau$, respectively, must be distinct, since
	no simplex contains both.
	They share the edge $\{x_{p-1},x_p\}$.
	
	Condition~{\rm(3)} therefore excludes all paths
	with exactly one admissible cut.
	Every elementary subcomplex is then either zero
	or exact, which proves~{\rm(1)}.
	The implication ${\rm(1)}\Rightarrow{\rm(2)}$
	is immediate.
	
	Conversely, suppose that two distinct maximal
	simplices $\Sigma$ and $\Delta$ share an edge
	$\{u,v\}$.
	Choose $z\in\Delta\setminus\Sigma$.
	List the vertices of $\Sigma$ without repetitions,
	ending with $u,v$, and append $z$ to this sequence.
	
	For $p=|\Sigma|-1$, the resulting edge path
	has length $r=p+1$.
	By maximality of $\Sigma$, we have $h=p$,
	and since $\{u,v,z\}\in K$, we have $b=p-1$.
	The corresponding elementary subcomplex thus
	has a single admissible cut in degree $p$.
	
	For the regular coefficient module $A$,
	the associated term is $A_z\simeq\kk$, so
	\[
	H^p(G_{p+1}(A))\ne0.
	\]
	Moreover, $2\leq p\leq d$: the maximal simplex
	$\Sigma$ cannot consist only of the common edge,
	since that edge is contained in $\Delta$.
	
	This proves ${\rm(2)}\Rightarrow{\rm(3)}$
	and shows that the stated finite set of
	cohomological conditions is sufficient.
	Their necessity follows from~{\rm(2)}.
	For $d\leq1$, distinct maximal simplices
	automatically intersect in at most one vertex.
	
	All two-term differentials are $\pm\id$,
	so the argument applies over every field
	and to arbitrary coefficient families.
\end{proof}
% BEGIN ADDITION: symbol-cuts-figure
The two possible nonzero word components are illustrated in
Figure~\ref{fig:symbol-cuts} for two triangles sharing an edge.
The cut vertex belongs to both the initial sequence and the tail.
% END ADDITION: symbol-cuts-figure

The decomposition established in the proof gives
an explicit description of the symbol cohomology:
\begin{equation}\label{sp:symbol-cohomology}
	H^p(G_r(E))\simeq
	\prod_{\substack{|w|=r\\h(w)=p,\ b(w)=p-1}}
	E_{x_r},
	\qquad r\geq1,\quad p\geq0.
\end{equation}
Here $w=(x_0,\ldots,x_r)$ ranges over all edge
paths of length $|w|=r$ before taking the
quotient by path relations, and $h(w)$ and $b(w)$
are defined in the proof.

Each factor corresponds to an elementary
subcomplex with exactly one admissible cut,
in degree $p$.
A product over an empty index set is understood
to be the zero vector space.

Since such a cut can occur only in degrees
$2\leq p\leq r-1$, we have
\[
H^p(G_r(E))=0
\qquad\text{for }p\notin\{2,\ldots,r-1\}.
\]
In particular, $G_1(E)$ and $G_2(E)$ are acyclic
for every finite simplicial complex $K$ and
every coefficient family $E$.

\begin{corollary}\label{sp:positive-class}
Suppose that any two distinct maximal simplices
of $K$ intersect in at most one vertex.
Then, for every coefficient family $E$, all jet
projections are surjective,
\[
\J_\infty^rE=\J^rE,\qquad r\geq0,
\]
and all augmented Spencer complexes
$\Sp_r^\bullet(E)$ are exact.
\end{corollary}

\begin{proof}
Consider the elementary reductions of backtracks
and filled triangles. Each reduction strictly
decreases the path length.

We first show that any two possible reductions
of a path have a common result after further
reductions. Reductions involving disjoint sets
of edges commute.

Two distinct overlapping reductions occur in
a three-step path $(a,b,c,d)$.
The supports of $(a,b,c)$ and $(b,c,d)$ are
simplices containing the common edge $\{b,c\}$.
By the intersection hypothesis, these supports
belong to the same maximal simplex.

Both reductions therefore produce paths of
length at most two supported in this simplex.
Each resulting path reduces to the edge $(a,d)$
if $a\ne d$, or to the identity path $1_a$
if $a=d$.
This also covers the cases in which either
or both reductions remove a backtrack.

Since reductions strictly decrease length,
every sequence of reductions terminates.
Induction on path length now shows that every
path has a unique irreducible form.
Indeed, for any two possible first reductions,
their common further reduction and the inductive
hypothesis identify the resulting irreducible forms.

Every elementary path relation preserves this
irreducible form, since it is either a reduction
or the inverse of one.
Consequently, two paths of length at most $r$
representing the same arrow of $\Pi(K)$ reduce
to the same irreducible path without exceeding
the length bound $r$.
They therefore represent the same class in $N_r$.

It follows that the canonical maps
\[
N_r\longrightarrow\Pi(K)
\]
are injective for every $r\geq0$, and hence so
are the transition maps $N_m\to N_r$ for $m\leq r$.

Extending functions by zero outside the image
of $N_m$ in $N_r$ proves surjectivity of the
jet projections $\pi^{r,m}$.
Similarly, extending functions from $N_r$
to $\Pi(K)$ gives
$\J_\infty^rE=\J^rE$ in the sense
of~\eqref{jet:extendible-part}.

By Theorem~\ref{sp:symbol-criterion}, all symbol
complexes are acyclic.
Exactness of the augmented Spencer complexes
then follows from
Corollary~\ref{sp:acyclic-induction}.
\end{proof}

\begin{example}\label{dif:nonexactness}
	Let $K=\partial\Delta^3$ be the boundary of
	a tetrahedron.
	Every pair and triple of distinct vertices
	is a simplex of $K$.
	Hence every edge path reduces to an edge
	or an identity path, depending on whether
	its endpoints are distinct or equal.
	
	For $n\geq1$, the classes in $N_n$ are therefore
	uniquely determined by their endpoints.
	Consequently, every fiber of $\J^nE$ is
	canonically isomorphic to
	\[
	W=\Gamma E=\prod_{z\in V}E_z,
	\]
	and all jet projections are surjective.
	
	The symbol complexes $G_1(E)$ and $G_2(E)$ are
	acyclic, so Corollary~\ref{sp:acyclic-induction}
	gives exactness of the augmented Spencer complexes
	at orders one and two. The long exact cohomology
	sequence for
	\[
	0\longrightarrow G_3(E)\longrightarrow\Sp_3(E)
	\longrightarrow\Sp_2(E)\longrightarrow0
	\]
	therefore gives a canonical isomorphism
	$H^2(G_3(E))\simeq H^2(\Sp_3(E))$.
	By~\eqref{sp:symbol-cohomology}, the factors in
	$H^2(G_3(E))$ correspond exactly to the words
	$(x_0,x_1,x_2,x_3)$ listing all four vertices:
	the first three have simplicial support, but the
	full word does not. For each terminal vertex there
	are six such words. Hence
	\[
	H^2(\Sp_3(E))\simeq\prod_{z\in V}E_z^{\oplus6}.
	\]
	In particular, this group has dimension $24$ for $E=A$.
	
	For $r\geq4$, the three terms in degrees
	$1,2,3$ that determine $H^2(\Sp_r(E))$
	are canonically identified with
	\[
	\Sp_r^p(E)\simeq\Omega^p(K)\otimes_\kk W,
	\qquad p=1,2,3,
	\]
	since the remaining jet order $r-p$
	is at least one.
	
	Under these identifications, the differentials
	between these terms are $d\otimes\id_W$:
	in the coordinate formula
	\eqref{dif:spencer-coordinates}, prepending
	an edge to the terminal path does not change
	its endpoint.
	
	The comparison between normalized chains
	of $S(K)$ and oriented simplicial chains of $K$
	in Lemma~\ref{app:word-chains} therefore gives
	\[
	H^2(\Sp_r(E))
	\simeq H^2(K;\kk)\otimes_\kk W
	\simeq W,
	\qquad r\geq4,
	\]
	since $|K|$ is homeomorphic to the sphere $S^2$.
	
	Thus, for any nonzero coefficient family $E$,
	positive-degree Spencer cohomology first occurs
	at order three and persists at every higher order,
	despite the surjectivity of all jet projections.
\end{example}
% BEGIN ADDITION: tetrahedron-comparison-table
Table~\ref{tab:tetrahedron-comparison} compares this example
with the full tetrahedron. Exactness for the latter follows
from Corollary~\ref{sp:positive-class}.
\begin{table}[tbp]
\centering
\small
\renewcommand{\arraystretch}{1.2}
\begin{tabular}{@{}p{6.5cm}cc@{}}
\toprule
 & $K=\partial\Delta^3$ & $K=\Delta^3$\\
\midrule
Two-dimensional skeleton
 & $(\Delta^3)^{(2)}$ & $(\Delta^3)^{(2)}$\\
Path sets $N_r$ and jet functors $\J^r$
 & \multicolumn{2}{c}{the same for every $r\geq0$}\\
Order projections
 & surjective & surjective\\
Word $(a,b,c,d)$ in $\Omega^3$
 & zero & nonzero\\
$H^2(G_3(A))$
 & $\kk^{24}$ & $0$\\
$H^2(\Sp_r(E))$, $r\leq2$
 & $0$ & $0$\\
$H^2(\Sp_3(E))$
 & $\prod_{z\in V}E_z^{\oplus6}$ & $0$\\
$H^2(\Sp_r(E))$, $r\geq4$
 & $\Gamma E$ & $0$\\
\bottomrule
\end{tabular}
\caption{The boundary and the full tetrahedron have the same jet
system, but different symbol and Spencer cohomology.
Here $a,b,c,d$ are the four distinct vertices, and the same
coefficient family $E$ is used on both complexes. The symbol row
uses the regular module $A=\kk^{\{a,b,c,d\}}$; the Spencer rows
hold for every $E$ at the indicated orders. The cohomology entries
are isomorphism types of vector spaces.}
\label{tab:tetrahedron-comparison}
\end{table}
% END ADDITION: tetrahedron-comparison-table

The path relations defining the jet functors
depend only on the two-dimensional skeleton
of $K$.
By contrast, the simplicial subsets $\mathbb T_r$
and the corresponding symbol complexes depend
on faces of all dimensions, since the initial
vertex sequence is required to lie in a single
simplex.

This distinction explains why the existence
of compatible extensions of jets to all orders
does not, in general, imply exactness of the
Spencer complexes.

\medskip
\noindent\textit{Two triangles with a common edge.}
The complex in Figure~\ref{fig:symbol-cuts} also illustrates
how a nonzero cokernel of an order projection affects
Spencer cohomology. Let $K$ have maximal faces $abc$ and $bcd$,
and let the coefficients be supported at $d$, with $E_d=W$.
At order two, the paths $(a,b,d)$ and $(a,c,d)$ are distinct:
there is no reduction of either path. At order three, both
are equivalent to $(a,b,c,d)$. These are the only distinct
classes of order two ending at $d$ that are identified at
order three. Indeed, for each of the other initial vertices,
the paths of length at most two reduce to the unique edge
or identity path with the given endpoints.

By Proposition~\ref{jet:projections}, the cokernel of
$\pi^{3,2}$ for these coefficients is therefore one copy
of $W$, identified by taking the difference of the values
on $(a,b,d)$ and $(a,c,d)$. The projections $\pi^{2,1}$
and $\pi^{1,0}$ are surjective since the classes of
orders zero and one are determined by their endpoints.
It follows from Proposition~\ref{dif:symbols} that
$\mathcal D_3^0\simeq W$ and $\mathcal D_3^p=0$ for $p>0$.
Moreover, $\Sp_2(E)$ has zero positive-degree cohomology
by Corollary~\ref{sp:acyclic-induction}. The formula
\eqref{sp:symbol-cohomology} gives
$H^2(G_3(E))\simeq W\oplus W$, indexed by $(a,b,c,d)$
and $(a,c,b,d)$, and $H^1(G_3(E))=0$.

The two long exact sequences associated with
\eqref{dif:two-exact-sequences}, using the identity on
$H^0(\Sp_3(E))\simeq H^0(\Sp_2(E))\simeq\Gamma E$, now give
\[
\begin{tikzcd}[column sep=small]
0\arrow[r]&H^1(\Sp_3(E))\arrow[r]&W\arrow[r,"\partial"]&
W\oplus W\arrow[r]&H^2(\Sp_3(E))\arrow[r]&0.
\end{tikzcd}
\]
Here $\partial$ is the composite of the two connecting
homomorphisms. To compute it on $u\in W$, represent $u$
in $\mathcal D_3^0$ by the jet field at order two with
value $u$ on $(a,b,d)$ and zero elsewhere. Apply $S_2^0$,
lift the resulting degree-one cochain to $\Sp_3^1(E)$,
and apply $S_3^1$. By~\eqref{dif:spencer-coordinates},
the two symbol coordinates indexed by the displayed words
are $-u$ and $u$, respectively: the terminal paths
$(b,c,d)$ and $(c,b,d)$ reduce to $(b,d)$ and $(c,d)$
in order two. Thus $\partial(u)=(-u,u)$, and addition of
the two coordinates identifies its cokernel with $W$.
Consequently,
\[
H^1(\Sp_3(E))=0,\qquad H^2(\Sp_3(E))\simeq W.
\]
This example exhibits the contribution of the cokernel
of the order projection to the finite-order calculation.
Since $K$ is contractible, Theorem~\ref{sp:infinite-cover}
gives exactness of the augmented infinite-order Spencer
complex for the same coefficients.

\subsection{Quadratic approximation and graded Tor}
\label{sp:quadratic-tor-section}
The description of symbol complexes by edge words
suggests comparing two conditions: that the full
support of a word is a simplex, and that the support
of each consecutive triple is a simplex.
This comparison leads naturally to the quadratic
approximation of the algebra of normalized forms.

Throughout this subsection, we regard
$\Omega=\Omega^\bullet(K)$ as a graded algebra,
without its differential.
Set
\[
A=\kk^V,\qquad M=\Omega^1(K).
\]
The product~\eqref{dif:aw} induces a surjective
homomorphism of graded $A$-algebras
\[
T_A(M)\longrightarrow\Omega,
\]
where $T_A(M)$ is the tensor algebra of the
$A$-bimodule $M$.
Writing $I$ for its kernel, we set
\[
\Omega\simeq T_A(M)/I,\qquad
R=I\cap(M\otimes_A M),\qquad
B=T_A(M)/(R),
\]
where $(R)$ denotes the two-sided ideal generated
by $R$.

In the basis of composable edge words,
$I$ is spanned by words whose full support
is not a simplex, and $R$ has a basis of
two-step words whose vertex triple is not
a simplex.
Thus $B$ is the quadratic approximation of
$\Omega$: it retains the quadratic relations
but need not account for all relations
of higher degree.
There is a canonical surjection
$B\to\Omega$.
% BEGIN ADDITION: purpose-of-quadratic-resolution
We shall identify $G_r(A)$ with the internal degree-$r$ part
of a resolution over $B$ after extension of scalars to $\Omega$.
This will express symbol cohomology as graded Tor and explain
the role of higher relations.
% END ADDITION: purpose-of-quadratic-resolution

To relate this construction to the symbol
complexes, consider the left Koszul complex
of $B$. Set
\[
\begin{aligned}
	W_0&=A,\qquad W_1=M,\\
	W_q&=\bigcap_{i=0}^{q-2}
	M^{\otimes_A i}\otimes_A R\otimes_A
	M^{\otimes_A(q-2-i)}
	\subseteq M^{\otimes_A q},
	\qquad q\geq2.
\end{aligned}
\]
Its terms are
\[
K_q(B)=B\otimes_A W_q,
\]
with differential
\[
d_K(b\otimes v_1\cdots v_q)
=bv_1\otimes v_2\cdots v_q,
\]
extended linearly from basis words.
For $q=1$, this is the multiplication map
$B\otimes_A M\to B$.
The augmentation is the canonical projection
$B\to A$.

The differential is well defined since the
tail of a basis word in $W_q$ belongs to
$W_{q-1}$.
For $q\geq2$, its first two edges form a
relation in $R$, so $d_K^2=0$.

Each $K_q(B)$ is a left $B$-module and a
right $A$-module.
Since $W_q$ is concentrated in internal
degree $q$, the differential preserves
internal degree and lowers homological
degree by one.

This is the standard Koszul construction
over a semisimple base~\cite[\S2.6]{BGS1996};
see also~\cite[\S4.3.2]{LodayVallette2012}
for the construction over a field.

\begin{lemma}[A linear resolution for the quadratic approximation]
	\label{sp:quadratic-resolution}
	For $n\geq0$, the component $B_n$ has a basis
	consisting of edge words $(x_0,\ldots,x_n)$
	in which every consecutive triple has simplicial
	support.
	
	The augmented Koszul complex $K_\bullet(B)\to A$
	is a graded projective resolution of the left
	$B$-module $A$, compatible with the right
	$A$-action.
	Each term $K_q(B)$ is generated in internal
	degree $q$.
	In particular, $B$ is Koszul over $A$ for
	every field $\kk$.
\end{lemma}

\begin{proof}
	Write $e_x\in A$ for the vertex idempotents
	and $e_{xy}$ for the characteristic normalized
	one-form of the directed edge $(x,y)$.
	For $n\geq1$, the tensors
	\[
	e_{x_0x_1}\otimes_A\cdots\otimes_A
	e_{x_{n-1}x_n}
	\]
	associated with edge words form a basis of
	$M^{\otimes_A n}$, with left and right
	idempotents $e_{x_0}$ and $e_{x_n}$,
	respectively.
	
	The ideal $(R)$ is spanned by words containing
	a consecutive triple with nonsimplicial support.
	The remaining words therefore give the stated
	basis of $B$.
	Similarly, the intersections defining $W_q$
	are intersections of coordinate subspaces,
	so $W_q$ has a basis consisting of words in
	which every consecutive triple has nonsimplicial
	support.
	The conventions $B_0=W_0=A$ and $W_1=M$
	cover the cases of length zero and one.
	
	Each basis word of $W_q$ starting at $x$
	contributes a summand isomorphic to $Be_x$,
	with its generator in internal degree $q$,
	to $B\otimes_A W_q$.
	Since $Be_x$ is a direct summand of $B$,
	these modules are projective.
	The differential and augmentation preserve
	the terminal vertex idempotents and hence
	the right $A$-action.
	
	To prove exactness, fix an internal degree
	$n\geq1$ and an edge word
	\[
	w=(x_0,\ldots,x_n).
	\]
	A basis element of $K_q(B)_n$ associated
	with $w$ is specified by a cut at
	$t=n-q$.
	Every triple starting at $i\leq t-2$ must
	have simplicial support, while every triple
	starting at $i\geq t$ must have nonsimplicial
	support.
	
	Let $c$ be the first index of a triple with
	nonsimplicial support, with $c=n-1$ if there
	is none.
	Let $d$ be the last index of a triple with
	simplicial support, with $d=-1$ if there
	is none.
	The admissible cuts are precisely
	\[
	d+1\leq t\leq c+1.
	\]
	
	If this interval is nonempty, every triple
	with simplicial support precedes every triple
	with nonsimplicial support.
	Indeed, otherwise $c<d$ and no admissible
	cut exists.
	It follows that $d=c-1$, so there are exactly
	two admissible cuts, $c$ and $c+1$.
	For $n=1$, the same conventions give the
	cuts $0$ and $1$.
	
	The differential $d_K$ preserves the entire
	word and moves the cut from $t$ to $t+1$
	whenever the latter cut is admissible.
	Otherwise, the corresponding product in $B$
	vanishes, provided $q\geq1$.
	Thus the two admissible cuts are joined by
	the identity on their one-dimensional
	coefficient spaces.
	
	Consequently, in positive internal degree
	each word contributes either the zero complex
	or an exact two-term complex.
	In internal degree zero, the augmented complex
	reduces to
	\[
	A\xrightarrow{\id}A.
	\]
	Since the differential does not mix distinct
	words, this proves exactness of the entire
	augmented Koszul complex.
	
	The resolution is linear, and hence $B$ is
	Koszul over $A$.
	The argument is independent of the
	characteristic of $\kk$.
\end{proof}

We use the term ``Koszul'' in its usual sense
for graded associative algebras over a semisimple
degree-zero algebra: the augmentation module
admits a graded projective resolution whose
$q$th term is generated in internal degree $q$;
see~\cite[Definition~1.1.2]{BGS1996}.
In particular, Koszulity is a property of the
underlying graded algebra, independently of
its differential.

\begin{theorem}[Quadraticity and the geometry of maximal simplices]
	\label{sp:quadratic-koszul}
	Let $K$ be a finite simplicial complex over
	an arbitrary field $\kk$.
	The following conditions are equivalent:
	\begin{enumerate}
		\item any two distinct maximal simplices of $K$
		intersect in at most one vertex;
		
		\item the canonical map $B\to\Omega$ is an
		isomorphism of graded $A$-algebras;
		
		\item $\Omega$ is quadratic over $A$;
		
		\item $\Omega$ is Koszul over $A$;
		
		\item $G_r^\bullet(E)$ is acyclic for every
		$r\geq1$ and every coefficient family $E$.
	\end{enumerate}
	
	If condition~{\rm(1)} fails, a nonzero element
	of $\ker(B\to\Omega)$ can be constructed
	explicitly.
	Choose distinct maximal simplices $\Sigma$
	and $\Delta$ sharing an edge $\{u,v\}$.
	List the vertices of $\Sigma$ without repetitions,
	ending with $u,v$, and append any vertex
	$z\in\Delta\setminus\Sigma$.
	The resulting edge word represents a nonzero
	element of $B$ whose image in $\Omega$ is zero.
\end{theorem}
\begin{proof}
	By the product~\eqref{dif:aw}, multiplication
	of characteristic one-forms sends a tensor
	basis word $(x_0,\ldots,x_n)$ to the corresponding
	characteristic normalized form if its full support
	is a simplex, and to zero otherwise.
	Thus $I$ is spanned by the words with
	nonsimplicial full support.
	
	By Lemma~\ref{sp:quadratic-resolution}, the basis
	of $B$ consists of words in which every consecutive
	triple has simplicial support.
	The canonical map $B\to\Omega$ sends each such
	word either to the corresponding basis form
	or to zero.
	
	Assume condition~{\rm(1)}.
	Every edge belongs to a unique maximal simplex.
	For a basis word of $B$ of length at least two,
	each consecutive triple is supported in a maximal
	simplex.
	The maximal simplices containing successive
	triples share an edge and therefore coincide.
	Hence the entire word is supported in a single
	maximal simplex.
	Words of length zero or one already have
	simplicial support.
	
	It follows that distinct basis words of $B$
	are sent to distinct basis forms of $\Omega$.
	The canonical surjection $B\to\Omega$ is therefore
	injective, proving~{\rm(2)}.
	
	Conversely, suppose that two distinct maximal
	simplices $\Sigma$ and $\Delta$ share an edge
	$\{u,v\}$.
	Choose $z\in\Delta\setminus\Sigma$ and construct
	the word described in the statement.
	All its consecutive triples except the last
	are supported in $\Sigma$, while the last triple
	$(u,v,z)$ is supported in $\Delta$.
	Thus it represents a basis element of $B$.
	
	Its full support is $\Sigma\cup\{z\}$, which
	is not a simplex by maximality of $\Sigma$.
	Its image in $\Omega$ is therefore zero.
	This proves ${\rm(2)}\Rightarrow{\rm(1)}$
	and establishes the explicit assertion.
	
	Since $\Omega$ is generated over $A$ by
	$M=\Omega^1(K)$, quadraticity means precisely
	that $I$ is generated as a two-sided ideal
	by its degree-two component $R$.
	Thus ${\rm(2)}\Leftrightarrow{\rm(3)}$.
	
	Lemma~\ref{sp:quadratic-resolution} shows that
	$B$ is Koszul over $A$, which gives
	${\rm(2)}\Rightarrow{\rm(4)}$.
	The implication ${\rm(4)}\Rightarrow{\rm(3)}$
	follows from the standard result that a Koszul
	algebra with semisimple degree-zero algebra
	is quadratic~\cite[Corollary~2.3.3]{BGS1996}.
	
	Finally, the equivalence
	${\rm(1)}\Leftrightarrow{\rm(5)}$ is
	Theorem~\ref{sp:symbol-criterion}.
\end{proof}

All the preceding statements remain valid for
disconnected complexes, including those with
isolated vertices.
Edge words stay within connected components,
and isolated vertices contribute only
degree-zero summands to the graded algebras.
If $V=\varnothing$, the algebras and modules
involved are zero, and the assertions are
understood in this trivial sense.
For $\dim K\leq1$, the condition on intersections
of maximal simplices holds automatically.

The canonical surjection $B\to\Omega$ makes
$\Omega$ a right $B$-module.
Since the basis words of $W_q$ are precisely
the irreducible edge paths of length $q$,
Lemma~\ref{sp:irreducible-symbol} gives a natural
isomorphism
\[
Q^q(E)\simeq W_q\otimes_A E,
\]
where $E$ is regarded as the left $A$-module
of sections.
For $q=0$, this is the canonical identification
$Q^0(E)=E\simeq A\otimes_A E$.

Consequently, for $r\geq1$ and $0\leq p\leq r$,
we obtain a natural isomorphism of left
$A$-modules
\[
G_r^p(E)\simeq
\bigl(\Omega\otimes_B K_{r-p}(B)\bigr)_r
\otimes_A E.
\]
Here the subscript $r$ denotes internal degree:
the right-hand side identifies with
$\Omega^p\otimes_A W_{r-p}\otimes_A E$.

Under this identification, the differential
\[
d=\id_\Omega\otimes d_K\otimes\id_E
\]
moves the first edge of the terminal path
into the initial factor $\Omega$.
The resulting term is zero if the extended
initial word does not have simplicial support.

By~\eqref{dif:spencer-coordinates}, the symbol
differential corresponds to
\[
\delta_{\rm sym}^p=(-1)^{p+1}d.
\]
Multiplying the identification in degree $p$
by $(-1)^{p(p+1)/2}$ removes this sign.
Thus, after reindexing the homological degree
by $q=r-p$, the identification becomes an
isomorphism of cochain complexes.

% BEGIN ADDITION: degree-conventions-table
The degree conventions in this identification are summarized
in Table~\ref{tab:symbol-degrees}.
\begin{table}[tbp]
\centering
\small
\renewcommand{\arraystretch}{1.2}
\begin{tabular}{@{}c>{\raggedright\arraybackslash}p{.40\linewidth}>{\raggedright\arraybackslash}p{.40\linewidth}@{}}
\toprule
Index & Symbol complex & Resolution after extension of scalars\\
\midrule
$r$ & Total length of the edge word & Internal degree\\
$p$ & Form degree and cohomological degree & Degree of the initial factor $\Omega^p$\\
$q=r-p$ & Order of the terminal symbol $Q^q(E)$ & Homological degree of $K_q(B)$\\
\bottomrule
\end{tabular}
\caption{Degree conventions in the comparison between symbol
cohomology and graded Tor. The differential increases $p$ and
decreases $q$, while preserving $r=p+q$.}
\label{tab:symbol-degrees}
\end{table}
% END ADDITION: degree-conventions-table
\begin{theorem}[Symbol cohomology as graded Tor]
	\label{sp:symbol-tor}
	For every coefficient family $E$, every $r\geq1$,
	and $0\leq p\leq r$, there is an isomorphism
	of left $A$-modules, natural in $E$,
	\begin{equation}\label{sp:symbol-tor-formula}
		H^p(G_r(E))\simeq
		\Tor^B_{r-p}(\Omega,A)_r\otimes_A E.
	\end{equation}
	Here $\Omega$ is regarded as a right $B$-module
	via the canonical surjection $B\to\Omega$,
	and $A$ as a left $B$-module via the augmentation
	$B\to A$.
	The subscript $r$ denotes the internal
	homogeneous degree.
	
	The graded Tor group carries an
	$(\Omega,A)$-bimodule structure, whose left
	action is restricted to $A$ in
	\eqref{sp:symbol-tor-formula}.
	No flatness assumption on $\Omega$ as a
	right $B$-module is required.
\end{theorem}
\begin{proof}
	By Lemma~\ref{sp:quadratic-resolution},
	$K_\bullet(B)$ is a graded projective resolution
	of the left $B$-module $A$, compatible with
	the right $A$-action.
	Hence the homology of $\Omega\otimes_B K_\bullet(B)$
	is $\Tor^B_\bullet(\Omega,A)$ as a graded
	$(\Omega,A)$-bimodule.
	
	Since the differential preserves internal
	degree, taking homology commutes with passing
	to a homogeneous component.
	
	Fix an internal degree $r$ and put $q=r-p$.
	The identification established above gives
	\[
	G_r^p(E)\simeq
	\Omega^p\otimes_A W_q\otimes_A E
	\simeq
	\bigl(\Omega\otimes_B K_q(B)\bigr)_r
	\otimes_A E.
	\]
	Under this identification, the symbol
	differential is $(-1)^{p+1}$ times
	$\id_\Omega\otimes d_K\otimes\id_E$.
	Rescaling the identification in degree $p$
	by $a_p=(-1)^{p(p+1)/2}$ gives an isomorphism
	of complexes after reindexing $q=r-p$, since
	\[
	a_{p+1}(-1)^{p+1}=a_p.
	\]
	
	As $A=\kk^V$ is semisimple, the functor
	$-\otimes_A E$ is exact for every left
	$A$-module $E$, without any finite-dimensionality
	assumption.
	It therefore commutes with homology, giving
	\[
	\begin{aligned}
		H^p(G_r(E))
		&\simeq
		H_{r-p}\bigl((\Omega\otimes_B
		K_\bullet(B))_r\bigr)\otimes_A E\\
		&\simeq
		\Tor^B_{r-p}(\Omega,A)_r\otimes_A E.
	\end{aligned}
	\]
	All identifications are compatible with
	coefficient morphisms, so the resulting
	isomorphism is natural in $E$.
\end{proof}

Thus~\eqref{sp:symbol-cohomology} also provides
an explicit computation of the graded Tor groups.
For $x,z\in V$, let $\kk_{x,z}$ denote the
one-dimensional $A$-bimodule on which the left
and right actions are given by evaluation at
$x$ and $z$, respectively.

For $r\geq1$ and $0\leq q\leq r$, there is
an isomorphism of $A$-bimodules
\begin{equation}\label{sp:tor-word-formula}
	\Tor_q^B(\Omega,A)_r\simeq
	\bigoplus_{\substack{|w|=r\\
			h(w)=r-q,\ b(w)=r-q-1}}
	\kk_{x_0,x_r}.
\end{equation}
Indeed, taking $E=A$ in the word decomposition,
the left and right vertex actions correspond
to the initial and terminal vertices of each
word, respectively.
Since the index set is finite for fixed $r$,
the product in~\eqref{sp:symbol-cohomology}
can equally be written as a direct sum.

For positive internal degree $r$, these groups
vanish unless $1\leq q\leq r-2$.
In internal degree zero,
\[
\Tor_0^B(\Omega,A)_0\simeq A,\qquad
\Tor_q^B(\Omega,A)_0=0\quad(q>0).
\]

\begin{corollary}[The first higher relation and the first symbol obstruction]
	\label{sp:first-obstruction}
	Let
	\[
	L=\ker(B\to\Omega),\qquad
	B_+=\bigoplus_{n>0}B_n.
	\]
	There is a canonical isomorphism of graded
	$A$-bimodules
	\begin{equation}\label{sp:tor-first-relations}
		\Tor_1^B(\Omega,A)\simeq L/LB_+.
	\end{equation}
	
	Suppose that $L\ne0$, and let
	\[
	m=\min\{n:L_n\ne0\}.
	\]
	Then
	\[
	3\leq m\leq\dim K+1.
	\]
	For every coefficient family $E$, the symbol
	complexes $G_r(E)$ are acyclic for $1\leq r<m$,
	and there are isomorphisms
	\begin{equation}\label{sp:first-symbol-degree}
		H^p(G_m(E))\simeq
		\begin{cases}
			L_m\otimes_A E,&p=m-1,\\
			0,&p\ne m-1.
		\end{cases}
	\end{equation}
	In particular, $m$ is the smallest order
	at which the symbol complex with coefficients
	in the regular module $A$ fails to be acyclic.
	
	Moreover, $\Omega$ is flat as a right
	$B$-module if and only if $L=0$, or equivalently,
	if and only if the conditions of
	Theorem~\ref{sp:quadratic-koszul} hold.
\end{corollary}
\begin{proof}
	Apply $-\otimes_B A$ to the exact sequence
	of graded right $B$-modules
	\[
	0\longrightarrow L\longrightarrow B
	\longrightarrow\Omega\longrightarrow0.
	\]
	Since $B$ is free as a right $B$-module,
	the associated long exact Tor sequence identifies
	$\Tor_1^B(\Omega,A)$ with the kernel of
	\[
	L/LB_+\longrightarrow B/B_+=A.
	\]
	This map is zero because $L\subseteq B_+$.
	We thus obtain~\eqref{sp:tor-first-relations},
	with both $A$-actions preserved.
	
	The canonical map $B\to\Omega$ is an isomorphism
	in degrees zero, one and two, so $m\geq3$.
	If $L\ne0$, Theorem~\ref{sp:quadratic-koszul}
	provides a nonzero kernel word of length
	$|\Sigma|\leq\dim K+1$, giving the upper bound.
	
	Consider the complex
	\[
	C_\bullet=\Omega\otimes_B K_\bullet(B).
	\]
	For $1\leq r<m$, the canonical map
	\[
	K_\bullet(B)_r\longrightarrow(C_\bullet)_r
	\]
	is an isomorphism of complexes, since
	$B_p\to\Omega^p$ is an isomorphism for $p\leq r$.
	By Lemma~\ref{sp:quadratic-resolution},
	$(C_\bullet)_r$ therefore has zero homology.
	
	In internal degree $m$, the same map is an
	isomorphism in every positive homological degree,
	whereas in degree zero it is the quotient map
	$B_m\to B_m/L_m$.
	We thus have a short exact sequence of complexes
	\[
	0\longrightarrow L_m[0]
	\longrightarrow K_\bullet(B)_m
	\longrightarrow(C_\bullet)_m
	\longrightarrow0,
	\]
	where $L_m[0]$ denotes the complex concentrated
	in homological degree zero.
	
	Since $K_\bullet(B)_m$ is exact, the associated
	long exact homology sequence gives canonical
	isomorphisms
	\[
	H_q((C_\bullet)_m)\simeq
	\begin{cases}
		L_m,&q=1,\\
		0,&q\ne1.
	\end{cases}
	\]
	Applying Theorem~\ref{sp:symbol-tor} with
	$p=m-q$ gives~\eqref{sp:first-symbol-degree},
	as well as acyclicity of $G_r(E)$ for $1\leq r<m$.
	
	Finally, if $L\ne0$, its first nonzero homogeneous
	component $L_m$ survives in $L/LB_+$, since
	multiplication by $B_+$ strictly increases degree.
	By~\eqref{sp:tor-first-relations},
	\[
	\Tor_1^B(\Omega,A)\ne0,
	\]
	so $\Omega$ is not flat as a right $B$-module.
	Conversely, if $L=0$, then $\Omega\simeq B$
	is free as a right $B$-module and hence flat.
\end{proof}

The quotient $L/LB_+$ describes the indecomposable
relations in $L$ as a right $B$-module.
To obtain the indecomposable two-sided relations,
one must also quotient by $B_+L$.
More precisely, there is an isomorphism of
graded $A$-bimodules
\[
A\otimes_B\Tor_1^B(\Omega,A)
\simeq L/(B_+L+LB_+).
\]
Here $A$ is a right $B$-module via the augmentation,
and the left $B$-action on Tor is induced by its
left $\Omega$-action through $B\to\Omega$.
The right $A$-action is retained.

Although these two quotients may differ in higher
degrees, their components in the first nonzero
degree $m$ both identify with $L_m$, since
\[
(B_+L)_m=(LB_+)_m=0.
\]

The upper bound in
Corollary~\ref{sp:first-obstruction} is sharp.
Indeed, let $K=\partial\Delta^{d+1}$ with $d\geq2$.
Every nonempty set of at most $d+1$ vertices
is a simplex.
In particular, every consecutive vertex triple
of an edge word has simplicial support, so
$B=T_A(M)$.

The shortest words that vanish in $\Omega$
are precisely those listing all $d+2$ vertices
without repetitions.
Consequently, $m=d+1$, and $L_m$ has a basis
indexed by the $(d+2)!$ permutations of these
vertices.

For the boundary of a tetrahedron, this gives
\[
H^2(G_3(A))\simeq L_3\simeq\kk^{24}
\]
as vector spaces.
The left and right $A$-actions are determined
by the initial and terminal vertices of the
basis words.

As Example~\ref{dif:nonexactness} shows, this symbol
group maps isomorphically to $H^2(\Sp_3(A))$ for the
tetrahedral boundary. The higher-order Spencer groups
$H^2(\Sp_r(A))$, $r\geq4$, are instead isomorphic to $\kk^4$.
Both the symbol obstruction and the Spencer cohomology
occur despite the surjectivity of all jet projections.

The monomial case belongs to the classical theory
of Koszul resolutions~\cite[\S5]{Priddy1970}.
In our setting, the submodules intersected in
the definition of $W_q$ are spanned by subsets
of a common word basis and therefore generate
a distributive lattice.
The distributivity criterion in
\cite[\S2.6]{BGS1996} thus also shows that
$B$ is Koszul.
Lemma~\ref{sp:quadratic-resolution} provides
a direct proof adapted to our description
of symbol complexes.

However, exactness of $K_\bullet(B)\to A$
need not be preserved by the functor
$\Omega\otimes_B-$.
Indeed, by Corollary~\ref{sp:first-obstruction},
$\Omega$ is flat as a right $B$-module precisely
when $B\to\Omega$ is an isomorphism.
After taking the internal degree-$r$ component,
tensoring over $A$ with $E$, and applying the
reindexing and sign adjustment described above,
the resulting complex is identified with the
symbol complex $G_r(E)$, whose cohomology is
computed explicitly in~\eqref{sp:symbol-cohomology}.

Anick's resolutions for monomial
algebras~\cite[Theorem~1.4 and Lemma~3.3]{Anick1986}
and Bardzell's construction of associated
paths~\cite[\S\S3--4]{Bardzell1997}
provide a general context for our description
by words.

Bardzell's resolution theorem
\cite[Theorem~4.1]{Bardzell1997} assumes
that the defining ideal is admissible, that is,
$J^N\subseteq I'\subseteq J^2$ for some $N\geq2$,
where $J$ is the arrow ideal.
If $K$ contains an edge, words alternating
along that edge survive in both $\Omega$
and $B$ in every degree.
Neither of their defining ideals is therefore
admissible.
Moreover, the passage from bimodule resolutions
to resolutions of one-sided modules described
by Bardzell concerns modules over the same
algebra, whereas our construction involves
a further extension of scalars along $B\to\Omega$.

A related connection between magnitude homology,
path cohomology and Koszul algebras is developed
by Ivanov and Mukoseev
in~\cite[Theorems~5.4 and~6.5]{IvanovMukoseev2026}.
Their path-cochain algebra is defined by
quadratic relations given by sums of two-step
paths between vertices at directed distance two,
rather than by individual words with nonsimplicial
support.

For example, let $K=\partial\Delta^2$.
The degree-two component of $\Omega$ has
a basis consisting of the six backtracking
words $(x,y,x)$.
By contrast, for the complete bidirected graph
on the same three vertices, the defining ideal
in~\cite[Theorem~5.4]{IvanovMukoseev2026}
is zero, since there are no vertex pairs
at distance two.
The corresponding path-cochain algebra has
twelve basis words in degree two.

Thus the two constructions yield different
algebras even for the same underlying
one-skeleton.
The geometric criterion of
Theorem~\ref{sp:symbol-criterion} and the
cohomology formula~\eqref{sp:symbol-cohomology}
follow from the direct decomposition by words,
which takes into account the simplicial
support of each initial sequence.

\section{Connections and curvature}
\label{con:section}

We now return to splittings of the first jet sequence and study when
their iterates are holonomic. Curvature gives the obstruction at
second order; its vanishing leads to compatible splittings at all
orders and to representations of the fundamental groupoid.
The arguments use the first and second jet structures from
Section~\ref{dif:section} and do not require the vanishing of
positive-degree Spencer cohomology.

\subsection{Splittings and parallel transport}

Throughout this section, $K$ is finite and $A=\kk^V$. We identify
families with their modules of sections through
$\Fam_\kk(V)\simeq\Mod(A)$.

\begin{definition}\label{con:connection-definition}
	A \emph{connection} on $E$ is a morphism
	$\sigma:E\to\J^1E$ in $\Fam_\kk(V)$ such that
	$\epsilon_E\sigma=\id_E$.
	Its covariant derivative is the unique $\kk$-linear map
	$\nabla_\sigma:E\to\Omega^1\otimes_AE$ satisfying
	\[
	i_E\nabla_\sigma=j^1-\sigma.
	\]
\end{definition}

The covariant derivative is well defined because
$\epsilon_E(j^1-\sigma)=0$ and $i_E$ identifies
$\Omega^1\otimes_AE$ with $\ker\epsilon_E$.
Thus $\sigma$ is an $A$-linear splitting of the first jet sequence:
\[
\begin{tikzcd}[column sep=large]
	0\arrow[r]&
	\Omega^1\otimes_AE\arrow[r,hook,"i_E"]&
	\J^1E\arrow[r,two heads,"\epsilon_E"]&
	E\arrow[l,bend left=38,"\sigma"]\arrow[r]&0.
\end{tikzcd}
\]
The canonical prolongation $j^1$ is generally only $\kk$-linear.
The description of connections by splittings is standard in smooth
geometry~\cite[\S2.7]{KockSGM} and in noncommutative differential
calculus~\cite[Proposition~4.10]{FMW}. For our calculus, it gives
the following transport maps.

\begin{proposition}\label{con:splittings}
	Connections on $E$ correspond to arbitrary linear maps
	$P_{xy}:E_x\to E_y$ on directed edges, with
	\begin{equation}\label{con:splitting-formula}
		\sigma_x(v)=\bigl(v,(P_{xy}v)_{y\sim x}\bigr),
		\qquad
		(\nabla_Ps)_{xy}=s_y-P_{xy}s_x.
	\end{equation}
	Equivalently, they correspond to $\kk$-linear operators
	$\nabla:E\to\Omega^1\otimes_AE$ satisfying
	\[
	\nabla(fs)=f\nabla s+df\otimes s,\qquad f\in A.
	\]
	The set of connections is an affine space over
	$\Hom_A(E,\Omega^1\otimes_AE)$: if
	$\sigma'=\sigma+i_Ea$, then
	$\nabla_{\sigma'}=\nabla_\sigma-a$.
	A morphism of families $T:E\to E'$ intertwines the splittings
	if and only if
	$T_yP_{xy}=P'_{xy}T_x$ on every edge.
\end{proposition}

\begin{proof}
	The map
	\[
	(\J^1E)_x=E_x\times\prod_{y\sim x}E_y\longrightarrow E_x
	\]
	selects the first factor, so the remaining components of a
	splitting are arbitrary. Subtracting them from
	$(j^1s)_x=(s_x,(s_y)_y)$ gives
	\eqref{con:splitting-formula}. The Leibniz rule follows from
	\[
	f_x(s_y-P_{xy}s_x)+(f_y-f_x)s_y
	=f_ys_y-P_{xy}(f_xs_x).
	\]
	Conversely, if $\nabla$ satisfies this rule, then
	$j^1-i_E\nabla$ is $A$-linear and splits $\epsilon_E$.
	The difference of two splittings factors uniquely through $i_E$,
	which gives the affine description. The set is nonempty:
	one may take $P_{xy}=0$ on every edge.
	Finally, the identity $\J^1(T)\sigma=\sigma'T$ is precisely
	the stated condition on the transport maps.
\end{proof}

Write $\mathsf{Conn}(K)$ for the category of connections with
these morphisms. Thus a morphism is given by a commutative square
in $\Fam_\kk(V)$:
\[
\begin{tikzcd}
	E\arrow[r,"\sigma"]\arrow[d,"T"']&
	\J^1E\arrow[d,"\J^1T"]\\
	E'\arrow[r,"\sigma'"']&\J^1E'.
\end{tikzcd}
\]
By naturality of $j^1$ and $i$, the same condition can be written
as $(\id\otimes T)\nabla_\sigma=\nabla_{\sigma'}T$.

The splitting condition does not require invertible transports.
For finite-dimensional real or complex fibers, the connections
of Berwick-Evans--Hirani--Schubel~\cite[Definition~3.1]{BEHS}
satisfy the additional reciprocity conditions
\begin{equation}\label{con:reciprocity}
	P_{yx}P_{xy}=\id_{E_x},\qquad
	P_{xy}P_{yx}=\id_{E_y}.
\end{equation}
These make adjacent fibers isomorphic, so the rank is constant
on each connected component. Conversely, for fibers of constant
rank, a choice of bases supplies mutually inverse transports.
A family of automorphisms $g=(g_x)$ acts by
\begin{equation}\label{con:gauge}
	P'_{xy}=g_yP_{xy}g_x^{-1},\qquad
	\nabla_{P'}(gs)_{xy}=g_y(\nabla_Ps)_{xy}.
\end{equation}
If the fibers carry inner products, one may also require the
transports to be orthogonal over $\RR$ or unitary over $\CC$.

\subsection{Curvature and second-order holonomicity}

Iterating a splitting gives an $A$-linear morphism
$\Sigma=\J^1(\sigma)\sigma:E\to\J^1\J^1E$.
Naturality of the counit gives
\[
\epsilon_{\J^1E}\Sigma
=\sigma\epsilon_E\sigma=\sigma,
\qquad
\J^1(\epsilon_E)\Sigma
=\J^1(\epsilon_E\sigma)\sigma=\sigma.
\]
Hence $\Sigma$ factors uniquely through the equalizer
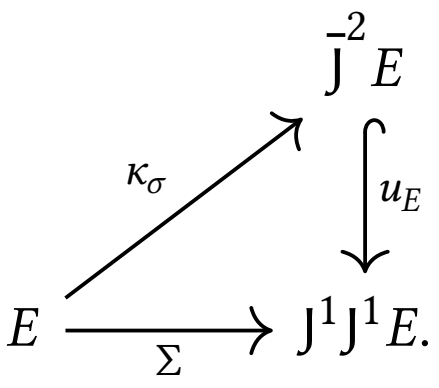
\eqref{dif:semiholonomic}:
\[
\begin{tikzcd}[column sep=large,row sep=large]
	&\overline\J^2E\arrow[d,hook,"u_E"]\\
	E\arrow[ur,"\kappa_\sigma"]\arrow[r,"\Sigma"']&
	\J^1\J^1E.
\end{tikzcd}
\]
This factorization exists for every connection.

\begin{definition}\label{con:obstruction-definition}
	The \emph{curvature} of $\sigma$ is the $A$-linear morphism
	\begin{equation}\label{con:obstruction}
		R_\sigma=C_E\kappa_\sigma:
		E\longrightarrow\Omega^2\otimes_AE,
	\end{equation}
	where $C_E:\overline\J^2E\to\Omega^2\otimes_AE$ is the
	operator of Proposition~\ref{dif:quadratic}.
\end{definition}

Since $\bar\delta_{1,1}:\J^2E\hookrightarrow\overline\J^2E$
is the kernel of $C_E$, the diagram
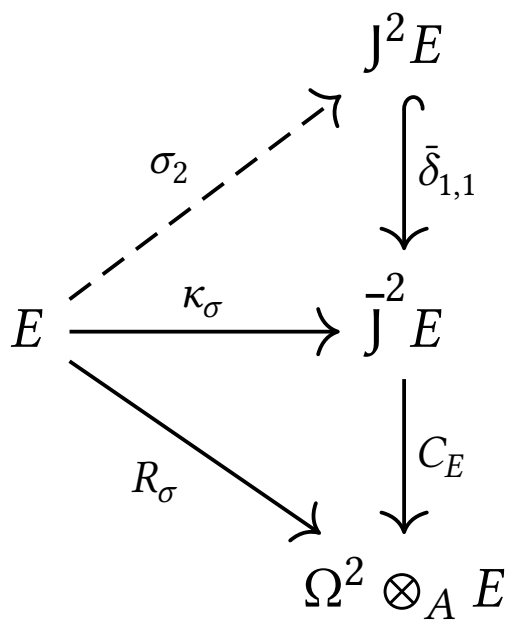
\[
\begin{tikzcd}[column sep=large,row sep=large]
	&\J^2E\arrow[d,hook,"\bar\delta_{1,1}"]\\
	E\arrow[ur,dashed,"\sigma_2"]\arrow[r,"\kappa_\sigma"]
	\arrow[dr,"R_\sigma"']&
	\overline\J^2E\arrow[d,"C_E"]\\
	&\Omega^2\otimes_AE
\end{tikzcd}
\]
admits the dashed factorization precisely when $R_\sigma=0$,
and this factorization is unique.

Set $P_{xx}=\id_{E_x}$. For $(x,y,z)\in S(K)_2$, put
\begin{equation}\label{con:defect}
	D_{xyz}=P_{xz}-P_{yz}P_{xy}:E_x\longrightarrow E_z.
\end{equation}
In particular, $D_{xyx}=\id-P_{yx}P_{xy}$, while
$D_{xyz}=0$ whenever two consecutive vertices coincide.

\begin{theorem}\label{con:curvature}
	The iterated splitting $\Sigma=\J^1(\sigma)\sigma$ takes values
	in $\overline\J^2E$, and its curvature is given by
	\begin{equation}\label{con:curvature-jet}
		(R_\sigma)_{xyz}(v)=D_{xyz}v,\qquad v\in E_x.
	\end{equation}
	The morphism $\Sigma$ factors through $\delta_{1,1}$ if and
	only if the transport maps satisfy \eqref{con:reciprocity}
	and $D=0$ on every filled triangle.
	The resulting map $\sigma_2:E\to\J^2E$ satisfies
	\[
	\pi^{2,1}\sigma_2=\sigma,\qquad
	\pi^{2,0}\sigma_2=\id_E.
	\]
	Under the transformation \eqref{con:gauge}, curvature changes by
	$D'_{xyz}=g_zD_{xyz}g_x^{-1}$.
\end{theorem}

\begin{proof}
	The semiholonomic factorization was established above.
	For $v\in E_x$, the coordinate of $\Sigma(v)$ on
	$x\to y\to z$ is $P_{yz}P_{xy}v$, while the coordinate on
	$x\to z\to z$ is $P_{xz}v$.
	Formula~\eqref{dif:quadratic-coordinates} therefore gives
	\eqref{con:curvature-jet}.
	Vanishing on the backtracks $(x,y,x)$ and $(y,x,y)$ is
	equivalent to reciprocity. On a triple of distinct vertices,
	it says $P_{yz}P_{xy}=P_{xz}$.
	Proposition~\ref{dif:quadratic} now gives the factorization
	criterion.
	
	Applying $\epsilon_{\J^1E}$ to
	$\delta_{1,1}\sigma_2=\Sigma$ gives
	$\pi^{2,1}\sigma_2=\sigma$; applying $\epsilon_E$ once more
	gives $\pi^{2,0}\sigma_2=\id_E$.
	The transformation law follows by substituting
	\eqref{con:gauge} into \eqref{con:defect}.
\end{proof}
% BEGIN ADDITION: curvature-figure
Figure~\ref{fig:curvature-paths} displays the triangle and
backtrack components of the defect, corresponding to the two
elementary path relations.
\begin{figure}[tbp]
\centering
\definecolor{jetblue}{RGB}{35,87,137}
\definecolor{jetrust}{RGB}{166,83,43}
\definecolor{jetgray}{RGB}{90,96,103}
\begin{minipage}[t]{7.1cm}
\centering
\textbf{Triangle}\par\smallskip
\begin{tikzpicture}[
  x=1cm,y=1cm,font=\small,
  direct/.style={draw=jetblue,line width=1pt,
    -{Stealth[length=2.2mm,width=1.6mm]},
    shorten <=2.5pt,shorten >=2.5pt},
  composite/.style={draw=jetrust,dashed,line width=1pt,
    -{Stealth[length=2.2mm,width=1.6mm]},
    shorten <=2.5pt,shorten >=2.5pt},
  vertex/.style={circle,fill=black,inner sep=1.6pt}]
  \path[use as bounding box] (-3,-1.65) rectangle (3,1.65);
  \coordinate (x) at (-1.8,-.9);
  \coordinate (y) at (0,.95);
  \coordinate (z) at (1.8,-.9);
  \fill[jetgray!12] (x)--(y)--(z)--cycle;
  \draw[direct] (x)--node[below=4pt] {$P_{xz}$}(z);
  \draw[composite] (x)--node[left=4pt] {$P_{xy}$}(y);
  \draw[composite] (y)--node[right=4pt] {$P_{yz}$}(z);
  \node[vertex,label=left:$x$] at (x) {};
  \node[vertex,label=above:$y$] at (y) {};
  \node[vertex,label=right:$z$] at (z) {};
\end{tikzpicture}\par
\[
 D_{xyz}=P_{xz}-P_{yz}P_{xy}:
 E_x\longrightarrow E_z.
\]
\end{minipage}\hspace{.3cm}%
\begin{minipage}[t]{7.1cm}
\centering
\textbf{Backtracks}\par\smallskip
\begin{tikzpicture}[
  x=1cm,y=1cm,font=\small,
  forward/.style={draw=jetblue,line width=1pt,
    -{Stealth[length=2.2mm,width=1.6mm]},
    shorten <=2.5pt,shorten >=2.5pt},
  backward/.style={draw=jetrust,dashed,line width=1pt,
    -{Stealth[length=2.2mm,width=1.6mm]},
    shorten <=2.5pt,shorten >=2.5pt},
  vertex/.style={circle,fill=black,inner sep=1.6pt}]
  \path[use as bounding box] (-3,-1.65) rectangle (3,1.65);
  \coordinate (x) at (-1.7,0);
  \coordinate (y) at (1.7,0);
  \draw[jetgray!55,line width=.45pt] (x)--(y);
  \draw[forward] (x) to[bend left=27]
    node[above=4pt] {$P_{xy}$} (y);
  \draw[backward] (y) to[bend left=27]
    node[below=4pt] {$P_{yx}$} (x);
  \node[vertex,label=left:$x$] at (x) {};
  \node[vertex,label=right:$y$] at (y) {};
\end{tikzpicture}\par
\[
 \begin{aligned}
 D_{xyx}&=I_{E_x}-P_{yx}P_{xy},\\
 D_{yxy}&=I_{E_y}-P_{xy}P_{yx}.
 \end{aligned}
\]
\end{minipage}
\caption{Curvature compares transport along a two-step path with
transport along its elementary reduction. On a filled triangle,
the two routes need not give the same map. The two backtrack
components vanish precisely when the edge transports are mutually
inverse. For a general connection, these defects may be nonzero.}
\label{fig:curvature-paths}
\end{figure}
% END ADDITION: curvature-figure

The relation between curvature and the iterated first splitting
has its smooth counterpart in~\cite[\S2.7]{KockSGM}.
For $C^1=\sigma$, our curvature also agrees with
\cite[Definition~4.6 and Propositions~4.8--4.9]{Higher}.
Indeed, the second component of the obstruction operator in
Theorem~\ref{dif:fmw} is $-\widetilde C_E$, so the convention
of that source gives
\[
R_{C^1}=\widetilde C_E\Sigma=C_E\kappa_\sigma=R_\sigma.
\]

The splittings constructed below have source $E$:
\[
\sigma_r:E\longrightarrow\J^rE,\qquad
\pi^{r,0}\sigma_r=\id_E.
\]
They differ from the higher connections of~\cite{Higher},
which split the adjacent-order projections:
\[
C^r:\J^{r-1}_{\mathrm{FMW}}E\longrightarrow
\J^r_{\mathrm{FMW}}E,\qquad
\pi^{r,r-1}_{\mathrm{FMW}}C^r
=\id_{\J^{r-1}_{\mathrm{FMW}}E}.
\]
The two notions agree at $r=1$. At order two, $\sigma_2$
lifts $\sigma$ through $\pi^{2,1}$. A splitting of $\pi^{2,1}$
on all of $\J^1E$ is a separate requirement.

A connection is \emph{flat} if $R_\sigma=0$.
For reciprocal transports, the backtrack components already
vanish, and flatness is determined by the filled triangles.
Writing
$H_{xyz}=P_{zx}P_{yz}P_{xy}\in\GL(E_x)$, we have
\[
P_{zx}D_{xyz}=I-H_{xyz}.
\]

Invertibility of the individual directed maps is weaker than
reciprocity. On a single edge $x-y$, take
$E_x=E_y=\kk^2$, $P_{xy}=I$ and $P_{yx}=I+N$, where
$N\ne0$ and $N^2=0$. Both maps are invertible over every field,
since $(I+N)^{-1}=I-N$, but $D_{xyx}=-N\ne0$.
Here curvature is detected entirely by backtracks.

\subsection{The covariant differential and the Bianchi identity}

Set $\Omega^p(K;E)=\Omega^p(K)\otimes_AE$.
The covariant derivative extends to a $\kk$-linear operator
of degree one by
\begin{equation}\label{con:covariant-leibniz}
	d_P(\omega\otimes s)
	=d\omega\otimes s+(-1)^p\omega\wedge\nabla_Ps,
	\qquad \omega\in\Omega^p(K).
\end{equation}
The Leibniz rules for $d$ and $\nabla_P$ show that the values
on $\omega a\otimes s$ and $\omega\otimes as$ agree.
This formula therefore defines $d_P$ on the tensor product.
Since $\alpha_{x_0\ldots x_p}\in E_{x_p}$, its coordinate
expression is
\begin{align}\label{con:covariant-d}
	(d_P\alpha)_{x_0\ldots x_{p+1}}
	={}&\sum_{i=0}^{p}(-1)^i
	\alpha_{x_0\ldots\widehat{x_i}\ldots x_{p+1}}\notag\\
	&+(-1)^{p+1}P_{x_px_{p+1}}\alpha_{x_0\ldots x_p}.
\end{align}
Adjacent repetitions give cancelling terms, including at the
last vertex because $P_{xx}=I$, so normalization is preserved.
In degree zero, $d_P=\nabla_P$.

Curvature and the Bianchi identity for discrete differential
calculi are discussed in~\cite[\S IV]{DMH}. In the present
calculus they take the following form.

\begin{theorem}\label{con:square-bianchi}
	For arbitrary directed linear transport maps,
	\begin{equation}\label{con:square}
		(d_P^2\alpha)_{x_0\ldots x_{p+2}}
		=D_{x_px_{p+1}x_{p+2}}\alpha_{x_0\ldots x_p},
	\end{equation}
	and, for $(x,y,z,w)\in S(K)_3$,
	\begin{equation}\label{con:bianchi}
		D_{yzw}P_{xy}-D_{xzw}+D_{xyw}-P_{zw}D_{xyz}=0.
	\end{equation}
	The sequence $(\Omega^\bullet(K;E),d_P)$ is a cochain complex
	if and only if $\J^1(\sigma)\sigma$ takes values in holonomic
	second jets.
\end{theorem}

\begin{proof}
	Apply \eqref{con:covariant-d} twice.
	The terms deleting two vertices cancel in pairs, as do the
	terms involving one deletion and one terminal transport.
	The remaining expression is
	\[
	\bigl(P_{x_px_{p+2}}
	-P_{x_{p+1}x_{p+2}}P_{x_px_{p+1}}\bigr)
	\alpha_{x_0\ldots x_p},
	\]
	which proves \eqref{con:square}.
	Substituting \eqref{con:defect} into the left-hand side of
	\eqref{con:bianchi} gives
	\begin{align*}
		&(P_{yw}-P_{zw}P_{yz})P_{xy}-P_{xw}+P_{zw}P_{xz}\\
		&\qquad+P_{xw}-P_{yw}P_{xy}
		-P_{zw}(P_{xz}-P_{yz}P_{xy})=0.
	\end{align*}
	Thus $D=0$ implies $d_P^2=0$ in every degree.
	Conversely, applying \eqref{con:square} in degree zero to
	sections with arbitrary value at $x$ shows that $d_P^2=0$
	implies $D_{xyz}=0$. The last assertion follows from
	Theorem~\ref{con:curvature}.
\end{proof}

In particular, $d_P^2s=R_\sigma s$: curvature defined by jet
factorization is also the square of the covariant derivative.
Neither \eqref{con:square} nor \eqref{con:bianchi} requires
invertible transport maps.

For a normalized family of linear maps
$B_{x_0\ldots x_p}:E_{x_0}\to E_{x_p}$ on $S(K)_p$, set
\begin{align*}
	(d_P^{\Hom}B)_{x_0\ldots x_{p+1}}
	={}&B_{x_1\ldots x_{p+1}}P_{x_0x_1}\\
	&+\sum_{i=1}^{p}(-1)^i
	B_{x_0\ldots\widehat{x_i}\ldots x_{p+1}}\\
	&+(-1)^{p+1}P_{x_px_{p+1}}B_{x_0\ldots x_p}.
\end{align*}
Cancellation of adjacent terms again shows that this formula
preserves normalization. The Bianchi identity is then
$d_P^{\Hom}D=0$.
Its coordinate expression holds whenever the displayed
transports are defined; it belongs to our calculus when
the vertices have simplicial support.

For reciprocal transports between finite-dimensional real or
complex fibers, these formulas can be compared with the
conventions of Schubel~\cite[\S5.1]{Schubel2018} and
Berwick-Evans--Hirani--Schubel~\cite[\S\S4--5]{BEHS}.
Those conventions place coefficients in the initial fiber.
Set $U_{ij}=P_{ji}$ and define
\[
(R_p\alpha)_{i_0\ldots i_p}
=(-1)^{p(p+1)/2}\alpha_{i_p\ldots i_0}\in E_{i_0}.
\]
Then $R_{p+1}d_P=d_U R_p$, where
\[
(d_U\beta)_{i_0\ldots i_{p+1}}
=U_{i_0i_1}\beta_{i_1\ldots i_{p+1}}
+\sum_{a=1}^{p+1}(-1)^a
\beta_{i_0\ldots\widehat{i_a}\ldots i_{p+1}}.
\]
Reversal turns the terminal transport into the initial one,
and the signs agree because
\[
(-1)^{(p+1)(p+2)/2}
=(-1)^{p+1}(-1)^{p(p+1)/2}.
\]
Restricting to strictly monotone sequences gives the formulas
in those sources, with the opposite vertex order and curvature
\[
F^{\mathrm{Sch}}_{ijk}=F^{\mathrm{BEHS}}_{ijk}
=U_{ij}U_{jk}-U_{ik}
=-D_{kji}:E_k\longrightarrow E_i.
\]
This is a comparison of coordinate formulas on ordered simplices;
the cochain spaces and products remain those of their respective
calculi. In the presence of curvature, moving coefficients to
the initial fiber without reversing the sequence need not
intertwine the differentials.

\subsection{Flatness and representations of the fundamental groupoid}

For an edge path $\gamma=(x_0,\ldots,x_m)$, write
\[
T_\gamma=P_{x_{m-1}x_m}\cdots P_{x_0x_1},
\qquad T_{\id_x}=\id_{E_x}.
\]
Recall that $\gamma\lambda$ traverses $\gamma$ first and then
$\lambda$, whereas the rightmost factor in a product of linear maps
acts first. Thus $T_{\gamma\lambda}=T_\lambda T_\gamma$.

Flat parallel transport describes a local system as a representation
of the fundamental groupoid. The corresponding discrete construction
for finite-dimensional real or complex fibers is treated
in~\cite[\S6]{BEHS}. We now relate this description to the splittings
of the jet projections and the comonad $\J^\infty$.

\begin{proposition}\label{con:flat-representations}
	For a splitting $\sigma:E\to\J^1E$, the following conditions are
	equivalent:
	\begin{enumerate}
		\item $\J^1(\sigma)\sigma$ factors through
		$\delta_{1,1}:\J^2E\hookrightarrow\J^1\J^1E$;
		\item the transport maps are mutually inverse and $D=0$ on filled
		triangles;
		\item for every $r\ge1$, the iterated splitting
		$(\J^1)^{r-1}(\sigma)\cdots\J^1(\sigma)\sigma$
		factors through $\iota_r$ as $\iota_r\sigma_r$. With
		$\sigma_0=\id_E$, these maps satisfy
		\[
		\pi^{r,m}\sigma_r=\sigma_m,\qquad
		\delta_{r,s}\sigma_{r+s}=\J^r(\sigma_s)\sigma_r;
		\]
		these are the coherence conditions of~\eqref{cat:coherent-coalgebra};
		\item the transport maps extend to a functor
		$\Pi(K)\to\Vect_\kk$ taking the value $E_x$ at each vertex;
		\item there is a coalgebra $\sigma_\infty:E\to\J^\infty E$ for
		the comonad of Theorem~\ref{cat:infinite} whose first projection is
		$\sigma$.
	\end{enumerate}
\end{proposition}

\begin{proof}
	Theorem~\ref{con:curvature} proves the equivalence of the first two
	conditions. Under the second condition, deleting a backtrack or
	contracting a triangle leaves $T_\gamma$ unchanged. Hence
	\[
	\sigma_{r,x}(v)([\gamma]_r)=T_\gamma v,
	\qquad v\in E_x,
	\]
	is well defined for every $r$. Its coordinates in $(\J^1)^rE$ are
	the successive edge transports, so it factors the iterated splitting
	through $\iota_r$. The identity-path coordinate is $v$, and therefore
	$\pi^{r,0}\sigma_r=\id_E$. Reduction of order evaluates the same
	transport product, giving $\pi^{r,m}\sigma_r=\sigma_m$; the identity
	$T_{\gamma\lambda}=T_\lambda T_\gamma$ gives compatibility with
	$\delta_{r,s}$. Conversely, the third condition gives the first at
	$r=2$.
	
	The same invariance without a length bound defines a functor on
	$\Pi(K)$. Conversely, such a functor respects inverse arrows and
	triangle relations, proving the equivalence with the fourth condition.
	Theorem~\ref{cat:representations} identifies these functors with
	$\J^\infty$-coalgebras. In coordinates, the coaction is
	\[
	\sigma_{\infty,x}(v)([\gamma])=T_\gamma v.
	\]
	Its counit and coassociativity identities are precisely
	$T_{\id_x}=\id_{E_x}$ and
	$T_{\gamma\lambda}=T_\lambda T_\gamma$.
\end{proof}

The compatible family $(\sigma_r)_{r\ge0}$ and the coaction
$\sigma_\infty$ are uniquely determined by $\sigma$: every path
acts by successive edge transports. Their composition identities are
expressed by the following commutative squares in $\Fam_\kk(V)$:
\[
\begin{tikzcd}[column sep=large]
	E\ar[r,"\sigma_{r+s}"]\ar[d,"\sigma_r"']&
	\J^{r+s}E\ar[d,"\delta_{r,s}"]\\
	\J^rE\ar[r,"\J^r(\sigma_s)"']&\J^r\J^sE,
\end{tikzcd}
\qquad
\begin{tikzcd}
	E\ar[r,"\sigma_\infty"]\ar[d,"\sigma_\infty"']&
	\J^\infty E\ar[d,"\Delta_E"]\\
	\J^\infty E\ar[r,"\J^\infty(\sigma_\infty)"']&
	\J^\infty\J^\infty E.
\end{tikzcd}
\]
Both squares express $T_{\gamma\lambda}v=T_\lambda T_\gamma v$,
with bounded path lengths in the first and no length bound in the
second. The coalgebra belongs to the infinite-order comonad; an
individual splitting $\sigma_r$ does not give a comonad structure
on $\J^r$.

A flat connection also gives a comparison with the Spencer complex.
Define the $A$-linear maps
\[
\Sigma_r^p=\id\otimes\sigma_{r-p}:
\Omega^p(K;E)\longrightarrow\Sp_r^p(E),\qquad 0\le p\le r,
\]
and put $\Sigma_r^p=0$ for $p>r$. For $p<r$, they satisfy
\begin{equation}\label{con:spencer-comparison}
	S_r^p\Sigma_r^p=\Sigma_r^{p+1}d_P.
\end{equation}
Indeed, evaluate both sides on an initial sequence
$(x_0,\ldots,x_{p+1})$ with simplicial support and a terminal path
$\gamma:x_{p+1}\to z$. In~\eqref{dif:spencer-coordinates}, each
deletion term is $T_\gamma$ applied to the corresponding term
of~\eqref{con:covariant-d}, and the last term is
\[
(-1)^{p+1}T_\gamma P_{x_px_{p+1}}
\alpha_{x_0\ldots x_p}.
\]
Thus the following square commutes in the category of
$\kk$-vector spaces:
\[
\begin{tikzcd}[column sep=large]
	\Omega^p(K;E)\ar[r,"d_P"]\ar[d,"\Sigma_r^p"']&
	\Omega^{p+1}(K;E)\ar[d,"\Sigma_r^{p+1}"]\\
	\Omega^p\otimes_A\J^{r-p}E\ar[r,"S_r^p"']&
	\Omega^{p+1}\otimes_A\J^{r-p-1}E.
\end{tikzcd}
\]
For $p=r$, the cochain map identity holds because the target
differential and $\Sigma_r^{r+1}$ are both zero. Consequently,
$\Sigma_r^\bullet$ is a cochain map
$(\Omega^\bullet(K;E),d_P)\to\Sp_r^\bullet(E)$.
No quasi-isomorphism is asserted.

For a flat connection on a connected complex $K$, choose a
base vertex $b$.
With loop multiplication $[\gamma][\lambda]=[\gamma\lambda]$,
the left monodromy representation is
\[
\rho:\pi_1(|K|,b)\longrightarrow\GL(E_b),\qquad
\rho([\gamma])=T_\gamma^{-1},
\]
since
$(T_\lambda T_\gamma)^{-1}=T_\gamma^{-1}T_\lambda^{-1}$.
Evaluation at $b$ identifies parallel sections with invariant vectors:
\begin{equation}\label{con:parallel-sections}
	\{s:\nabla_Ps=0\}\simeq E_b^{\rho(\pi_1(|K|,b))}.
\end{equation}
A parallel section satisfies $s_x=T_\gamma s_b$ for every path
$\gamma:b\to x$, so its value at $b$ is fixed by all loop transports.
Conversely, if $v\in E_b$ is invariant and $\gamma,\gamma':b\to x$,
then the loop $\gamma(\gamma')^{-1}$ gives
\[
T_{\gamma'}^{-1}T_\gamma v=v.
\]
Thus $s_x=T_\gamma v$ is independent of the chosen path and defines
a parallel section. For loops based at $b$, invariance under
$T_\gamma$ is equivalent to invariance under its inverse.
Flatness therefore allows nontrivial global monodromy.

\subsection{The universal flat subobject and quotient}

Let $\mathsf{Conn}^{\times}(K)$ be the full subcategory of connections
with mutually inverse transport maps, and let $\mathsf{Flat}(K)$ be
its full subcategory of flat connections. We construct the largest
flat subobject and the universal flat quotient of an object of
$\mathsf{Conn}^{\times}(K)$.
% BEGIN ADDITION: purpose-of-flat-subquotients
Flatness imposes the triangle relations on transport.
For these relations to define a subobject or quotient preserved
by every edge transport, they must be carried along all paths
in the edge graph.
% END ADDITION: purpose-of-flat-subquotients

For an ordered filled triangle $t=(a,b,c)$, set
\[
H_t=P_{ca}P_{bc}P_{ab}\in\GL(E_a).
\]
We use paths in the groupoid $\Pi(K^{(1)})$ of the edge graph,
where only backtracking relations are imposed. Mutual invertibility
of the edge transports makes $T_\gamma$ well defined for every arrow
$\gamma$ of this groupoid. Define
\begin{align}\label{con:flat-subquotient}
	\mathcal R_x&=\sum_{t=(a,b,c),\ \gamma:a\to x}
	T_\gamma\im(I-H_t),\notag\\
	\mathcal S_x&=\bigcap_{t=(a,b,c),\ \gamma:x\to a}
	\ker\bigl((I-H_t)T_\gamma\bigr),\notag\\
	Q_{\rm fl}(E,P)_x&=E_x/\mathcal R_x,\qquad
	S_{\rm fl}(E,P)_x=\mathcal S_x.
\end{align}
The sum is a sum of linear subspaces. An empty sum is zero, and an
empty intersection is $E_x$.

\begin{theorem}\label{con:flat-adjunctions}
	Transport descends to $Q_{\rm fl}(E,P)$ and restricts to
	$S_{\rm fl}(E,P)$, giving flat connections with mutually inverse
	transport maps. These constructions are functorial and define
	adjunctions
	\[
	Q_{\rm fl}\dashv\iota\dashv S_{\rm fl},\qquad
	\iota:\mathsf{Flat}(K)\hookrightarrow\mathsf{Conn}^{\times}(K).
	\]
	Thus every morphism from $(E,P)$ to a flat connection factors
	uniquely through $q:E\twoheadrightarrow Q_{\rm fl}E$, and every
	morphism from a flat connection to $(E,P)$ factors uniquely through
	$S_{\rm fl}E\hookrightarrow E$.
\end{theorem}

\begin{proof}
	For an edge $x\to y$, extending paths gives
	$P_{xy}\mathcal R_x\subseteq\mathcal R_y$. Applying the same
	argument to the reverse edge gives equality. If
	$v\in\mathcal S_x$ and $\gamma:y\to a$, then
	\[
	(I-H_t)T_\gamma P_{xy}v
	=(I-H_t)T_{(xy)\gamma}v=0.
	\]
	Hence $P_{xy}\mathcal S_x\subseteq\mathcal S_y$, and reverse
	transport again gives equality. The induced transports on the
	quotient and subobject are therefore mutually inverse. Taking the
	identity path at $a$ in~\eqref{con:flat-subquotient} shows that
	$H_t$ acts as the identity on both objects. They are flat by
	Proposition~\ref{con:flat-representations}.
	
	Let $f:(E,P)\to(L,W)$ be a morphism with $L$ flat. Since
	\[
	f_a(I-H_t)=(I-H_t^L)f_a=0,
	\qquad f_xT_\gamma=T_\gamma^Lf_a
	\quad(\gamma:a\to x),
	\]
	we have $\mathcal R_x\subseteq\ker f_x$. Thus $f$ factors
	uniquely through the quotient, and the factorization intertwines
	transport. Conversely, for a morphism $g:(L,W)\to(E,P)$ from a
	flat connection, $v\in L_x$ and $\gamma:x\to a$, we have
	\[
	(I-H_t)T_\gamma g_xv
	=g_a(I-H_t^L)T_\gamma^Lv=0.
	\]
	It follows that $\im g_x\subseteq\mathcal S_x$, giving the
	unique factorization through the subobject.
	
	For an arbitrary morphism of connections, the same intertwining
	identities show that $\mathcal R$ and $\mathcal S$ are preserved.
	The constructions and the two factorizations are therefore natural,
	which proves the adjunctions.
\end{proof}

The universal properties are summarized by the following diagrams in
$\mathsf{Conn}^{\times}(K)$, where $L$ is flat:
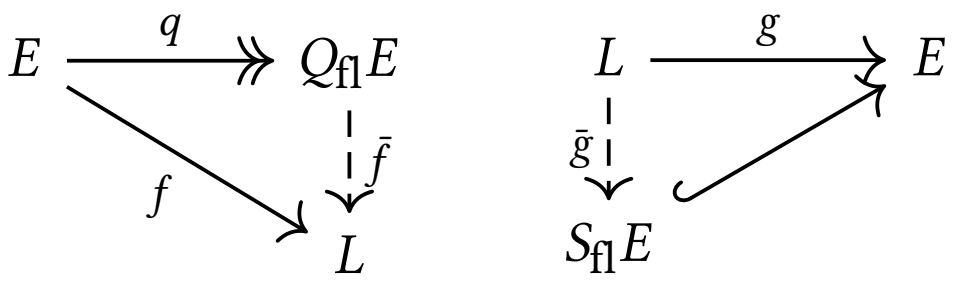
\[
\begin{tikzcd}[column sep=large]
	E\ar[r,two heads,"q"]\ar[dr,"f"']&
	Q_{\rm fl}E\ar[d,dashed,"\bar f"]\\
	&L
\end{tikzcd}
\qquad
\begin{tikzcd}[column sep=large]
	L\ar[r,"g"]\ar[d,dashed,"\bar g"']&E\\
	S_{\rm fl}E\ar[ur,hook]&
\end{tikzcd}
\]

These constructions are the left and right Kan extensions along
the groupoid quotient $\Pi(K^{(1)})\to\Pi(K)$;
see~\cite[\S6]{Riehl2016}.
Their description in terms of invariants and coinvariants is useful
here. Put
\[
N_x=\ker\bigl(\pi_1(|K^{(1)}|,x)\to\pi_1(|K|,x)\bigr).
\]
With our convention for path products,
$T_{\alpha\beta}=T_\beta T_\alpha$, so
\[
\rho_x:\pi_1(|K^{(1)}|,x)\longrightarrow\GL(E_x),
\qquad \rho_x([\gamma])=T_\gamma^{-1}
\]
is a left representation. Its $N_x$-invariants and coinvariants are
\[
\mathcal S_x=E_x^{N_x},\qquad
E_x/\mathcal R_x=(E_x)_{N_x}.
\]
They can equally be computed using the transports themselves, since
\[
\ker(T_\gamma^{-1}-I)=\ker(T_\gamma-I),\qquad
\im(T_\gamma^{-1}-I)=\im(T_\gamma-I).
\]
Thus
\[
\mathcal S_x=\bigcap_{\gamma\in N_x}\ker(T_\gamma-I),
\qquad
\mathcal R_x=\sum_{\gamma\in N_x}\im(T_\gamma-I).
\]

To see these descriptions directly, recall that $N_x$ is normally
generated by triangle boundary loops transported to $x$.
If $\tau_t=(a,b,c,a)$ and
$\gamma:a\to x$, then
\[
T_{\gamma^{-1}\tau_t\gamma}=T_\gamma H_tT_\gamma^{-1},
\qquad
\im(I-T_\gamma H_tT_\gamma^{-1})
=T_\gamma\im(I-H_t).
\]
For $\lambda:x\to a$, a vector $v\in E_x$ is fixed by transport
around $\lambda\tau_t\lambda^{-1}$ precisely when
$(I-H_t)T_\lambda v=0$. These give the subspaces and equations
in~\eqref{con:flat-subquotient}. The identities
\[
AB-I=(A-I)B+(B-I),\qquad
A^{-1}-I=-A^{-1}(A-I)
\]
then give the same invariant subspace and coinvariant quotient for
the subgroup they generate. The dimensions of the resulting flat
objects may be smaller than those of $E$.

Schubel's maximal trivial subbundle for orthogonal or unitary
transport maps~\cite[\S8.2]{Schubel2018} is characterized by
trivial transport around every loop. The construction of
$S_{\rm fl}E$ makes the loops in $N_x$ act trivially; the induced
representation of $\pi_1(|K|,x)$ may still be nontrivial.

\subsection{The face category and subdivision}
% BEGIN ADDITION: purpose-of-face-category
To compare a complex with its subdivision, we now express flat
transport in terms of faces and inclusions.
% END ADDITION: purpose-of-face-category

Let $\mathcal F(K)$ be the category of nonempty faces and inclusions,
and write $\mathcal F(K)[\mathrm{Mor}^{-1}]$ for its localization
at all morphisms. For every category $\mathcal D$, precomposition
induces an equivalence between functors from this localization to
$\mathcal D$ and the full subcategory of functors
$\mathcal F(K)\to\mathcal D$ that send inclusions to isomorphisms.

\begin{proposition}\label{con:face-localization}
	The functor that sends a vertex $x$ to the one-point face $\{x\}$
	and an edge arrow to the zigzag
	\[
	\Pi(K)\longrightarrow\mathcal F(K)[\mathrm{Mor}^{-1}],\qquad
	(x\to y)\longmapsto
	\bigl(\{x\}\longrightarrow\{x,y\}\longleftarrow\{y\}\bigr)
	\]
	is an equivalence, natural with respect to simplicial maps,
	including those that collapse simplices. Consequently, flat vertex
	connections with mutually inverse transports are equivalent to
	diagrams of vector spaces on the face category that send every
	inclusion to an isomorphism.
\end{proposition}

\begin{proof}
	The zigzag traverses its second arrow in reverse. Reversing an edge
	inverts the zigzag. On a filled triangle, the vertex inclusions into
	the face commute, so the triangle relation also holds. This defines
	the functor on $\Pi(K)$.
	
	Every face is isomorphic in the localization to any of its vertices.
	Choose $r(Q)\in Q$ for each face, with $r(\{x\})=x$, and assign
	to $Q\subset T$ the edge $r(Q)\to r(T)$ inside $T$, or the
	identity if the vertices coincide. The triangle and backtracking
	relations inside $T$ make this assignment functorial. It extends
	to the localization and is a left inverse to the original functor
	on vertices and edges. The inclusions $\{r(Q)\}\to Q$ give a
	natural isomorphism from the other composite to the identity.
	
	The original functor is independent of these choices. A simplicial
	map acts on the face category by $Q\mapsto f(Q)$ and sends each
	displayed zigzag to the corresponding zigzag in the target. A
	collapsed edge gives an identity. Hence the equivalence is natural
	in $K$. The assertion about flat connections follows from the
	universal property of localization and
	Proposition~\ref{con:flat-representations}.
\end{proof}

The nondegenerate simplices of the nerve of $\mathcal F(K)$ are
the strict chains of nonempty faces, which form the barycentric
subdivision of $K$. Its realization is homeomorphic to $|K|$
\cite[\S2.1]{Hatcher}, so their fundamental groupoids are equivalent.
The category of flat connections is therefore invariant under
subdivision. The bounded path sets $N_r$ and nonflat transport data
fall outside this comparison.

\section{Conclusion}
\label{conclusion:section}

The bounded-path construction realizes the holonomic jet functors
of the normalized simplicial calculus together with their
prolongations, projections and structural morphisms. The
correspondence description accommodates order projections that
need not be surjective. Pointwise realizable jets represent local
linear operators, jets admitting compatible extensions form the
largest subsystem with surjective projections, and the kernel of
the Spencer operator on jet fields consists of prolongations of
sections.

The relative bar complex describes Spencer cohomology at finite
order, while the infinite-order complex identifies with normalized
cochains on universal covers. Symbol cohomology has a different
geometric description, governed by the intersections of maximal
simplices. Distinct maximal simplices meet in at most one vertex
if and only if the algebra of forms equals its quadratic
approximation, or equivalently is Koszul. The symbol complexes
compute graded Tor groups over this approximation. When higher
relations occur, their first degree determines the first nonacyclic
symbol order for the regular coefficient module $E=A$ and detects
the failure of flatness of the algebra of forms as a right module
over its quadratic approximation.

For connections, curvature is the obstruction to holonomicity
of the iterated first splitting. Flat connections admit compatible
splittings at all orders and are equivalently representations
of the fundamental groupoid or coalgebras for the infinite-order
jet comonad. In the category of connections with mutually inverse
edge transports, the adjunctions
$Q_{\rm fl}\dashv\iota\dashv S_{\rm fl}$
describe the universal flat quotient and subobject. Localization
of the face category gives another description of flat connections
and their invariance under subdivision. These constructions allow
nontrivial monodromy and require no vanishing of positive-degree
Spencer cohomology.

The structural maps, realizable local data, initial Spencer exactness
and connection formulas provide the starting point for the
variational and smooth comparisons developed in a companion paper.
No result from that paper is used here.

\subsection*{Use of AI tools}

AI models (GPT-6.2, GPT-6.2 Astra, and GPT-6 Pro; OpenAI)
were used under
the author's direction to explore mathematical arguments,
develop and check proofs, construct examples, and draft
and revise the exposition.
The main mathematical results were formalized in Lean,
and their proofs were mechanically verified using only
the standard axioms \texttt{propext},
\texttt{Classical.choice}, and \texttt{Quot.sound},
without additional axioms or admitted proofs.
The author formulated the research problem and developed
the mathematical framework, reviewed the arguments,
results and text, and takes full responsibility for
the content of the manuscript.

\appendix
\section{Two technical lemmas}
\label{app:technical}

The first lemma supplies the chain comparison used in
Theorem~\ref{sp:infinite-cover} and
Example~\ref{dif:nonexactness}. The second gives the
coefficient-independent stabilization bound used after
Theorem~\ref{jet:extendible-tower}.

\begin{lemma}[Normalized words and oriented simplicial chains]
	\label{app:word-chains}
	For any simplicial complex $L$ and field $\kk$, the canonical map
	\[
	q:C_*^{\rm n}(S(L);\kk)\longrightarrow C_*(L;\kk)
	\]
	sending a word with distinct vertices to the simplex with the
	indicated orientation, and a word with a repeated vertex to zero,
	is a chain homotopy equivalence. After choosing an order on the
	vertices, it has a chain section $i$ and a homotopy $h$ satisfying
	\[
	\partial h+h\partial=\id-iq.
	\]
	The homotopy introduces no vertices outside the support of its
	argument. The assertion also holds for infinite $L$, with chains
	of finite support.
\end{lemma}

\begin{proof}
	Call a vertex sequence defining a simplex of $S(L)$ a word.
	The map $q$ is well defined on normalized chains, since it sends
	words with consecutive repetitions to zero. On words with distinct
	vertices, it commutes with the boundary by the definition of
	orientation. Suppose that a word $w$ has a repetition and that
	some face of $w$ has distinct vertices. Then exactly one vertex
	occurs twice, at positions $a<b$, and all other vertices are
	distinct. Only $d_aw$ and $d_bw$ can have nonzero images under
	$q$, and
	\[
	q(d_aw)=(-1)^{b-a-1}q(d_bw).
	\]
	Their contributions to $q(\partial w)$ cancel because
	$(-1)^a(-1)^{b-a-1}+(-1)^b=0$. In every other case, all faces
	still have repetitions. Thus $q$ is a chain map over every field,
	including characteristic two.
	
	Choose an order on the vertices and define
	\[
	i([x_0,\ldots,x_p])=(x_0,\ldots,x_p)
	\qquad(x_0<\cdots<x_p).
	\]
	Extending linearly gives a chain map with $qi=\id$.
	For each nonempty simplex $\sigma$, let $v_\sigma$ be its least
	vertex. On the augmented word complex supported in $\sigma$,
	the cone
	\[
	c_\sigma(w)=(v_\sigma,w),\qquad
	c_{\sigma,-1}(1)=(v_\sigma)
	\]
	satisfies $\partial c_\sigma+c_\sigma\partial=\id$:
	the first deletion recovers $w$, and the remaining terms cancel
	in pairs. The cone sends degenerate words to degenerate words,
	so this identity descends to normalized chains.
	
	Set $h_0=0$, since $\id-iq$ vanishes in degree zero.
	Suppose inductively that $h$ has been defined in lower degrees,
	introduces no new vertices and satisfies the required homotopy
	identity. For each nondegenerate word $w$ of positive degree, put
	\[
	z_w=(\id-iq)w-h\partial w.
	\]
	This chain is supported in $\operatorname{supp}w$. Since $q$
	and $i$ are chain maps, the inductive identity on $\partial w$
	gives $\partial z_w=0$. Define
	\[
	h(w)=c_{\operatorname{supp}w}(z_w)
	\]
	and extend linearly. The cone identity gives $\partial h(w)=z_w$,
	which proves $\partial h+h\partial=\id-iq$ in the next degree.
	Every chain has finite support, so the construction also applies
	to infinite complexes. The section and the homotopy depend on
	the chosen vertex order, whereas $q$ is canonical.
\end{proof}

\begin{lemma}[Coefficient-independent stabilization]
	\label{app:finite-stabilization}
	Let $K$ be a finite simplicial complex. For every $r\geq0$ there
	is an integer $b_K(r)\geq r$, depending only on $K$ and $r$,
	such that, for every coefficient family
	$E\in\Fam_\kk(V(K))$ and every $n\geq b_K(r)$,
	\[
	\im\bigl(\pi^{n,r}:\J^nE\longrightarrow\J^rE\bigr)
	=\J_\infty^rE.
	\]
	The fibers of $E$ may be infinite-dimensional. No effective
	estimate for $b_K(r)$ is claimed.
\end{lemma}

\begin{proof}
	The set $N_r(K)$ is finite. Consider the pairs $(\alpha,\beta)$
	of its elements whose images in $\Pi(K)$ agree. Each equality
	is witnessed by a finite sequence of elementary path moves, so
	there is an integer $n_{\alpha,\beta}\geq r$ for which
	\[
	i_{r,n_{\alpha,\beta}}(\alpha)
	=i_{r,n_{\alpha,\beta}}(\beta).
	\]
	Take $b_K(r)$ to be the maximum of $r$ and these finitely many
	integers. For $n\geq b_K(r)$, two elements of $N_r(K)$ have the
	same image in $N_n(K)$ if and only if they have the same image
	in $\Pi(K)$. One implication follows from the construction of
	$b_K(r)$, and the other from the canonical map
	$N_n(K)\to\Pi(K)$.
	
	By Proposition~\ref{jet:projections}, the image of $\pi^{n,r}$
	consists of coordinate families constant on the fibers of
	$N_r(K)\to N_n(K)$. By Corollary~\ref{jet:extendibility},
	$\J_\infty^rE$ consists of coordinate families constant on the
	fibers of $N_r(K)\to\Pi(K)$. These two maps induce the same
	equivalence relation on $N_r(K)$ once $n\geq b_K(r)$, so the
	two subspaces agree. The argument is independent of the
	coefficient spaces and proves the assertion for every $E$.
\end{proof}

\end{document}